\documentclass[hidelinks,aps,prb,reprint,superscriptaddress,longbibliography]{revtex4-2}
\usepackage[T1]{fontenc}
\usepackage{graphicx}
\usepackage{bm}
\usepackage{enumitem}
\usepackage{mathtools}
\usepackage{amssymb}
\usepackage{booktabs}
\usepackage{array}
\usepackage{braket}
\usepackage{dcolumn}
\usepackage{microtype}
\usepackage[version=4]{mhchem}
\usepackage{silence}
\usepackage{orcidlink}
\usepackage{hyperref}
\newcommand{\Tr}{\operatorname{Tr}}
\newcommand{\Trint}{\operatorname{Tr}_{\mathrm{int}}}
\newcommand{\ImPart}{\operatorname{Im}}

\newcommand{\ii}{\mathrm{i}}
\newcommand{\BZ}{\mathrm{BZ}}
\newcommand{\bk}{\mathbf{k}}
\newcommand{\bq}{\mathbf{q}}
\newcommand{\br}{\mathbf{r}}
\newcommand{\mvec}{\mathbf{m}}
\newcommand{\nvec}{\mathbf{n}}
\newcommand{\Mvec}{\mathbf{M}}
\newcommand{\ellop}{\boldsymbol{\ell}}
\newcommand{\sigop}{\boldsymbol{\sigma}}

\newcommand{\cD}{\mathcal{D}}
\newcommand{\cJ}{\mathcal{J}}
\newcommand{\cT}{\mathcal{T}}
\newcommand{\cSfun}{\mathfrak{S}}
\newcommand{\cDfun}{\mathfrak{D}}
\newcommand{\eps}{\varepsilon}
\newcommand{\id}{\mathbb{I}}
\newcommand{\dif}{\mathop{}\!\mathrm{d}}

\newcommand{\kint}{\int_{\BZ}\frac{\dif^dk}{(2\pi)^d}}

\begin{document}

\title{Chiral orbital exchange interactions: theory of spin, orbital, and mixed Dzyaloshinskii--Moriya responses}

\author{Joan P\'erez-Alemany\,\orcidlink{0009-0006-9827-2697}}
\email{jperezale@uni-mainz.de}\,

\affiliation{Institute of Physics, Johannes Gutenberg University Mainz, 55099 Mainz, Germany}
\author{Yuriy Mokrousov\,\orcidlink{0000-0003-1072-2421}}
\email{ymokrous@uni-mainz.de}
\email{y.mokrousov@fz-juelich.de}
\affiliation{Institute of Physics, Johannes Gutenberg University Mainz, 55099 Mainz, Germany}
\affiliation{Peter Gr\"unberg Institut (PGI-1), Forschungszentrum J\"ulich, 52425 J\"ulich, Germany}

\begin{abstract}
The Dzyaloshinskii--Moriya interaction (DMI) is usually formulated in terms of a chiral gradient contribution to the energy of a spin texture. In orbitally active materials, the orbital angular momentum (OAM) may strive to assume a texture of its own, and the spin and orbital textures need not be locked together. We develop a finite-temperature electronic theory in which the orbital direction, $\mvec$, and the spin direction, $\nvec$, enter as independent exchange fields of one grand potential. Besides the orbital DMI, the spin DMI, and their sum, we identify a new chiral coupling between the two fields $-$ the  ``spin-by-orbital'', or, \emph{mixed} DMI tensor $D_{ij,a}$ $-$ which appears as the mixed fluctuation term $\delta m_i\partial_j\delta n_a$ in the quadratic response about a fixed reference pair. We derive it as the first spatial moment of the orbital--spin cross susceptibility, and give a closed three-band Bloch formula for it. The mixed DMI has a clear geometric meaning: whereas the orbital or spin DMI is a component of a Berry two-form with one field leg and one momentum leg, the mixed DMI is a component of a three-form on the extended parameter space of the two fields and the crystal momentum, with one leg in each field space and one in momentum. For two independent spirals of spin and orbital order, the mixed energy depends on their relative phase. The spin--orbit coupling (SOC) fixes this phase without gradients, and the mixed DMI adds a chirality-dependent lag between the two spirals. All responses admit current--torque representations, and the two representations of the mixed tensor are related by a Maxwell-type identity. In a square-lattice $t_{2g}$ model, we derive the symmetry and parity rules and show that the mixed coupling is generated where the Fermi level cuts a pair of bands that is hybridized orbitally by inversion breaking and in spin by the transverse SOC. It vanishes for a field along the normal or without transverse SOC. For comparable orbital and spin exchange, it is, over the band, an order of magnitude smaller than the orbital DMI and larger than the spin DMI. With an orbital exchange field, the spin DMI at a fixed magnetization direction acquires a term linear in SOC that is not a spin current. Finally, we discuss the complexity of the orbital and mixed DMI in orbitally active materials
and discuss the implications of our findings for interpreting and designing experiments on systems which exhibit complex spin-orbital magnetism in real-space. 
\end{abstract}

\maketitle

\section{Introduction}
\label{sec:intro}

The Dzyaloshinskii--Moriya interaction (DMI) is an antisymmetric exchange interaction, which favours non-collinear magnetic configurations when the crystal symmetry does allow it. It was introduced by Dzyaloshinskii and Moriya~\cite{Dzyaloshinskii58b,Moriya60b} to explain weak ferromagnetism, and Moriya related it to spin--orbit coupling (SOC) and to the symmetry of the bond. In modern magnetism, the DMI has been shown to stabilize and drive chiral domain walls, helices and skyrmions~\cite{Thiaville2012Dynamics,Emori2013Current,Jonietz2010Spin,Sampaio2013Nucleation,Bode2007chiral}. 
In a continuum description, it is the term of the free energy that is linear in the first spatial derivative of the magnetization direction. Its microscopic value can be obtained from direct total-energy calculations, or from perturbation theory, as implemented in terms of the electronic structure in the ground state~\cite{Szilva2023RMP}. Among the latter, the Berry-phase formulations are particularly useful since they express the DMI as a response of the electronic ground state to a slow rotation of the exchange field and connect it with spin--orbit torques~\cite{Freimuth2013,Freimuth2014}. On the other hand, tight-binding and Green's-function formulations give the DMI in related forms~\cite{Kashid2014,HayakawaRashba2023}. A complementary line of work relates the spin DMI to equilibrium spin currents. In particular, the part of the DMI that is linear in SOC is fixed by the ground-state spin current~\cite{Kikuchi2016,Freimuth2017b}.

In all these formulations, the spin direction was the only slowly varying order parameter. In materials with active orbital degrees of freedom, this description is not always sufficient~\cite{Nembach2020,ChenGo2024b}. The orbital angular momentum can remain partially unquenched; it can acquire a momentum-dependent texture, and it carries currents and torques of its own. These effects underlie the developing field of \emph{orbitronics}, which includes the orbital Hall effect, orbital torques, and orbital pumping~\cite{BHZ2005b,Kontani2009b,GoLee2020b,Go2021b,zeer2025orbital}. Recently, the orbital analog of the \emph{spin DMI} was introduced; the \emph{orbital DMI}~\cite{ChenGo2024b}. It was shown that it can be large in a square-lattice $t_{2g}$ model with broken inversion symmetry, even without SOC. Orbital magnetism can also contribute to the DMI of real materials: in insulating magnetic oxides, the interfacial spin DMI has been traced to rare-earth orbital magnetism~\cite{Caretta2020b}, and it has also been correlated with the interfacial orbital moment~\cite{Nembach2020}. Katsnelson \emph{et al.} showed from first principles calculations that a DMI-type vector can be resolved into spin and orbital contributions~\cite{Katsnelson2010}.

On the other hand, in complex crystals, the alignment of the orbital moment with the spin need not happen in general. In magnetite, resonant inelastic X-ray scattering revealed a non-collinear orbital magnetic ordering, where the orbital moment tilts by as much as \(82^{\circ}\) away from the spin moment~\cite{Elnaggar2019}. In the double perovskite \ce{Ca2MnReO6}, using neutron diffraction, it was found a largely non-collinear Mn spin arrangement with the small Re \(5d\) moments, which were almost orthogonally aligned to the Mn moments~\cite{Cavichini2022}. In \ce{CrI3}, deviations from the Hund's-rule alignment of the orbital and spin moments were traced to the \(d\)-band splitting produced by the crystal field~\cite{Ovesen2024}. In certain insulators, the orbital moment becomes unquenched and pinned to the lattice rather than to the spin~\cite{Ovesen2024}. Finally, using a spatially varying magnetic field, it was shown that chiral spin textures generate emergent fields through the real-space Berry curvature, to which the orbital moment responds~\cite{Lux2018}. Crystal-field modulations act on the same scale and control the small deviations of orbital moment \(\mathbf L\) from the fixed magnetization direction. 


These observations show that the orbital sector can carry its own texture and must be treated on the same footing as the spin texture in the response theory developed here. Furthermore, out of equilibrium, under a current or an optical pulse, it is expected that the dynamics of the two degrees of freedom become independent. It was shown that femtosecond laser pulses excite coupled spin--orbit oscillations in CoO~\cite{Satoh2017CoO}, whose unquenched orbital moment also makes it an efficient generator, transmitter, and converter of orbital torques~\cite{Ding2025CoO}. Furthermore, light induces spin and orbital moments of different sizes and signs in altermagnets~\cite{Adamantopoulos2024light}. In magnetically ordered \ce{CrCl3}, the photoluminescence from excited Cr$^{3+}$ orbital states is polarized by the magnetic order. First-principles calculations find that the excited ion carries an orbital moment of about $0.7\,\mu_{\rm B}$, quenched in the ground state and tilted out of the plane more strongly than its spin~\cite{Zhou2026CrCl3}. Furthermore, the unquenched orbital moment has been proposed as the origin of spin inertia~\cite{Moussa2026inertia}.

\begin{figure*}[t]
 \centering
 \includegraphics[width=1.5\columnwidth]{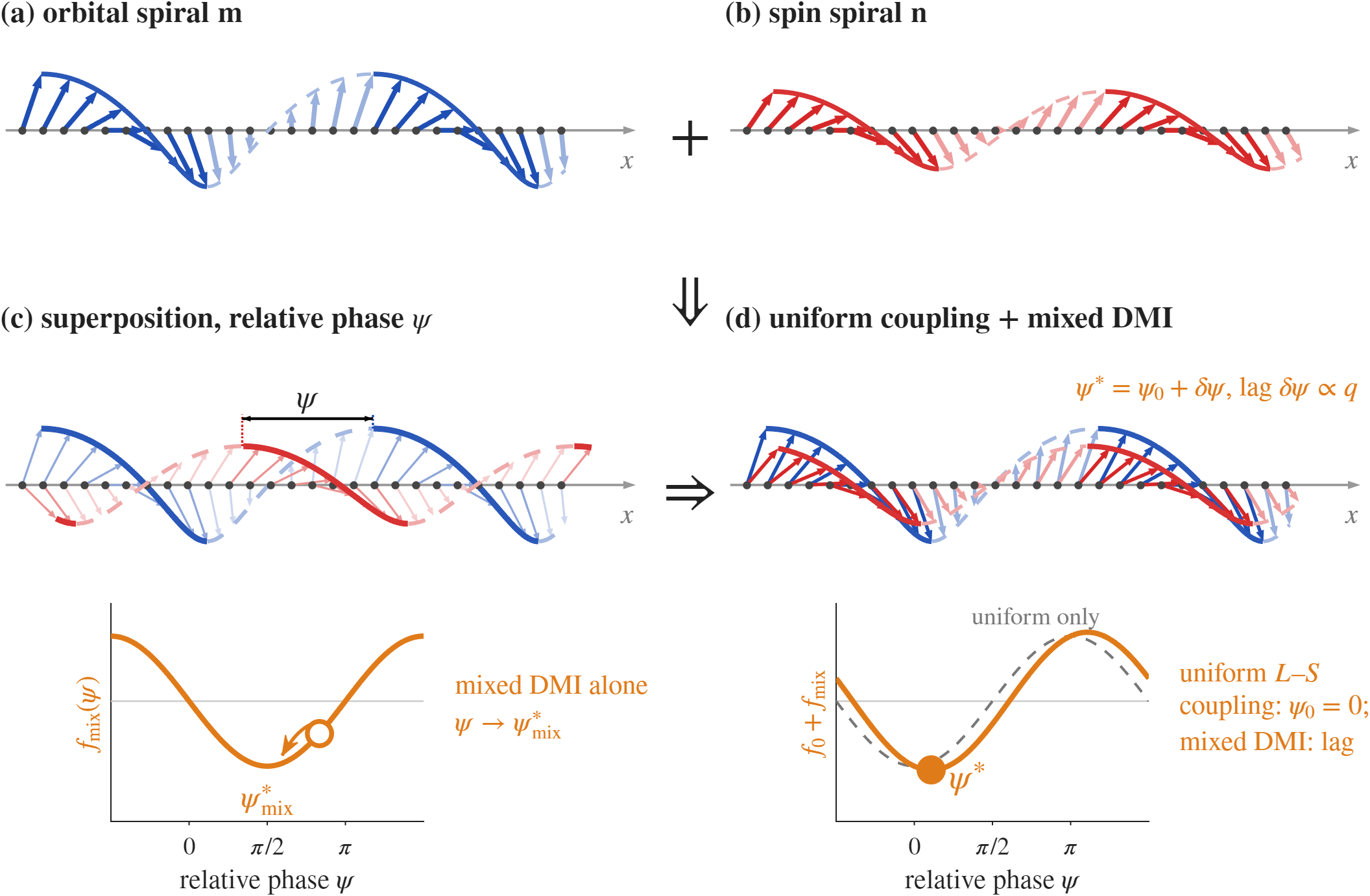}
 \caption{Spiral picture of the chiral responses for conical spirals about the propagation axis $x$. (a) Orbital spiral, governed by $D^{\rm L}$. (b) Spin spiral, governed by $D^{\rm S}$. (c) Orbital and spin spirals with relative phase $\psi$; the diagonal energies do not depend on $\psi$. The inset shows the mixed energy, $\propto\cos(\psi-\delta_{\rm mix})$, Eq.~\eqref{eq:mix-phase-form}, which alone would select $\psi^*_{\rm mix}$, Eq.~\eqref{eq:psi-star}. (d) With the uniform orbital--spin coupling $U_0$ of Eq.~\eqref{eq:uniform-average} (inset, dashed), the relative phase is fixed near $\psi_0=0$, and the mixed energy shifts it by the chirality-dependent lag of Eq.~\eqref{eq:psi-lag}.} 
 
 \label{fig:schematic}
\end{figure*}

In this work, we ask a very general question. Suppose that the orbital direction: $\mvec(\br)$, and the spin direction: $\nvec(\br)$ are \emph{independent}, slowly varying fields. This is natural when the orbital moment is stabilized by an orbital exchange field of its own and is coupled to the spin only through SOC. What chiral couplings does the electronic structure generate, and how are they related to the familiar orbital and spin DMI? Figure~\ref{fig:schematic} illustrates the answer that we develop. An orbital spiral [panel~(a)] has a chiral energy governed by an orbital DMI $D^{\rm L}$, and a spin spiral [panel~(b)] governed by the spin DMI $D^{\rm S}$. When both spirals are present [panel~(c)], these two energies do not depend on the relative phase $\psi$ between the spirals. A third, mixed coupling does: it is a cross term between the two fields and depends on the relative phase [inset of panel~(c)]. The mixed coupling shifts the relative phase by a chirality-dependent lag [panel~(d) and Sec.~\ref{sec:spirals}]. This mixed coupling is not the sum $D^{\rm L}+D^{\rm S}$, which only describes a common texture; it is a cross derivative of the free energy with respect to two independent fields.

Two observations motivate such a mixed coupling. On the one hand, let us consider a ferromagnet without an orbital exchange field and with isotropic SOC, and discard the spin-transverse part of the SOC. Then, each \emph{spin sector} becomes a spinless orbital problem in which the SOC acts as an orbital exchange field that follows the spin. The spin DMI of this Hamiltonian has explicit orbital character. When an orbital exchange field is present as well, each electron sees two orbital fields, one from the orbital exchange and one from the spin, and their cross term is a mixed DMI (Sec.~\ref{sec:spin-by-orbital}). On the other hand, on a lattice, the cross susceptibility couples the orbital moment on one site to the spin on another. Its first moment is a sum of pair interactions of three kinds: $\mathbf L_i\times\mathbf S_j-\mathbf L_j\times\mathbf S_i$, $\mathbf L_i\cdot\mathbf S_j-\mathbf L_j\cdot\mathbf S_i$, and an anisotropic analogue of the second. The first acts as an ordinary DM interaction when $\mathbf L$ and $\mathbf S$ are locked. The other two have no single-field analogue, and act when the orbital moment lags behind the spin (Sec.~\ref{subsec:cross}). The diagonal blocks of the same expansion contain the orbital and spin DM vectors, and all blocks have the Green's-function form of the formula of Lichtenstein \emph{et al.}~\cite{Liechtenstein1987}, with an orbital vertex on one site and a spin vertex on the other for the mixed block.

Here, we work with different chiral response classes, all defined from the same electronic grand potential:

\begin{enumerate}[label=(\roman*)]
    \item the orbital DMI $D^{\rm L}_{ij}$, which multiplies $\hat{\mathbf e}_i\cdot(\mvec\times\partial_j\mvec)$;
    \item the spin DMI $D^{\rm S}_{ij}$, which multiplies $\hat{\mathbf e}_i\cdot(\nvec\times\partial_j\nvec)$;
    \item their sum $D^{\rm L+S}_{ij}$, which governs a common texture $\mvec=\nvec$ when the two diagonal responses act on it;
\item the \emph{mixed} or spin-by-orbital DMI tensor $D_{ij,a}$, which multiplies $\delta m_i\partial_j\delta n_a$ in the quadratic response and couples the two independent fluctuations; 
\item the locked spin--orbital coefficient $\cD^{\rm SO}_{cj}$, the part of the mixed tensor obtained when the fields are forced to coincide.
\end{enumerate}
 Our main results are as follows.
\begin{itemize}
\item We derive the mixed DMI tensor and obtain a closed, gauge-invariant three-band Bloch formula for it [Eq.~\eqref{eq:mixed-bloch}]. It involves a product of three interband matrix elements, weighted by a second divided difference of the Fermi function.
\item We show that a spin-conserving truncation of SOC turns the spin DMI into the orbital DMI of the two spin sectors; and the mixed DMI into an orbital-by-orbital cross term that has only an antisymmetric part. The full Hamiltonian adds the transverse spin current and its response to an orbital tilt, which carry the SOC-linear spin DMI without an orbital field, and the symmetric mixed coupling [Eqs.~\eqref{eq:spin-by-orbital}--\eqref{eq:full-vs-par}].
\item We show that the mixed DMI has a geometric meaning that extends the phase-space Berry-phase picture of the spin DMI~\cite{Freimuth2013}. The diagonal DMI is a component of a two-form on the extended parameter space $(\mvec,\nvec,\bk)$ with one leg in field space and one in momentum space. The mixed DMI is the corresponding component of a \emph{three-form} on the same space, the exterior derivative of the grand-potential two-form, with one leg in each field space and one in momentum space [Eq.~\eqref{eq:D-dPi}]. A Berry curvature in the plane of the two order parameters appears, and has no single-texture analogue.

\item We derive current--torque representations of all responses. For the mixed tensor, there are two representations in terms of orbital and of spin currents. For the spin DMI, we show that an orbital exchange field adds a term at first order in SOC that is not a spin current: the \emph{spin imbalance} of the orbital DMI [Eq.~\eqref{eq:spin-transfer}], which is linear in the SOC transverse to the spin direction.

\item For two independent spirals of spin and orbital order, we show that the diagonal averaged energies are independent of the relative phase, whereas the mixed energy depends on it. Together with the SOC, which fixes the relative phase at zeroth order in gradients, it produces a chirality-dependent lag between the spirals. 

\item For a square-lattice $t_{2g}$ model, we derive the point-group and parameter-parity selection rules, with the SOC split into parts longitudinal and transverse to the spin direction, and evaluate all responses. At every reference, the spin DMI and the mixed coupling are odd in the transverse SOC and vanish without it. At collinear states with a tilted common field and comparable orbital and spin exchange, the root-mean-square mixed coupling over the band exceeds the spin DMI, and is an order of magnitude below the orbital DMI. In the onset regime of a small orbital moment, it is smaller than the spin DMI. Band-resolved calculations show that it is generated where the Fermi level cuts a pair of bands that is hybridized orbitally by the inversion-breaking hopping and in spin by the transverse SOC. Such spin-mixed avoided crossings, which are hidden inside strongly dispersive bands, are generic in magnetic solids. They form the boundaries of the spin mosaics at the Fermi surfaces of the elemental ferromagnets~\cite{Valet2026mosaic}, the gapped mixed Weyl points of two-dimensional ferromagnets~\cite{Hanke2017mixedWeyl,Niu2019mixed}, and the spin-flip pseudonodal surfaces of altermagnets~\cite{Zhou2024}. The antisymmetric part of the mixed DMI tensor is carried by the SOC torque on the spin, and its symmetric part by the response of the spin current to an orbital tilt.
\end{itemize}

The paper is organized as follows. Section~\ref{sec:setup} introduces the independent orbital and spin fields, the local Bloch Hamiltonian, the grand potential, and explains the concepts of exchange torque and divided difference that are used throughout. Section~\ref{sec:diagonal} introduces the diagonal Berry spiralizations, and Sec.~\ref{sec:mixed} derives the mixed DMI and its locked projection. Section~\ref{sec:phasespace} develops the phase-space Berry-curvature description of the mixed DMI. Section~\ref{sec:t2g} introduces the $t_{2g}$ model and its symmetries. Section~\ref{sec:spirals} analyses a model of two independent spirals of spin and orbital order. Section~\ref{sec:currents} develops general current--torque representations and discusses the numerical results. Section~\ref{sec:spin-by-orbital} shows how the spin-conserving part of SOC recasts the spin DMI as the orbital DMI of two spin sectors, and derives the associated orbital-by-orbital contribution to the mixed DMI. Section~\ref{sec:conclusions} provides conclusions and scope. Detailed proofs, the complete symmetry analysis, convergence tests, and additional figures are given in the Supplemental Material (SM).

\section{Independent orbital and spin fields}
\label{sec:setup}

\subsection{Local Hamiltonian}

We describe the magnetic state by two unit-vector fields: the orbital direction $\mvec(\br)$ and the spin direction $\nvec(\br)$. Each couples to the electrons through an exchange field:
\begin{equation}
 h[\mvec,\nvec]=H_{\rm hop}+J_{\rm L}\,\mvec(\br)\cdot\ellop
 +\frac{J_{\rm S}}2\,\nvec(\br)\cdot\sigop+H_{\rm SO}-\mu\id\,.
 \label{eq:hfields}
\end{equation}
Here, $H_{\rm hop}$ contains the crystal field and the hopping, $\ellop$ is the orbital angular-momentum operator in the local orbital basis, $\sigop$ are the Pauli matrices, $H_{\rm SO}$ is the SOC, and $\mu$ is the chemical potential. The orbital exchange $J_{\rm L}$ describes an effective field that orients the orbital moment and fixes its magnitude; it can originate, e.g., from orbital polarization in a
correlated band picture~\cite{eriksson1990,Pourovskii2026}, from intersite exchange in spin-orbit--entangled correlated insulators~\cite{Pourovskii2025NRM}, or from proximity to a magnet
with a large orbital moment~\cite{CoPt_correlated,Caretta2020b}. The spin exchange $J_{\rm S}$ is the usual Stoner-like splitting~\cite{Stoner1938}. The two directions are independent because they enter Eq.~\eqref{eq:hfields} as distinct fields: in the absence of SOC, the orbital and spin sectors are decoupled and the two directions can be rotated separately. SOC couples them and makes the cross response non-zero. Later on, we consider separately the situation in
which the spin and orbital fields are locked to each
other in a predetermined manner~(Sec.~\ref{subsubsec:partially-locked fluctuations}).

Because the fields vary slowly on the lattice scale, we expand around a \emph{uniform reference} $(\mvec_0,\nvec_0)$. For uniform fields, the Hamiltonian is lattice periodic, Bloch's theorem applies, and Eq.~\eqref{eq:hfields} reduces to the Bloch Hamiltonian:
\begin{equation}
 h_0(\bk)=H_{\rm hop}(\bk)+J_{\rm L}\mvec_0\cdot\ellop
 +\frac{J_{\rm S}}{2}\nvec_0\cdot\sigop+H_{\rm SO}-\mu\id\,,
 \label{eq:h0}
\end{equation}
with eigenvalues $\eps_{n\bk}=E_{n\bk}-\mu$ and cell-periodic eigenvectors $|u_{n\bk}\rangle$. The velocity operator is $v_j(\bk)=\partial_{k_j}h_0(\bk)$ (we set $\hbar=1$). We write matrix elements in the eigenbasis as $X_{nm}=\langle u_{n\bk}|X|u_{m\bk}\rangle$. A slowly varying texture can be viewed locally as a uniform state with a slightly rotated field; the chiral energies are the first-order corrections to this local picture. This is the adiabatic picture of local moments in itinerant magnets, in which the electrons follow the slowly varying exchange fields, and the energetics and dynamics of the moments are described by the energy and Berry phase of the ground state~\cite{NiuKleinman1998,Niu1999adiabatic}. Here, this picture is applied to two independent fields.

Further on, on a numerical level, we work with the orbital matrices of the $t_{2g}$ shell that satisfy $[\ell_i,\ell_j]=-\ii\epsilon_{ijk}\ell_k$, with the opposite sign to the usual angular-momentum algebra. The $t_{2g}$ manifold behaves as an $l=1$ shell with an effective sign reversal. The generator of right-handed orbital rotations is, therefore, $\Lambda_c=-\ell_c$, which satisfies $[\Lambda_i,\Lambda_j]=\ii\epsilon_{ijk}\Lambda_k$. Spin rotations are generated by $\sigma_c/2$, which commutes with all $\ell_i$. Two conventions should be kept in mind. First, $\ellop$ is the atom-centred angular momentum of the local orbitals, so that the orbital vertex, the orbital moment $\langle\Lambda_n\rangle$ and the orbital current below are atom-centred approximation (ACA) quantities. The use of this approximation is justified since it is commonly used in treating electronic structure of correlated materials at the level of electronic effective potentials~\cite{Pourovskii2025NRM}. Second, for $J_{\rm L},J_{\rm S}>0$, the exchange terms favour $\langle\ell_n\rangle<0$ and $\langle\sigma_n\rangle<0$ along each field direction. Because the right-handed generator is $\Lambda_c=-\ell_c$, the total orbital moment $\langle\Lambda_n\rangle=-\langle\ell_n\rangle$ is then positive, while the spin is antiparallel to the field direction. Band characters are quoted and coloured below by $\langle\ell_n\rangle$, and the total orbital moment by $\langle\Lambda_n\rangle$.

\subsection{Source vertices and exchange torques}

Two kinds of operators appear in the responses. The \emph{source vertices} are the derivatives of the Hamiltonian with respect to the field components:
\begin{equation}
 \Gamma^{\rm L}_i=\frac{\partial h}{\partial m_i}=J_{\rm L}\ell_i\,,\quad
 \Gamma^{\rm S}_a=\frac{\partial h}{\partial n_a}=\frac{J_{\rm S}}2\sigma_a\,.
 \label{eq:sources}
\end{equation}
In these derivatives, the fields are treated as independent vectors in $\mathbb R^3$; the unit-length constraints are imposed only after differentiation (Sec.~\ref{subsec:tangent}).

The \emph{torque vertices} describe rigid rotations of a field. Rotating the orbital (resp. spin) field by a small angle $\delta\theta$ about the axis $\hat{\mathbf c}$ changes it by $\delta\mvec=\delta\theta\,\hat{\mathbf c}\times\mvec_0$ (resp. $\delta\nvec=\delta\theta\,\hat{\mathbf c}\times\nvec_0$), and the Hamiltonian by
$\delta h=J_{\rm L}\,\delta\mvec\cdot\ellop=\delta\theta\,\hat{\mathbf c}\cdot J_{\rm L}(\mvec_0\times\ellop)$ (resp. $\delta\theta\,\hat{\mathbf c}\cdot \frac{J_{\rm S}}{2}(\nvec_0\times\sigop)$). Therefore, we define:
\begin{align}\label{eq:torques}
    \cT^{\rm L}_c& =\frac{\partial h}{\partial\theta^{\rm L}_c}=J_{\rm L}(\mvec_0\times\ellop)_c\,,\nonumber \\
    \cT^{\rm S}_c&=\frac{\partial h}{\partial\theta^{\rm S}_c}=\frac{J_{\rm S}}2(\nvec_0\times\sigop)_c\,.
\end{align}
These operators are Hermitian, because $\ellop$ and $\sigop$ are. Their expectation values are, up to sign, the torques that the electrons exert on the orbital and spin fields, respectively. Only rotations perpendicular to the field change it, so only the transverse components of the torque vertices are physical.

\subsection{Grand potential and its derivatives}

The electronic grand potential at inverse temperature $\beta$ is given by:
\begin{equation}
 \Omega_\beta[h]=\Tr\phi_\beta(h)\,,\quad
 \phi_\beta(x)=-\frac1\beta\log\!\left(1+e^{-\beta x}\right),
 \label{eq:grand-potential}
\end{equation}
with $f_\beta(x)=\phi_\beta'(x)=(e^{\beta x}+1)^{-1}$ the Fermi function. All chiral coefficients below are derivatives of $\Omega_\beta$. Derivatives of a function of an operator must account for the changes in the occupations and the eigenvectors at the same time. This is done by the Fr\'echet derivative of the matrix function~\cite{Kato95,DaleckiiKrein1974}: for a Hermitian perturbation $X$,
\begin{equation}
 \frac{\dif}{\dif s}f_\beta(h+sX)\Big|_{s=0}
 =\frac{1}{2\pi\ii}\oint_\Gamma f_\beta(z)\,G(z)XG(z)\,\dif z \,,
 \label{eq:frechet}
\end{equation}
where $G(z)=(z-h)^{-1}$ is the \emph{resolvent}, i.e., the Green's function of the Bloch Hamiltonian at complex energy $z$, and the contour encloses the spectrum without enclosing poles of $f_\beta$. In the eigenbasis, this reads $f_\beta[\eps_n,\eps_m]X_{nm}$, with the divided difference $f_\beta[x,y]=(f_\beta(x)-f_\beta(y))/(x-y)$. For $n\neq m$, the divided difference describes the mixing of two eigenvectors; for $\eps_n=\eps_m$, its continuous limit $f'_\beta(\eps_n)$ describes the change of occupation. Second derivatives produce the second divided difference $f_\beta[x,y,z]=(f_\beta[x,y]-f_\beta[y,z])/(x-z)$, extended continuously to coincident arguments. For example, $f_\beta[x,x,x]=f''_\beta(x)/2$. The advantage of this formulas is that they remain regular at band degeneracies.

\subsection{Chiral free energy}

The first-gradient contribution to the grand potential is written in
Sec.~\ref{sec:phasespace} in terms of two local connections, each of which
is a function of the local uniform state $\lambda(\br)=(\mvec(\br),\nvec(\br))$. Expanding that functional about a
fixed uniform reference ($\mvec_0$, $\nvec_0$), and retaining terms quadratic
in the tangent fluctuations gives, modulo total spatial derivatives: 
\begin{equation}
 \mathcal F_{\rm chiral}^{(2,1)}
 =\int\dif^dr\,
 \bigl(f_{\rm L}^{(2)}+f_{\rm S}^{(2)}+f_{\rm mix}^{(2)}\bigr)\,.
 \label{eq:chiral-free-energy}
\end{equation}
The different terms can be expressed as:
\begin{align}
 f_{\rm L}^{(2)}&=K^{\rm L}_j\,
 \mvec_0\cdot(\delta\mvec\times\partial_j\delta\mvec)\,,
 \label{eq:fL}\\
 f_{\rm S}^{(2)}&=K^{\rm S}_j\,
 \nvec_0\cdot(\delta\nvec\times\partial_j\delta\nvec)\,,
 \label{eq:fS}\\
 f_{\rm mix}^{(2)}&=D^{\rm tan}_{ij,a}\,
 \delta m_i\,\partial_j\delta n_a\,,
 \label{eq:fmix}
\end{align}
where repeated Cartesian indices are summed; $i,a$ label field components and $j$ labels the gradient direction. Here, $K^{\rm L}_j$ ($K^{\rm S}_j$) is the orbital (resp. spin) cone coefficient obtained by varying the
orbital (resp. spin) direction with the spin (resp. orbital) source fixed at $\nvec_0$ (resp. $\mvec_0$)~[Eq.~\eqref{eq:diagonal-average-energy}]. Their surface-divergence
representations are given in Sec.~\ref{sec:spirals}. The mixed coefficient is $D_{ij,a}$, with $D^{\rm tan}$ as its projection onto the two reference tangent planes. The coefficients $D^{\rm L}$ and $D^{\rm S}$ used below
are the local \emph{Berry spiralizations} [Eq.~\eqref{eq:berry-bandwise}] entering the connections. Their pure orbital and spin quadratic coefficients are $K^{\rm L}$
and $K^{\rm S}$, respectively. The separate mixed density in Eq.~\eqref{eq:fmix} is the
quadratic cross term after expansion about $(\mvec_0,\nvec_0)$. The exchange
stiffness, anisotropy, and higher-gradient terms are not part of
$\mathcal F_{\rm chiral}^{(2,1)}$; they compete with it in determining the
actual texture. The mixed density involves the orientation of one field and the gradient of the other. It is the new ingredient of this work, and we now present and derive microscopic formulations for all the coefficients.

\section{Diagonal DMI: Berry spiralization}
\label{sec:diagonal}

Let us consider a slow rotation of the orbital (resp. spin) field only. In a frame that co-rotates with $\mvec(\br)$ (resp. $\nvec(\br)$), the Hamiltonian is uniform, but the spatial variation of the rotation generates a gauge field proportional to $\partial_j\mvec$ (resp. $\partial_j\nvec$) that couples the torque vertex to the electron velocity. The resulting first-order energy is a Berry-phase response of the uniform state~\cite{Freimuth2013,Freimuth2014}. At finite temperature, it takes the form of the \emph{Berry spiralization} operator:
\begin{multline}
 \cDfun_{ij}[h_0;\cT]=2\kint\sum_{n<m}
 \Phi_\beta(\eps_{n\bk},\eps_{m\bk})\\
 \times\ImPart\bigl[(\cT_i)_{nm}(v_j)_{mn}\bigr]\,,
 \label{eq:berry-spiralization}
\end{multline}
for any Hermitian torque vertex $\cT_i$, with the pair kernel:
\small
\begin{equation}
 \Phi_\beta(x,y)=-\frac12\left[
 \frac{f_\beta(x)+f_\beta(y)}{x-y}
 +\frac{2[g_\beta(x)-g_\beta(y)]}{(x-y)^2}\right]\,,
 \label{eq:pairkernel}
\end{equation}
\normalsize
where $g_\beta(x)=-\phi_\beta(x)$ is the grand-potential weight. The kernel is antisymmetric in its arguments, regular, and vanishes at $x=y$. Each unordered pair of bands is counted once in Eq.~\eqref{eq:berry-spiralization}. The derivation from the grand potential is given in the SM.

For non-degenerate bands, Eq.~\eqref{eq:berry-spiralization} can be split band by band:
\begin{multline}
\cDfun_{ij}=\kint\sum_n\bigl[f_\beta(E_{n\bk}-\mu)\,A^n_{ij}\\+g_\beta(E_{n\bk}-\mu)\,B^n_{ij}\bigr]\,,
 \label{eq:berry-bandwise}
\end{multline}
with
\begin{align}
 A^n_{ij}&=-\sum_{m\ne n}\frac{\ImPart[(\cT_i)_{nm}(v_j)_{mn}]}{\eps_n-\eps_m}\,,\label{eq:A}\\
 B^n_{ij}&=-2\sum_{m\ne n}\frac{\ImPart[(\cT_i)_{nm}(v_j)_{mn}]}{(\eps_n-\eps_m)^2}\,.\label{eq:B}
\end{align}
Here, $B^n_{ij}$ is the mixed Berry curvature of band $n$ between the rotation angle and the crystal momentum, and $A^n_{ij}$ is the corresponding Berry energy. This is the phase-space form of Freimuth \emph{et al.}~\cite{Freimuth2013}: the Fermi-sea weight $f_\beta$ multiplies the Berry energy, and the grand-potential weight $g_\beta$ multiplies the Berry curvature. At zero temperature, the Fermi function reduces to a Heaviside step function \(\Theta(\cdot)\):
\begin{equation}
 f_\beta(\varepsilon)=\frac{1}{e^{\beta\varepsilon}+1}
 \xrightarrow{\beta\to\infty}
 \Theta(-\varepsilon)\,.
 \label{eq:f-zero-T}
\end{equation}
Since
\(\varepsilon_{n\bk}=E_{n\bk}-\mu\), Eq.~\eqref{eq:f-zero-T} reads
\begin{equation}
 f_\beta(E_{n\bk}-\mu)
 \xrightarrow{\beta\to\infty}
 \Theta(\mu-E_{n\bk})
 =
 \begin{cases}
 1, & E_{n\bk}<\mu\,,\\[2pt]
 0, & E_{n\bk}>\mu\,.
 \end{cases}
 \label{eq:f-zero-T-Emu}
\end{equation}
Correspondingly, the grand-potential weight
\(g_\beta(\varepsilon)=-\phi_\beta(\varepsilon)\) transforms as
\begin{equation}
 g_\beta(\varepsilon)
 \xrightarrow{\beta\to\infty}
 -\varepsilon\,\Theta(-\varepsilon)\,,
 \label{eq:g-zero-T}
\end{equation}
i.e.,
\begin{equation}
 g_\beta(E_{n\bk}-\mu)
 \xrightarrow{\beta\to\infty}
 \begin{cases}
 \mu-E_{n\bk}, & E_{n\bk}<\mu\,,\\[2pt]
 0, & E_{n\bk}>\mu\,.
 \end{cases}
 \label{eq:g-zero-T-Emu}
\end{equation}
If the derivative is required, it follows that
\(f'_\beta(\varepsilon)\to-\delta(\varepsilon)\) and
\(g'_\beta(\varepsilon)=-f_\beta(\varepsilon)\to-\Theta(-\varepsilon)\).
The diagonal coefficients are obtained by inserting the exchange torques:
\begin{gather}
 D^{\rm L}_{ij}=\cDfun_{ij}[h_0;\cT^{\rm L}]\,,\quad
 D^{\rm S}_{ij}=\cDfun_{ij}[h_0;\cT^{\rm S}]\,,\nonumber\\
 D^{\rm L+S}_{ij}=D^{\rm L}_{ij}+D^{\rm S}_{ij}\,.
 \label{eq:def-diagonal}
\end{gather}
Because $\cDfun$ is linear in the torque,
\[
D^{\rm L+S}_{ij}=\cDfun_{ij}[h_0;\cT^{\rm L}+\cT^{\rm S}]\,,
\]
is the response to a joint rotation of both fields, i.e., the chiral coefficient of a common texture $\mvec=\nvec$ \emph{within the diagonal channels}. It does not contain the coupling between independent fields in Eq.~\eqref{eq:fmix}, which requires a second derivative with respect to two different fields.

\section{Mixed DMI}
\label{sec:mixed}

\subsection{Cross susceptibility and its first moment}\label{subsec:cross}

In order to obtain a coupling between the two fields, we need the second derivative of $\Omega_\beta$ with respect to the orbital field at one point and the spin field at another. Let $\delta\mvec(\br)$ and $\delta\nvec(\br')$ be small deviations from the reference. The part of $\Omega_\beta$ that is bilinear in them defines the orbital--spin \emph{cross susceptibility} (the off-diagonal block of the Hessian of $\Omega_\beta$):
\begin{equation}
 \Omega^{(2)}_{\rm LS}=\int\dif^dr\,\dif^dr'\,
 \delta m_i(\br)\,\Phi^{\rm LS}_{ia}(\br-\br')\,\delta n_a(\br')\,.
 \label{eq:cross-hessian}
\end{equation}
Here, $\Phi^{\rm LS}_{ia}(\boldsymbol\rho)$ measures how much the energy changes when the orbital field is tilted at $\br$ and the spin field at $\br'=\br-\boldsymbol\rho$. In a general crystal, the kernel depends on both points; Eq.~\eqref{eq:cross-hessian} uses its average over the position of the pair within the unit cell (the dependence on the centre coordinate is analysed in the SM).

For a slowly varying spin deviation, we expand 
\[
\delta n_a(\br-\boldsymbol\rho)=\delta n_a(\br)-\rho_j\,\partial_j\delta n_a(\br)+\dots\,,
\]
and obtain:
\small
\begin{equation}
 \Omega^{(2)}_{\rm LS}=\int\dif^dr\,\delta m_i\Bigl[\mathcal M^{\mathrm{LS},(0)}_{ia}\,\delta n_a
 -\mathcal M^{\mathrm{LS},(1)}_{ia,j}\,\partial_j\delta n_a+\dots\Bigr]\,.
 \label{eq:moment-expansion}
\end{equation}
\normalsize
Here, the spatial moments are defined as:
\[
\mathcal M^{\mathrm{LS},(p)}=\int\dif^d\rho\,\rho_{j_1}\cdots\rho_{j_p}\Phi^{\rm LS}(\boldsymbol\rho)\,.
\]
The zeroth moment is the \emph{uniform cross susceptibility}, $\mathcal M^{\mathrm{LS},(0)}$. It is the uniform coupling that SOC mediates; it carries no gradient, is not chiral, and is not part of the first-gradient functional of Eq.~\eqref{eq:chiral-free-energy}. However, it competes with the mixed DMI in the energy of unlocked textures (Sec.~\ref{sec:spirals}). The first moment multiplies $\delta m_i\,\partial_j\delta n_a$, which is the structure of Eq.~\eqref{eq:fmix}. Higher moments give higher-gradient couplings. The mixed DMI is, therefore, defined as:
\begin{equation}
 D_{ij,a}=-\mathcal M^{\mathrm{LS},(1)}_{ia,j}=-\ii\left.\partial_{q_j}K^{\rm LS}_{ia}(\bq)\right|_{\bq=0}\,,
 \label{eq:mixed-first-moment}
\end{equation}
where
\[
K^{\rm LS}_{ia}(\bq)=\int\dif^d\rho\,e^{-\ii\bq\cdot\boldsymbol\rho}\Phi^{\rm LS}_{ia}(\boldsymbol\rho)\,,
\]
is the \emph{cross susceptibility} at wave vector $\bq$. Let us notice that $\mathcal M^{\mathrm{LS},(0)}=K^{\rm LS}(\mathbf 0)$. A finite $D_{ij,a}$ means that the cross susceptibility has a part that is \emph{odd} in $\bq$, i.e., that tilting the orbital field and modulating the spin field with wave vector $\bq$ costs a different energy than with $-\bq$. This is the defining property of a chiral coupling.

A comment on ordering is in order. One could start from two local terms, $D^{\rm LS}_{ij,a}\delta m_i\partial_j\delta n_a$ and $D^{\rm SL}_{aj,i}\delta n_a\partial_j\delta m_i$ in the quadratic expansion. Integration by parts shows that only the combination $D^{\rm LS}_{ij,a}-D^{\rm SL}_{aj,i}$ contributes to the bulk energy. The cross-susceptibility definition Eq.~\eqref{eq:mixed-first-moment} produces this combination directly, so $D_{ij,a}$ is uniquely defined up to boundary terms. 

On a lattice, the kernel couples the orbital field at site $\mathbf R$ to the spin field at site $\mathbf R'=\mathbf R+\boldsymbol\rho$, and 
\begin{align*}
   D_{ij,a}=\mathcal V_{\rm c}^{-1}\sum_{\boldsymbol\rho}\rho_j\,\mathsf C^{\mathrm{LS}}_{ia}(\boldsymbol\rho)\,, 
\end{align*}
where 
\begin{align*}
\mathsf C^{\mathrm{LS}}(\boldsymbol\rho)=\partial^2\Omega_\beta/\partial\mvec_{\mathbf R}\,\partial\nvec_{\mathbf R+\boldsymbol\rho}\,,
\end{align*}
 is the pair coupling and $\mathcal V_{\rm c}$ the cell volume. The second-order expansion is exactly pairwise. Only the parts of $\mathsf{C}^{\mathrm{LS}}$ that are odd under bond reversal contribute to the first moment, and they are of three kinds. A mixed DM vector couples $\mvec_{\mathbf R}\times\nvec_{\mathbf R'}-\mvec_{\mathbf R'}\times\nvec_{\mathbf R}$, a scalar couples $\mvec_{\mathbf R}\cdot\nvec_{\mathbf R'}-\mvec_{\mathbf R'}\cdot\nvec_{\mathbf R}$, and a symmetric tensor gives the anisotropic analogue of the scalar. The first gives the antisymmetric part of $D_{ij,a}$. For locked fields, it becomes an ordinary DM interaction. The other two give the symmetric part. They vanish for locked fields and act on the lag of the orbital moment behind the spin, at first order in the lag.

The diagonal blocks have the same pair structure. The symmetry of the Hessian gives $\mathsf C^{XX}(-\boldsymbol\rho)=\mathsf C^{XX}(\boldsymbol\rho)^{\mathsf T}$ for $X={\rm L},{\rm S}$, so that the only bond-odd part of a diagonal pair coupling is its antisymmetric part: the orbital (resp. spin) DM vector $\mathbf d^{X}(\boldsymbol\rho)$, which couples $\mvec_{\mathbf R}\times\mvec_{\mathbf R'}$ (resp. $\nvec_{\mathbf R}\times\nvec_{\mathbf R'}$). At second order about the reference, only its component along the reference enters, and its first moment is the cone coefficient of Eqs.~\eqref{eq:fL} and \eqref{eq:fS},
\begin{equation}
 K^{\rm L}_j=\frac1{2\mathcal V_{\rm c}}\sum_{\boldsymbol\rho}\rho_j\,\mvec_0\cdot\mathbf d^{\rm L}(\boldsymbol\rho)\,,
 \label{eq:cone-first-moment}
\end{equation}
and analogously $K^{\rm S}_j$ with $\nvec_0$. 

All three blocks have the Green's-function analogue form used in first-principles mappings onto spin models~\cite{Liechtenstein1987,Szilva2023RMP}. With the site Green's function $G_{\mathbf R\mathbf R'}(z)$ of the reference and the tangent exchange vertices $X_i=J_{\rm L}\,\mathbf u_i\cdot\ellop$ and $Y_a=\frac{J_{\rm S}}2\,\mathbf u_a\cdot\sigop$,
\begin{multline}
 \mathsf C^{XY}_{ia}(\boldsymbol\rho)=-\frac1\pi\ImPart\int\dif\eps\,f_\beta(\eps)\\
 \times\operatorname{Tr}\bigl[X_i\,G_{\mathbf R\mathbf R'}(\eps^+)\,Y_a\,G_{\mathbf R'\mathbf R}(\eps^+)\bigr]\,,
 \label{eq:pair-green}
\end{multline}
for $\mathbf R'=\mathbf R+\boldsymbol\rho\neq\mathbf R$ and $\eps^+=\eps+\ii0$, and $\mathsf C^{\rm LL}$, $\mathsf C^{\rm SS}$ follow with the vertex pairs $(X,X)$ and $(Y,Y)$. For a spin-only model without SOC, $\mathsf C^{\rm SS}$ is the exchange formula of Ref.~\cite{Liechtenstein1987} with the exchange splitting $J_{\rm S}$ as the vertex. The mixed block replaces one of the two spin vertices by an orbital vertex, and it rests on the same magnetic force theorem: the fields are rotated rigidly, at fixed magnitude, and the response is evaluated with the Green's function of the reference. Since the orbital vertex conserves the spin along $\nvec_0$ and the tangent spin vertex flips it, the trace vanishes unless the propagation between the two sites flips the spin, which requires the transverse SOC (Sec.~\ref{subsec:symmetry}). The Fourier transform of the first moment of Eq.~\eqref{eq:pair-green} is the three-band formula, Eq.~\eqref{eq:mixed-bloch} (SM).

\subsection{Three-band Bloch formula}

A closed formula for the cross susceptibility follows from the second derivative of Eq.~\eqref{eq:grand-potential}. In Matsubara form, it can be written as:
\begin{multline}
 K^{\rm LS}_{ia}(\bq)=\frac{J_{\rm L}J_{\rm S}}{2\beta}
 \sum_{\omega_n}\kint\\
 \times\Trint\!\left[\ell_iG(\ii\omega_n,\bk+\bq)\,\sigma_aG(\ii\omega_n,\bk)\right]\,,
 \label{eq:KLS}
\end{multline}
with $G(\ii\omega_n,\bk)=(\ii\omega_n-h_0(\bk))^{-1}$. The wave vector $\bq$ enters only through the momentum argument of one resolvent. Using $\partial_{k_j}G=Gv_jG$ in Eq.~\eqref{eq:mixed-first-moment} gives
\small
\begin{equation}
 D_{ij,a}=\frac{J_{\rm L}J_{\rm S}}2\,\ImPart\frac1\beta\sum_{\omega_n}
 \kint\Trint\!\left[\ell_i\,G\,v_j\,G\,\sigma_a\,G\right]\,.
 \label{eq:mixed-matsubara}
\end{equation}
\normalsize
The summand decays as $|\omega_n|^{-3}$, so the frequency sum converges absolutely. If we perform the sum with three spectral decompositions, it yields our central microscopic result: 
\begin{multline}
 D_{ij,a}=\frac{J_{\rm L}J_{\rm S}}2\kint
 \sum_{p,q,r} f_\beta[\eps_{p\bk},\eps_{q\bk},\eps_{r\bk}]\\
 \times\ImPart\!\left[(\ell_i)_{pq}(v_j)_{qr}(\sigma_a)_{rp}\right]\,.
 \label{eq:mixed-bloch}
\end{multline}
Equation~\eqref{eq:mixed-bloch} has the following interpretation. An electron in band $p$ is scattered by the orbital exchange vertex into band $q$, propagates with velocity $v_j$ into band $r$, and returns to band $p$ through the spin exchange vertex. The second divided difference weights this closed three-band loop: when the three energies are distinct it is a combination of Fermi-sea occupations divided by energy differences, and when two or three energies coincide it reduces to Fermi-surface terms $f'_\beta$ and $f''_\beta$, respectively. The product of the three matrix elements is invariant under the phase of each Bloch state and, with complete projectors, under rotations within degenerate subspaces. Therefore, we conclude that the formula is gauge invariant and regular at band crossings.

Three properties follow from Eq.~\eqref{eq:mixed-bloch}. First, the physical (tangent) components require a spin vertex $\sigma_a$, with $\hat{\mathbf{e}}_a\perp\nvec_0$, which flips the spin along $\nvec_0$. Without SOC, $\ell_i$ and $v_j$ conserve this spin, so a loop with a single spin flip cannot close, and the mixed DMI vanishes. SOC is therefore required, as for the spin DMI, and it enters through bands that carry both orbital and mixed spin character. Second, the weight is symmetric in the three band indices, and intraband matrix elements enter through its confluent limits. Exchanging two vertices and relabelling the summed band indices reverses the orientation of the loop, which complex-conjugates the matrix-element product and reverses the sign of its imaginary part. Hence, $D_{ij,a}$ is \emph{totally antisymmetric} in the three vertices $(\ell_i,v_j,\sigma_a)$, a property that has a geometric meaning (Sec.~\ref{sec:phasespace}). Third, the diagonal Berry spiralization Eq.~\eqref{eq:berry-spiralization} contains only two vertices and a pair kernel, whereas the mixed DMI requires three.

\subsection{Unit-vector constraints and the locked response}
\label{subsec:tangent}

Because $\mvec_0$ and $\nvec_0$ are unit vectors, physical deviations from the reference are perpendicular to them. Only the tangent part of the tensor,
\begin{gather}
 D^{\rm tan}_{ij,a}=P^{\rm L}_{ii'}D_{i'j,a'}P^{\rm S}_{a'a}\,,\nonumber\\
 P^{\rm L}=\id_3-\mvec_0\mvec_0^{\mathsf T}\,,\quad
 P^{\rm S}=\id_3-\nvec_0\nvec_0^{\mathsf T}\,,
 \label{eq:tangent}
\end{gather}
enters the energy of physical textures. For a common reference $\mvec_0=\nvec_0$ and a locked small fluctuation, let us set
$\eta=P_0(\Mvec-\mvec_0)$. The quadratic mixed density is, therefore,
$D^{\rm tan}_{ij,a}\eta_i\partial_j\eta_a$. Its part symmetric in $i$ and
$a$ is 
\begin{align*}
 \tfrac14\bigl(D^{\rm tan}_{ij,a}+D^{\rm tan}_{aj,i}\bigr)\partial_j(\eta_i\eta_a)\,,   
\end{align*}
 a total
derivative. Its antisymmetric part is
\begin{equation}
 f_{\rm SO}^{(2)}=\cD^{\rm SO}_{cj}\,
 \hat{\mathbf e}_c\cdot(\eta\times\partial_j\eta)\,,
 \quad \cD^{\rm SO}_{cj}=\frac12\epsilon_{cia}D^{\rm tan}_{ij,a}\,.
 \label{eq:locked-density}
\end{equation}
This is the locked spin--orbital projection of the quadratic mixed response.
The full tensor $D_{ij,a}$ contains more
information than $\cD^{\rm SO}$; its symmetric tangent part is observable
for unlocked fluctuations (Sec.~\ref{sec:spirals}).

 \section{Phase-space Berry-curvature description of the mixed DMI}
\label{sec:phasespace}

The Berry-phase theory of the spin DMI~\cite{Freimuth2013} describes electrons in a slowly varying texture as wave packets in the phase space of position $\mathbf R$ and momentum $\bk$. The Berry curvature of this phase space has four blocks: $\Omega^{RR}$, $\Omega^{Rk}$, $\Omega^{kR}=-(\Omega^{Rk})^{\mathsf T}$, and $\Omega^{kk}$. The block $\Omega^{kk}$ is the usual momentum-space curvature that drives the anomalous Hall effect; $\Omega^{RR}$ is the emergent magnetic field of the texture; and the mixed block $\Omega^{Rk}$, together with the corresponding Berry energy, gives the DMI. In this section, we extend this picture for two independent textures and show that the mixed DMI has a natural geometric meaning.

\subsection{Phase-space blocks for two textures}

With two textures, the position dependence enters through two fields, $\lambda(\br)=(\mvec(\br),\nvec(\br))$. It is convenient to work in the extended parameter space with coordinates $x^\mu\in\{m_i,n_a,k_j\}$ and vertices $\Gamma_\mu=\partial_\mu h$, i.e., $\Gamma_{m_i}=\Gamma^{\rm L}_i$, $\Gamma_{n_a}=\Gamma^{\rm S}_a$, and $\Gamma_{k_j}=v_j$. For a band $n$, we define the Berry connection $A^n_\mu=\ii\langle u_n|\partial_\mu u_n\rangle$, the Berry curvature $\Omega^n_{\mu\nu}=\partial_\mu A^n_\nu-\partial_\nu A^n_\mu$, and the Berry energy $E^n_{\mu\nu}=\ImPart\langle\partial_\mu u_n|(h-\eps_n)|\partial_\nu u_n\rangle$. Pulled back to real space, the curvature blocks of Ref.~\cite{Freimuth2013} become:
\begin{align}
\Omega^{R_ik_j}&=\partial_im_b\,\Omega_{m_bk_j}+\partial_in_a\,\Omega_{n_ak_j}\,,\label{eq:Rk}\\
 \Omega^{R_iR_j}&=\partial_im_b\,\partial_jm_c\,\Omega_{m_bm_c}
 +\partial_in_a\,\partial_jn_c\,\Omega_{n_an_c}\nonumber\\
 &\quad+\bigl(\partial_im_b\,\partial_jn_a-\partial_jm_b\,\partial_in_a\bigr)\Omega_{m_bn_a}\,.\label{eq:RR}
\end{align}
The last term of Eq.~\eqref{eq:RR} is a cross block without single-texture analogue. It is an emergent field generated jointly by the orbital and the spin texture, and its source-space content is the Berry curvature $\Omega_{m_bn_a}$ in the plane of the two order parameters. Now, we show how this cross curvature and the two $Rk$ curvatures combine in the mixed DMI.

\subsection{The mixed DMI as a curl in field space}

The first-gradient part of the grand potential of a slowly varying texture can be written as
\begin{equation}
 \Omega^{(1)}=\int\dif^dr\,\bigl[\mathcal P^{\rm L}_{ij}(\lambda)\,\partial_jm_i
 +\mathcal P^{\rm S}_{aj}(\lambda)\,\partial_jn_a\bigr]\,,
 \label{eq:first-gradient}
\end{equation}
where the \emph{connections} $\mathcal P^{\rm L}$ and $\mathcal P^{\rm S}$ are functions of the full local uniform state $\lambda=(\mvec,\nvec)$. Equation~\eqref{eq:first-gradient} is the unexpanded first-gradient functional (exact in the field amplitudes within the first-gradient approximation). For a pure orbital or spin texture, its local densities are:
\begin{align}
 f_{\rm L}^{\rm loc}&=D^{\rm L}_{ij}\,\hat{\mathbf e}_i\cdot(\mvec\times\partial_j\mvec)\,,\label{eq:local-fL}\\
 f_{\rm S}^{\rm loc}&=D^{\rm S}_{aj}\,\hat{\mathbf e}_a\cdot(\nvec\times\partial_j\nvec)\,.\label{eq:local-fS}
\end{align}
The mixed coefficient appears only after Taylor expansion about a fixed reference and integration by parts, as in Eq.~\eqref{eq:fmix}. In the phase-space language, the connections are the Brillouin-zone integrals of the field--momentum components of the \emph{grand-potential-weighted two-form}:
\begin{align}
\Pi_{\mu\nu}&=\sum_n\bigl[f_\beta(\eps_n)E^n_{\mu\nu}+g_\beta(\eps_n)\Omega^n_{\mu\nu}\bigr]\nonumber\\
 &=\sum_{n\ne m}\Phi_\beta(\eps_n,\eps_m)\,\ImPart\bigl[(\Gamma_\mu)_{nm}(\Gamma_\nu)_{mn}\bigr]\,,
 \label{eq:Pi}
\end{align}
namely,
\begin{align*}
    \mathcal P^{\rm L}_{ij}& =\kint~\Pi_{m_ik_j}\,,\\
    \mathcal P^{\rm S}_{aj}&=\kint~\Pi_{n_ak_j}\,.
\end{align*}
The first form of Eq.~\eqref{eq:Pi} is the band-resolved form of Eq.~\eqref{eq:berry-bandwise}. The second, the pair form, shows that $\Pi$ is regular even where bands cross. Comparing Eq.~\eqref{eq:first-gradient} with Eq.~\eqref{eq:local-fL} for a pure orbital texture gives 
\begin{align*}
    \mathcal P^{\rm L}_{ij}=\epsilon_{cbi}m_bD^{\rm L}_{cj}\,,
\end{align*}
and, likewise,
\begin{align*}
   \mathcal P^{\rm S}_{aj}=\epsilon_{cba}n_bD^{\rm S}_{cj}\,, 
\end{align*}
on the tangent spaces.

On the other hand, we can expand the connections in Eq.~\eqref{eq:first-gradient} to first order in $\delta\lambda$ around the reference to produce two cross terms: $(\partial_{m_i}\mathcal P^{\rm S}_{aj})\,\delta m_i\,\partial_j\delta n_a$ and $(\partial_{n_a}\mathcal P^{\rm L}_{ij})\,\delta n_a\,\partial_j\delta m_i$. Integrating the second by parts, and comparing with Eq.~\eqref{eq:fmix}, we obtain:
\begin{equation}
 D_{ij,a}=\partial_{m_i}\mathcal P^{\rm S}_{aj}-\partial_{n_a}\mathcal P^{\rm L}_{ij}\,.
 \label{eq:curl}
\end{equation}
Therefore, the mixed DMI is the \emph{curl} of the two first-gradient connections in the space of the two fields. It is invariant under the gauge freedom $\mathcal P^{\rm L}_{ij}\to\mathcal P^{\rm L}_{ij}+\partial_{m_i}\chi_j$, $\mathcal P^{\rm S}_{aj}\to\mathcal P^{\rm S}_{aj}+\partial_{n_a}\chi_j$, which changes $\Omega^{(1)}$ only by a total derivative. This fixes the level of each object. The local coefficients $D^{\rm L}$ and $D^{\rm S}$ belong to the connections: they change under this gauge freedom, and only their loop integrals and the cone coefficients $K^{\rm L}_j$ and $K^{\rm S}_j$ of Sec.~\ref{sec:spirals} are gauge invariant. For each gradient direction $j$, all gauge-invariant first-gradient coefficients are blocks of one curvature on $\mathbb S^2_m\times\mathbb S^2_n$, the field-space curl of $(\mathcal P^{\rm L},\mathcal P^{\rm S})$: its orbital--orbital and spin--spin blocks give $K^{\rm L}_j$ and $K^{\rm S}_j$, and its orbital--spin block is $D_{ij,a}$. We can insert the relations between $\mathcal P$ and the diagonal coefficients to obtain:
\small
\begin{equation}
 D^{\rm tan}_{ij,a}=P^{\rm L}_{ii'}P^{\rm S}_{aa'}
 \Bigl[\epsilon_{cba'}n_{0b}\,\partial_{m_{i'}}D^{\rm S}_{cj}
 -\epsilon_{cbi'}m_{0b}\,\partial_{n_{a'}}D^{\rm L}_{cj}\Bigr]\,.
 \label{eq:curl-diagonal}
\end{equation}
\normalsize
This equation gives a physical picture of the mixed DMI: it measures how the spin DMI changes when the orbital field is tilted, minus how the orbital DMI changes when the spin field is tilted. 

\subsection{Bianchi identity and the three-form}

Equation~\eqref{eq:curl} contains derivatives of Berry curvatures with respect to the fields. Their structure is fixed by the \emph{Bianchi identity}. Because $\Omega^n=\dif A^n$ locally, its exterior derivative vanishes, $\dif\Omega^n=0$, i.e.,
\begin{equation}
 \partial_{m_i}\Omega^n_{n_ak_j}-\partial_{n_a}\Omega^n_{m_ik_j}
 =-\partial_{k_j}\Omega^n_{m_in_a}\,.
 \label{eq:bianchi}
\end{equation}
In the language of Eqs.~\eqref{eq:Rk} and \eqref{eq:RR}: the field-space curl of the two $Rk$ curvatures equals the momentum derivative of the cross $RR$ curvature. The curvature part of the mixed DMI is, therefore, governed by the Berry curvature in the plane of the two order parameters.

This observation can be turned into a statement for the full coefficient. If we add to Eq.~\eqref{eq:curl} the term $\kint\partial_{k_j}\Pi_{m_in_a}$, which vanishes because $\Pi$ is smooth and periodic in $\bk$, it completes the curl to an exterior derivative:
\begin{align}
 D_{ij,a}&=\kint(\dif\Pi)_{m_in_ak_j}\nonumber\\
 &=\kint\bigl[\partial_{m_i}\Pi_{n_ak_j}
 -\partial_{n_a}\Pi_{m_ik_j}\nonumber\\
 &\quad+\partial_{k_j}\Pi_{m_in_a}\bigr]\,,\nonumber\\ 
 (\dif\Pi)_{m_in_ak_j}&=\mathcal W_{m_ik_jn_a}\,.
 \label{eq:D-dPi}
\end{align}
Here, $\mathcal W$ is the integrand of the three-band formula~\eqref{eq:mixed-bloch}, which we showed to be totally antisymmetric in its three legs. The equality of $\dif\Pi$ and $\mathcal W$ holds at every $\bk$. It is proven in the SM in two independent ways. Therefore, the mixed DMI is the Brillouin-zone integral of a \emph{three-form} on the extended parameter space $(\mvec,\nvec,\bk)$, with one leg in orbital-field space, one in momentum space, and one in spin-field space. Unlike the field--momentum components of $\Pi$, this component is not a block of the $(\mathbf R,\bk)$ phase space of Ref.~\cite{Freimuth2013}. Pulled back to real space, a form with two field legs requires two gradients, and the mixed DMI enters at first order through the expansion about the reference. This parallels the diagonal case one degree higher: $D^{\rm L}$ and $D^{\rm S}$ are integrals of components of the two-form $\Pi$ with one field leg and one momentum leg (Freimuth's~\emph{et~al}. \cite{Freimuth2013} $Rk$ components), while the mixed DMI is an integral of a component of $\dif\Pi$.

For non-degenerate bands, the three-form has the band representation:
\begin{multline}
 \mathcal W_{\alpha\kappa\beta}=\sum_n\Bigl\{f_\beta(\eps_n)\bigl[\tfrac12\dif\eps_n\wedge\Omega^n-\mathcal C^n\bigr]_{\alpha\kappa\beta}\\
 -f'_\beta(\eps_n)\bigl[\dif\eps_n\wedge E^n\bigr]_{\alpha\kappa\beta}\Bigr\}\,,
 \label{eq:band-three-form}
\end{multline}
with $(\alpha,\kappa,\beta)=(m_i,k_j,n_a)$, 
\begin{align*}
    (a\wedge B)_{\mu\nu\rho}=a_\mu B_{\nu\rho}+a_\nu B_{\rho\mu}+a_\rho B_{\mu\nu}\,,
\end{align*}
and $\mathcal C^n$ the antisymmetric three-form built from the interband matrix elements of all three vertices (defined in the SM). Three features distinguish Eq.~\eqref{eq:band-three-form} from the diagonal DMI, Eq.~\eqref{eq:berry-bandwise}.
\begin{enumerate}
\item The grand-potential weight $g_\beta$ is absent. In $\dif\Pi$, it would multiply $\dif\Omega^n$, which vanishes by the Bianchi identity. Therefore, the mixed DMI has no logarithmic term: it is a Fermi-sea quantity weighted by $f_\beta$ plus a Fermi-surface quantity weighted by $f'_\beta$.
\item The cross curvature enters explicitly. The term 
\begin{align*}
    \tfrac12f_\beta\,\dif\eps_n\wedge\Omega^n\,,
\end{align*}
contains
\begin{align*}
 -\tfrac12f_\beta(\eps_n)\,v^n_j\,\Omega^n_{m_in_a}\,,   
\end{align*}
with $v^n_j=(v_j)_{nn}$: electrons moving along $j$ carry the Berry curvature of the $(\mvec,\nvec)$ plane, and a texture with $\delta m_i\,\partial_j\delta n_a\neq0$ couples to it. For a band that is isolated over the whole Brillouin zone, the Bianchi identity and an integration by parts, with $\partial_{k_j}g_\beta(\eps_n)=-f_\beta(\eps_n)v^n_j$, convert the $g_\beta$-weighted curvature curl of Eq.~\eqref{eq:curl} into the velocity-weighted cross curvature:
\begin{align*}
 -\kint f_\beta(\eps_n)v^n_j\Omega^n_{m_in_a}\,.   
\end{align*}
\item The $kk$ block does not enter at first order in gradients, as for the single-texture DMI. It appears only at second order, together with the $RR$ block, in the topological charge of skyrmions~\cite{Freimuth2013}.
\end{enumerate}

Equation~\eqref{eq:band-three-form} is an algebraic identity at each $\bk$ if the individual bands are locally isolated. At a band crossing, the representation that remains valid is the complete three-band divided-difference expression in Eq.~\eqref{eq:mixed-bloch}, equivalently the resolvent/projector formulation. This includes degeneracies in the mixed space of momentum and field direction, such as the mixed Weyl points of Ref.~\cite{Hanke2017mixedWeyl}, at which the band-resolved Berry curvatures are singular. 

\section{\texorpdfstring{The $t_{2g}$ model}{The t2g model}}
\label{sec:t2g}

\subsection{Hamiltonian and parameters}

We use the square-lattice $t_{2g}$ model of Ref.~\cite{ChenGo2024b}, extended by spin exchange and SOC. In the basis $(|xy\rangle,|yz\rangle,|zx\rangle)\otimes(\ket{\uparrow},\ket{\downarrow})$, and with $s_x=\sin k_xa$, $c_x=\cos k_xa$, the orbital energies are given by:
\begin{align}
 \eps_{xy}&=E_\parallel-2t_\pi(c_x+c_y)\,,\nonumber\\
 \eps_{yz}&=E_\perp-2t_\pi c_y-2t_\delta c_x\,,\nonumber\\
 \eps_{zx}&=E_\perp-2t_\pi c_x-2t_\delta c_y\,.
 \label{eq:t2g-dispersions}
\end{align}
The inversion-even dispersions follow from the Slater--Koster nearest-neighbour two-centre integrals~\cite{SlaterKoster1954} of $t_{2g}$ orbitals on a square lattice. The in-plane orbital $xy$ has on-site energy $E_\parallel$ and forms $\pi$ bonds along both axes, while each out-of-plane orbital forms a $\pi$ bond along the axis in its own plane and a weak $\delta$ bond along the other. The kinetic matrix is defined as:
\begin{equation}
 H_{\rm kin}(\bk;\gamma)=\begin{pmatrix}
 \eps_{xy}&2\ii\gamma s_x&2\ii\gamma s_y\\
 -2\ii\gamma s_x&\eps_{yz}&0\\
 -2\ii\gamma s_y&0&\eps_{zx}
 \end{pmatrix}\,.
 \label{eq:t2g-kin}
\end{equation}
The amplitude $\gamma$ describes interorbital hopping that is allowed only when the mirror symmetry $z\to-z$ is broken, as occurs at a surface or interface. It is odd in $\bk$, and produces an orbital Rashba texture~\cite{Park2011ORE,Park2012ORE,Go2017ORE}: states at $\pm\bk$ acquire opposite in-plane orbital polarizations. It plays for the orbital degree of freedom the role that the Rashba SOC plays for spin. The full Hamiltonian is given by:
\begin{multline}
 h(\bk;\mvec,\nvec)=H_{\rm kin}(\bk;\gamma)\otimes\id_2
 +J_{\rm L}\,\mvec\cdot\ellop\otimes\id_2\\
 +\frac{J_{\rm S}}2\,\id_3\otimes\nvec\cdot\sigop
 +H_{\rm SO}-\mu\id_6\,.
 \label{eq:t2g-full}
\end{multline}
We split the SOC relative to the reference direction $\nvec_0$ of the spin field. Let us define $\ell_n=\nvec_0\cdot\ellop$, $\sigma_n=\nvec_0\cdot\sigop$, and assume that the SOC term is given by:
\begin{equation}
 H_{\rm SO}=\xi_\parallel\,\ell_n\sigma_n
 +\xi_\perp\bigl(\ellop\cdot\sigop-\ell_n\sigma_n\bigr)\,.
 \label{eq:t2g-HSO}
\end{equation}
The longitudinal part $\xi_\parallel$ conserves the spin projection on $\nvec_0$, and the transverse part $\xi_\perp$ flips it. We treat them as separate parameters because they play different symmetry roles. The split refers to the fixed reference $\nvec_0$, and is held constant when the fields vary. Isotropic atomic SOC, $\lambda\,\ellop\cdot\sigop$, is the line $\xi_\parallel=\xi_\perp=\lambda$ and does not depend on $\nvec_0$. For $\nvec_0=\hat{\mathbf z}$, $\xi_\parallel$ and $\xi_\perp$ are the spin-conserving coupling $\lambda_c\ell_z\sigma_z$ and the spin-flip coupling $\lambda_f(\ell_x\sigma_x+\ell_y\sigma_y)$ of the crystal frame.

Unless stated otherwise, we use $E_\parallel=1.6$, $E_\perp=1.0$, $t_\delta=0.1$, $t_\pi=0.5$, $J_{\rm L}=J_{\rm S}=1$, $\gamma=0.02$, $\xi_\parallel=\xi_\perp=0.08$ and $k_{\rm B}T=0.025$, with energies in eV and $a=\hbar=1$. Coefficients are quoted in meV/\AA\ for a lattice constant of $a=1$~\AA, as in Ref.~\cite{ChenGo2024b}. 


With $J_{\rm S}=1$~eV, each spinless feature at $\mu$ appears twice in $D^{\rm L}$, near $\mu\pm J_{\rm S}/2$ [Eq.~\eqref{eq:Heffsector}]. The Fermi energy, $\mu= E_F$, is scanned over the whole band, $-2\le E_F\le4.6$~eV, with $N_k=241$ points per direction ($N_k=181$ for parameter families and $N_k=121$ for the scans in $\theta$ and $\xi_\perp$); band-resolved quantities and Brillouin-zone maps are shown at $E_F=2.7$~eV. At the working point, these meshes reproduce the converged coefficients to better than $10^{-4}$~meV/\AA, and between $k_{\rm B}T=0.025$ and $0.003$~eV the orbital DMI and the mixed quadratures change by at most $11\%$, the antisymmetric quadrature by less than $0.5\%$, while the spin DMI, which is close to a zero there, changes from $-0.002$ to $-0.003$~meV/\AA~(SM, Sec.~6.8). We consider collinear states, in which the orbital and spin fields point along a common direction in the $yz$ plane:
\begin{equation}
 \mvec_0=\nvec_0=(0,\sin\theta,\cos\theta)\,,\hspace{0.2 cm} \mathbf t=(0,-\cos\theta,\sin\theta)\,,
 \label{eq:collinear-reference}
\end{equation}
with $\mathbf t$ and $\hat{\mathbf x}$ spanning the common tangent plane. At these collinear states the additive coefficient $D^{\rm L+S}$ is well defined, the SOC splits into a part longitudinal and a part transverse to both fields, and for $\xi_\perp=0$, the longitudinal SOC acts in the two spin sectors as the orbital fields $J_{\rm L}\pm\xi_\parallel$ [cf.~Eq.~\eqref{eq:Heffsector}]. Unless stated otherwise, $\theta=45^\circ$, the generic case in which all symmetry-allowed coefficients are non-zero (Sec.~\ref{subsec:symmetry}). We evaluate the diagonal coefficients $D^X_{xy}$; the rotation about $\hat{\mathbf x}$ with a gradient along $\hat{\mathbf y}$, that turns the common field within the $yz$ plane, and $D^X_{tx}$, for $X=\mathrm L,\mathrm S$. We also analyse the two \emph{mixed quadratures} that are allowed at these states:
\begin{gather}
 C^{(x)}_{\rm mix}=\tfrac12\bigl(D_{tx,x}-D_{xx,t}\bigr)\,,\nonumber\\
 S^{(y)}_{\rm mix}=-\tfrac12\bigl(D_{ty,t}+D_{xy,x}\bigr)\,.
 \label{eq:collinear-quadratures}
\end{gather}
In the language of Sec.~\ref{sec:spirals}, $C^{(x)}_{\rm mix}$ is the antisymmetric quadrature for orbital and spin cones about the common axis that propagates along $\hat{\mathbf x}$. It equals the locked coefficient $\cD^{\rm SO}_{nx}$. $S^{(y)}_{\rm mix}$ is the symmetric quadrature for propagation along $\hat{\mathbf y}$, Eq.~\eqref{eq:quadratures}.

\begin{figure*}[t]
 \centering
 \includegraphics[width=0.8\textwidth]{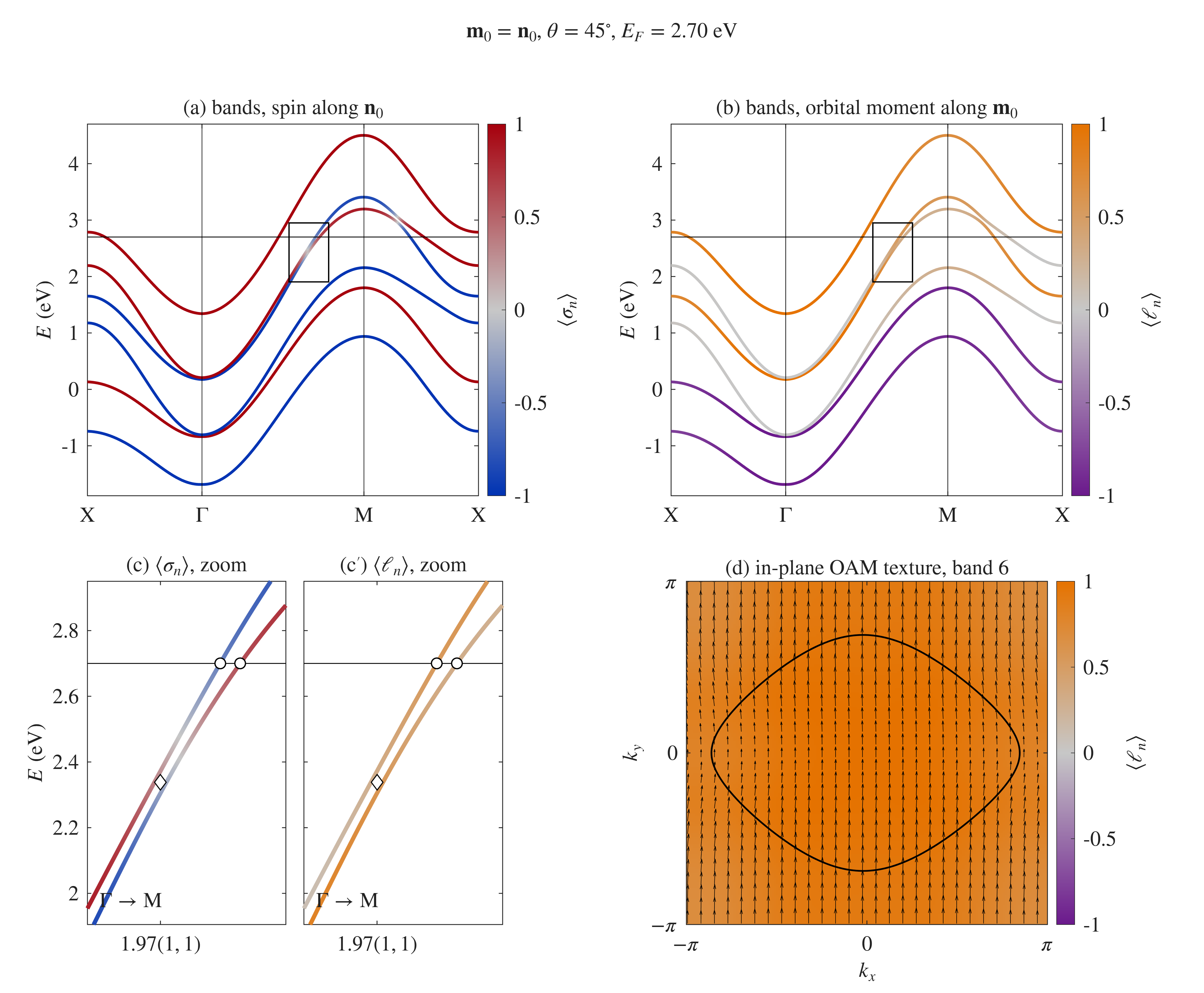}
 \caption{The $t_{2g}$ model at the baseline parameters and the collinear state $\mvec_0=\nvec_0=\nvec_0(45^\circ)$. (a) Bands along X--$\Gamma$--M--X coloured by the spin polarization $\langle\sigma_n\rangle$ along the common field; the horizontal line is $E_F=2.7$~eV. (b) The same bands coloured by the orbital polarization $\langle\ell_n\rangle$. (c), (c$'$) Zoom of the rectangles in (a) and (b): bands 4 and 5 along $\Gamma$--M around their spin-mixing avoided crossing (diamond) and their Fermi crossings (circles), coloured by $\langle\sigma_n\rangle$ and $\langle\ell_n\rangle$. Across this window, the two bands exchange both their spin and their orbital polarization. It is the region that generates the spin and the mixed DMI. (d) Orbital texture of band 6, in-plane components (arrows) and $\langle\ell_n\rangle$ (colour), with its Fermi line at $E_F=2.7$~eV.}
 \label{fig:t2g-overview}
\end{figure*}

Figure~\ref{fig:t2g-overview} gives an overview. Since $J_{\rm S}=1$~eV is much larger than the SOC, the spectrum consists basically of two copies of the three-band orbital problem, displaced by $J_{\rm S}$ and almost fully spin polarized along the common field [panel~(a)]. Because the orbital field is parallel to the spin field, the orbital polarization is tied to the orbital character [panel~(b)]: at $\Gamma$, bands 3 and 5 carry $\langle\ell_n\rangle\approx0$, and the others $\pm0.99$. Bands 3 and 5 correspond to the orbital state oriented along the common field. This state is of pure $d_{xy}$ character only at $\theta=0$; and at $\theta=45^\circ$ an almost equal-weight combination of $d_{xy}$ and $d_{zx}$, because the crystal-field splitting at $\Gamma$, $0.2$~eV, is small compared with $J_{\rm L}$. The bands that matter at $E_F=2.7$~eV are bands 4, 5 and 6. Along $\Gamma$--M, bands 4 and 5 have opposite spin and cross at $\xi_\perp=0$. The transverse SOC opens an avoided crossing of $67$~meV at $\bk\approx(1.97,1.97)$, $E\approx2.34$~eV, at which the two partners are spin mixed, $\langle\sigma_n\rangle=\mp0.27$, and carry different orbital moments, $\langle\ell_n\rangle=0.59$ and $0.32$, through the $\gamma$-induced hybridization of $d_{xy}$ with $d_{yz}$ and $d_{zx}$. The Fermi level cuts both partners just above it, at $(2.20,2.20)$ and $(2.28,2.28)$. Panels~(c) and (c$'$) magnify this region. Between $\bk=(1.73,1.73)$ and $(2.42,2.42)$, the two bands exchange their spin polarization, from $\langle\sigma_n\rangle=\mp0.82$ to $\pm0.72$, and their orbital polarization, from $\langle\ell_n\rangle=0.81$ and $0.12$ to $0.28$ and $0.59$, respectively. The Fermi level cuts the pair inside this window. This is the critical region of the band-resolved spin and mixed DMI (Sec.~\ref{subsec:numerics}). Band 6 is spin pure, polarized parallel to the common field, and crosses the Fermi level at $(2.66,0)$ and $(1.48,1.48)$. Around X the orbitally polarized pair (5,6), $\langle\ell_n\rangle=0.02$ and $0.80$, straddles the Fermi level. Panel~(d) shows the orbital texture of band 6, polarized along the common field with $\langle\ell_n\rangle$ between $0.6$ and $1$, and with an in-plane orbital Rashba texture odd in $\bk$.

\subsection{Symmetry and parity rules}
\label{subsec:symmetry}

The model has a fourfold rotation axis along $\hat{\mathbf z}$, and mirror planes containing it. At the collinear reference $\mvec_0=\nvec_0=+\hat{\mathbf z}$, the combinations of these mirrors with time reversal leave the reference invariant. Their consequences for the diagonal tensors are the usual interfacial (C$_{4v}$) form, $D^X_{xx}=D^X_{yy}=0$, and $D^X_{xy}=-D^X_{yx}$, for $X\in \{\mathrm L,\mathrm S,\mathrm{L+S}\}$~\cite{ChenGo2024b}. For the ambient mixed tensor, they leave four independent invariants:
\begin{gather}
 \kappa_1=D_{xx,z}=D_{yy,z}\,,\quad \kappa_2=D_{xz,x}=D_{yz,y}\,,\nonumber\\
 \kappa_3=D_{zx,x}=D_{zy,y}\,,\quad \kappa_4=D_{zz,z}\,,
 \label{eq:mixed-C4v}
\end{gather}
which correspond to the energy densities:
\begin{align*}
    \delta m_x\partial_x\delta n_z+\delta m_y\partial_y\delta n_z\,,\\
    \delta m_x\partial_z\delta n_x+\delta m_y\partial_z\delta n_y\,, \\
    \delta m_z(\partial_x\delta n_x+\partial_y\delta n_y)\,,\\
    \text{and}~~\delta m_z\partial_z\delta n_z\,,
\end{align*}
respectively. In a two-dimensional system, there are no $z$ gradients, so $\kappa_2$ and $\kappa_4$ do not enter the energy.

Three internal relations provide parameter parities. First, $h(\bk;-\gamma)=h(-\bk;\gamma)$. Therefore, all first-gradient coefficients are odd in $\gamma$ and vanish without inversion breaking at every reference. Second, a spin rotation by $\pi$ about $\nvec_0$ reverses the transverse spin operators, and hence $\xi_\perp$; and leaves $\xi_\parallel$, the hopping and the orbital exchange invariant for every $\mvec_0$. Thus, the orbital DMI is even, and the spin DMI is odd in $\xi_\perp$. The mixed components with a spin index tangent to $\nvec_0$ are the only ones that enter the energy of a texture, and each of them is odd in $\xi_\perp$. Without transverse SOC, the spin projection on $\nvec_0$ is conserved; the spin DMI and the tangent mixed tensor then vanish, and $\xi_\parallel$ acts on each spin sector as an additional orbital field $\pm\xi_\parallel\nvec_0$. Third, the orbital matrix $\Gamma_o=\mathrm{diag}(1,-1,-1)$ maps $H_{\rm kin}(\bk;\gamma)$ to $H_{\rm kin}(-\bk;\gamma)$, leaves $\ell_z$ invariant, and reverses $\ell_x$ and $\ell_y$. Therefore, in the case where $\mvec_0=\hat{\mathbf z}$, it adds a parity that depends on the orbital index. No relation reverses $\xi_\parallel$ alone, and none of the coefficients has a defined general parity in $\xi_\parallel$.

At the aligned reference $+\hat{\mathbf z}$, the two frames coincide $\xi_\perp=\lambda_f$, and the three relations combine with the point group into the rules of Table~\ref{tab:parity}. The spin DMI vanishes without spin-flip SOC, while the orbital DMI is non-zero already without SOC~\cite{ChenGo2024b}.

The non-zero mixed invariants $\kappa_1$ and $\kappa_3$ are even and odd in $\xi_\perp$, respectively. The tangent projection at $+\hat{\mathbf z}$ keeps only $i,a\in\{x,y\}$, where all ambient components vanish. Therefore, the physical mixed response, and with it $\cD^{\rm SO}$, vanishes at this reference. This statement is specific to the point group C$_{4v}$. When the common field is tilted into the $yz$ plane, $\mvec_0=\nvec_0=(0,\sin\theta,\cos\theta)$ as in the numerics section below, the only remaining point-group symmetry is the magnetic mirror $M_x\mathcal T$ (the mirror $x\to-x$ combined with time reversal), which fixes every direction in the $yz$ plane. Then, a mixed term $D_{ij,a}\delta m_i\partial_j\delta n_a$ is allowed only if its indices contain an even number of $x$'s. For a diagonal term, $D^X_{cj}\hat{\mathbf e}_c\cdot(\mvec\times\partial_j\mvec)$, the cross product adds a sign, and the number of indices among $c\neq x$ and $j=x$ must be even. With the tangent axes $\mathbf t=(0,-\cos\theta,\sin\theta)$ and $\hat{\mathbf x}$, this allows $D^X_{xy}$ and $D^X_{tx}$, as well as the four mixed components $D_{tx,x}$, $D_{xx,t}$, $D_{ty,t}$, and $D_{xy,x}$, all odd in $\xi_\perp$. These allowed mixed components combine into the quadratures of Eq.~\eqref{eq:collinear-quadratures}. At $\theta=90^\circ$, the unitary mirror $M_y$ fixes $\hat{\mathbf y}$ and additionally forbids $D^X_{tx}$, $D_{ty,t}$, and $D_{xy,x}$. For general $\theta$, it relates $\theta$ and $180^\circ-\theta$ (see SM, Section 6.1). 
\begin{table*}
 \caption{Symmetry constraints in the $t_{2g}$ model. Odd (even) denotes a sign change (invariance) under the indicated parameter reversal. The $\gamma$ and $\xi_\perp$ parities hold at every reference; $w$ and $n$ denote spin indices tangent and parallel to $\nvec_0$.}
 \label{tab:parity}
 \centering
 \small
 \begin{tabular}{@{}llll@{}}
 \toprule
 \parbox[t]{0.20\textwidth}{\raggedright Response} &
 \parbox[t]{0.10\textwidth}{\raggedright $\gamma\to-\gamma$} &
 \parbox[t]{0.10\textwidth}{\raggedright $\xi_\perp\to-\xi_\perp$} &
 \parbox[t]{0.48\textwidth}{\raggedright Consequences} \\
 \midrule
 \parbox[t]{0.20\textwidth}{\raggedright $D^{\rm L}_{ij}$} & odd & even &
 \parbox[t]{0.48\textwidth}{\raggedright $D^{\rm L}_{ij}=0$ at $\gamma=0$; at $+\hat{\mathbf z}$: $D^{\rm L}_{xx}=D^{\rm L}_{yy}=0$, $D^{\rm L}_{xy}=-D^{\rm L}_{yx}$.} \\
 \parbox[t]{0.20\textwidth}{\raggedright $D^{\rm S}_{ij}$} & odd & odd &
 \parbox[t]{0.48\textwidth}{\raggedright $D^{\rm S}_{ij}=0$ at $\gamma=0$ or $\xi_\perp=0$; same tensor form at $+\hat{\mathbf z}$.} \\
 \parbox[t]{0.20\textwidth}{\raggedright $D^{\rm L+S}_{ij}$ ($\mvec_0=\nvec_0$)} & odd & none &
 \parbox[t]{0.48\textwidth}{\raggedright Sum of the two diagonal channels.} \\
 \parbox[t]{0.20\textwidth}{\raggedright $D_{ij,w}$ (tangent)} & odd & odd &
 \parbox[t]{0.48\textwidth}{\raggedright Zero at $\gamma=0$ or $\xi_\perp=0$; only these enter the energy.} \\
 \parbox[t]{0.20\textwidth}{\raggedright $D_{ij,n}$ (longitudinal)} & odd & even &
 \parbox[t]{0.48\textwidth}{\raggedright Ambient only.} \\
 \parbox[t]{0.20\textwidth}{\raggedright $\cD^{\rm SO}_{cj}$ ($\mvec_0=\nvec_0$)} & odd & odd &
 \parbox[t]{0.48\textwidth}{\raggedright Built from tangent components.} \\
 \midrule
 \parbox[t]{0.20\textwidth}{\raggedright At $+\hat{\mathbf z}$: $\kappa_1=D_{xx,z}$} & odd & even &
 \parbox[t]{0.48\textwidth}{\raggedright Symmetry allowed (ambient).} \\
 \parbox[t]{0.20\textwidth}{\raggedright At $+\hat{\mathbf z}$: $\kappa_3=D_{zx,x}$} & odd & odd &
 \parbox[t]{0.48\textwidth}{\raggedright Symmetry allowed (ambient); vanishes at $\xi_\perp=0$.} \\
 \parbox[t]{0.20\textwidth}{\raggedright At $+\hat{\mathbf z}$: other slots, $\cD^{\rm SO}$} & -- & -- &
 \parbox[t]{0.48\textwidth}{\raggedright Zero by the combined point-group and parity rules; the tangent projection removes all allowed slots.} \\
 \parbox[t]{0.20\textwidth}{\raggedright At $\mvec_0=\nvec_0=(0,\sin\theta,\cos\theta)$: $C^{(x)}_{\rm mix}$, $S^{(y)}_{\rm mix}$} & odd & odd &
 \parbox[t]{0.48\textwidth}{\raggedright Allowed by $M_x\mathcal T$, which forbids $C^{(y)}_{\rm mix}$ and $S^{(x)}_{\rm mix}$; both vanish at $\theta=0$, $S^{(y)}_{\rm mix}$ also at $\theta=90^\circ$.} \\
 \bottomrule
 \end{tabular}
\end{table*}

\subsection{Symmetry-allowed Taylor structure}

At finite temperature, the response is analytic in small Hamiltonian
parameters wherever the contour (or Matsubara) representation of the
Fermi-function derivatives in terms of the resolvent $G(z)=(z-h)^{-1}$
is regular. This is the case wherever a contour in the strip $|\Im z|<\pi/\beta$
can be chosen to enclose the spectrum of $h$ without enclosing a pole
of $f_\beta(z)$. This is always possible finite $\beta$ (see SM, Section 2).

The symmetry rules constrain which Taylor powers can occur, but do not assert that the first allowed coefficient is non-zero. We expand around $(\xi_\parallel,\xi_\perp,\gamma)=(0,0,0)$ at an arbitrary fixed reference $(\mvec_0,\nvec_0)$. We hold the other model parameters and $\mu$ fixed. Each coefficient below is a normalized derivative of the \emph{full response}; in particular, it includes the implicit SOC dependence of the eigenstates and occupations. For the diagonal responses, the allowed expansions are given by:
\begin{align}
 D^{\rm L}_{ij}&=\gamma\sum_{p,q,r\ge0}o^{ij}_{pqr}
 \xi_\parallel^p\xi_\perp^{2q}\gamma^{2r}\,,\label{eq:taylor-L}\\
 o^{ij}_{pqr}&=\frac{\partial_{\xi_\parallel}^{p}\partial_{\xi_\perp}^{2q}\partial_\gamma^{2r+1}D^{\rm L}_{ij}|_0}{p!(2q)!(2r+1)!}\,,\nonumber\\
 D^{\rm S}_{ij}&=\gamma\xi_\perp\sum_{p,q,r\ge0}s^{ij}_{pqr}
 \xi_\parallel^p\xi_\perp^{2q}\gamma^{2r}\,,\label{eq:taylor-S}\\
 s^{ij}_{pqr}&=\frac{\partial_{\xi_\parallel}^{p}\partial_{\xi_\perp}^{2q+1}\partial_\gamma^{2r+1}D^{\rm S}_{ij}|_0}{p!(2q+1)!(2r+1)!}\,.\nonumber
\end{align}
Therefore, the spin response starts at order $\gamma\xi_\perp$: the longitudinal SOC alone does not produce a spin DMI, and it first enters through the cross term $\gamma\xi_\parallel\xi_\perp s^{ij}_{100}$. On the other hand, the orbital response allows a term already linear in $\gamma$ without SOC. At a common reference $\mvec_0=\nvec_0$, the additive coefficient inherits both even and odd powers of $\xi_\perp$:
\begin{equation}
 D^{\rm L+S}_{ij}=\gamma\sum_{p,n,r\ge0}u^{ij}_{pnr}\xi_\parallel^p\xi_\perp^n\gamma^{2r}\,,
 \label{eq:taylor-LS}
\end{equation}
where $u_{pnr}^{ij}=o_{p,n/2,r}^{ij}$ for even $n$, and $u_{pnr}^{ij}=s_{p,(n-1)/2,r}^{ij}$ for odd $n$. These coefficient identities express the sum rule of Eqs~\eqref{eq:taylor-L}--\eqref{eq:taylor-S}.

The mixed components with a spin index $w$ tangent to $\nvec_0$, and with them, the locked coefficient, are odd in $\xi_\perp$, while those with the longitudinal index $n$ are even,
\begin{align}
D_{ij,w}&=\gamma\xi_\perp\sum_{p,q,r\ge0}m^{\perp}_{pqr;ij,w}
 \xi_\parallel^p\xi_\perp^{2q}\gamma^{2r}\,,\label{eq:taylor-mixed-odd}\\
 D_{ij,n}&=\gamma\sum_{p,q,r\ge0}m^{\parallel}_{pqr;ij}
 \xi_\parallel^p\xi_\perp^{2q}\gamma^{2r}\,,\label{eq:taylor-mixed-even}\\
 \cD^{\rm SO}_{cj}&=\gamma\xi_\perp\sum_{p,q,r\ge0}k^{cj}_{pqr}
 \xi_\parallel^p\xi_\perp^{2q}\gamma^{2r}\quad(\mvec_0=\nvec_0)\,,\label{eq:taylor-locked}
\end{align}
with coefficients defined analogously as in Eq.~\eqref{eq:taylor-S} and Eq.~\eqref{eq:taylor-L}, respectively. Therefore, the mixed coupling that enters the energy of a texture is, at least, linear in the transverse SOC at every reference. At the aligned $+\hat{\mathbf{z}}$ reference, the orbital-index parity removes all tangent components, and $\cD^{\rm SO}$ and all of its Taylor coefficients vanish. The SM provides the full covariance proofs and the general channel-resolved extension. These are fixed-$\mu$ expansions; a fixed-density expansion would additionally require the density constraint to determine $\mu$ as the SOC parameters vary.

\section{Two independent spirals}
\label{sec:spirals}

A uniform state carries no gradient and hence no chiral energy. In contrast, a spiral has a gradient, and its chiral energy is linear in its signed wave vector $q$. By Eq.~\eqref{eq:first-gradient}, the first-gradient energy of any texture is given by:
\begin{align*}
 \int\, \mathrm{d}^dr\,(\mathcal P^{\rm L}_{ij}\partial_jm_i+\mathcal P^{\rm S}_{aj}\partial_jn_a)\,, 
 \end{align*}
 with connections $\mathcal P^{\rm X}$ taken at the \emph{local} uniform state. We use this to contrast the diagonal and the mixed couplings in two settings. First, small cones of the two fields about a common collinear axis, in which all coefficients refer to one reference state. Second, large-angle locked spirals, in which the local coefficients vary along the texture. We take a common reference $\mvec_0=\nvec_0$, with tangent axes $(\mathbf u_1,\mathbf u_2)$ such that $\mathbf u_1\times\mathbf u_2=\nvec_0$, and let both cones propagate along $\hat{\mathbf e}_j$:
\begin{align}
 \mvec&=c_{\rm L}\nvec_0+s_{\rm L}\bigl(\cos\varphi_{\rm L}\,\mathbf u_1+\sin\varphi_{\rm L}\,\mathbf u_2\bigr)\,,\nonumber\\
 \nvec&=c_{\rm S}\nvec_0+s_{\rm S}\bigl(\cos\varphi_{\rm S}\,\mathbf u_1+\sin\varphi_{\rm S}\,\mathbf u_2\bigr)\,,
 \label{eq:two-spirals}
\end{align}
with cone openings $s_X=\sin\vartheta_X$, $c_X=\cos\vartheta_X$, phases $\varphi_{\rm L}=qx_j$, and $\varphi_{\rm S}=qx_j+\psi$. The cone angles may differ, and the relative phase $\psi$ is invariant under a common translation of both spirals.

\subsection{Diagonal energies are independent of the relative phase}

For one cone, the cross-gradient is given by:
\begin{equation}
 \mvec\times\partial_j\mvec=s_{\rm L}q\bigl[s_{\rm L}\nvec_0-c_{\rm L}(\cos\varphi_{\rm L}\,\mathbf u_1+\sin\varphi_{\rm L}\,\mathbf u_2)\bigr]\,,
 \label{eq:cross-products}
\end{equation}
and analogously for $\nvec$. The transverse part oscillates and averages to zero, leaving the orbital chirality vector $s_{X}^2q\,\nvec_0$ along the cone axis. The first-gradient energy per period is the loop integral: 
\begin{align}\label{eq:cone-functional}
    \frac{q}{2\pi}\oint\mathcal P^{\rm L}_{ij}\dif m_i\,,
\end{align}
around the cone. For a small cone, Stokes' theorem turns it into the flux of the field-space curl of the connection through a cap of area $\pi s_{\rm L}^2+O(s_{\rm L}^4)$. The expressions below are the leading small-cone terms:
\begin{gather}
 \overline f_{\rm L}=s_{\rm L}^2\,q\,K^{\rm L}_j+O(qs_{\rm L}^4)\,,\quad
 \overline f_{\rm S}=s_{\rm S}^2\,q\,K^{\rm S}_j+O(qs_{\rm S}^4)\,,\nonumber\\
 K^X_j=-\tfrac12\,\nabla_{\!S}\cdot \mathbf D^{X}_{(\cdot) j}\Big|_{\rm ref}\,,
 \label{eq:diagonal-average-energy}
\end{gather}
 where $\mathbf D^{\rm L}_{(\cdot) j}=D^{\rm L}_{cj}\mathbf {\hat{e}}_c$. The cone coefficient $K^X_j$ is minus one half the surface divergence, on the
unit sphere of field $X$, of the tangent vector field
$P_{\hat{\mathbf u}}\mathbf D^X_{(\cdot)j}(\hat{\mathbf u})$.
The divergence is evaluated at the reference direction of field $X$, with
the other field held at its own reference direction. For a direction-independent
micromagnetic DMI vector $\mathbf D^X_{0j}$, the tangent field is
$P_{\hat{\mathbf u}}\mathbf D^X_{0j}$; its surface divergence is
$-2\hat{\mathbf u}\cdot\mathbf D^X_{0j}$, so
$K^X_j=\hat{\mathbf u}\cdot\mathbf D^X_{0j}$, the usual axial component. $K^X_j$ measures how its tangent
coefficients turn with the field. None of these energies depends on $\psi$. Shifting the phase of one spiral changes where its oscillating components are, but not the average of its own chirality vector. The diagonal channels select the handedness of each spiral through the sign of $qK^X_j$, but they do not select the relative phase of the two textures.

\subsection{The mixed energy and the relative phase}

The mixed quadratic density $D^{\rm tan}_{ij,a}\delta m_i\partial_j\delta n_a$ is bilinear in the two tangent cone amplitudes. Its period average depends only on the fixed-reference tensor. When this is interpreted as the small-cone expansion of the full functional~Eq.~\eqref{eq:cone-functional}, the first omitted period-averaged terms are fourth order in the cone openings, and they are already contained in the unexpanded connections. We denote the four tangent components by:
\begin{equation}
 \Upsilon_{\alpha\beta}=D^{\rm tan}_{u_\alpha j,u_\beta},\quad \alpha,\beta\in\{1,2\}\,.
 \label{eq:Upsilon}
\end{equation}
Inserting Eq.~\eqref{eq:two-spirals} into Eq.~\eqref{eq:fmix}, and averaging the trigonometric products, gives:
\footnotesize
\begin{equation}
 \overline f_{\rm mix}=q\,s_{\rm L}s_{\rm S}
 \bigl(C_{\rm mix}\cos\psi+S_{\rm mix}\sin\psi\bigr)
 +O\!\left(q(\vartheta_{\rm L}+\vartheta_{\rm S})^4\right),
 \label{eq:mix-average}
\end{equation}
\normalsize
with the two phase quadratures defined as:
\begin{equation}
 C_{\rm mix}=\tfrac12(\Upsilon_{12}-\Upsilon_{21})\,,\quad
 S_{\rm mix}=-\tfrac12(\Upsilon_{11}+\Upsilon_{22})\,.
 \label{eq:quadratures}
\end{equation}
$C_{\rm mix}$ is the antisymmetric part of the tangent tensor and coincides with the locked coefficient, $C_{\rm mix}=\cD^{\rm SO}_{n_0j}$, and $S_{\rm mix}$ is its trace. If we define
\begin{align*}
    R_{\rm mix}=(C_{\rm mix}^2+S_{\rm mix}^2)^{1/2}\,,
\end{align*}
and the phase $\delta_{\rm mix}$ of the mixed coefficient, defined by
\begin{align}\label{eq:delta_mix}
     C_{\rm mix}+\ii S_{\rm mix}=R_{\rm mix}e^{\ii\delta_{\rm mix}}\,,
\end{align}
 we obtain
\begin{equation}
 \overline f_{\rm mix}=q\,s_{\rm L}s_{\rm S}\,R_{\rm mix}\cos(\psi-\delta_{\rm mix})
 +O\!\left(q(\vartheta_{\rm L}+\vartheta_{\rm S})^4\right)\,.
 \label{eq:mix-phase-form}
\end{equation}
Unlike the diagonal energies, the mixed energy depends on the relative phase. For non-zero cone openings, it is, taken alone, minimal at
\begin{equation}
 \psi_*=\begin{cases}\delta_{\rm mix}+\pi, & q>0\,,\\ \delta_{\rm mix}, & q<0\,,\end{cases}
 \pmod{2\pi}\,.
 \label{eq:psi-star}
\end{equation}
The mixed energy is, however, not the only term that depends on $\psi$. The zeroth moment of the cross susceptibility in Eq.~\eqref{eq:moment-expansion} adds the uniform density $\delta m_i K^{\rm LS}_{ia}(\mathbf 0)\delta n_a$. With $K_{\alpha\beta}=K^{\rm LS}_{u_\alpha u_\beta}(\mathbf 0)$, its period average over the two cones is given by:
\begin{gather}
 \overline f_0=s_{\rm L}s_{\rm S}\bigl(U_0\cos\psi+V_0\sin\psi\bigr)\,,\nonumber\\
 U_0=\tfrac12(K_{11}+K_{22})\,,\quad V_0=\tfrac12(K_{12}-K_{21})\,.
 \label{eq:uniform-average}
\end{gather}
It does not depend on $q$ and competes with Eq.~\eqref{eq:mix-average} at zeroth order in the gradients. The two contributions add to:
\begin{align}\label{eq:gen-phi-dep}
  s_{\rm L}s_{\rm S}[(U_0+qC_{\rm mix})\cos\psi+(V_0+qS_{\rm mix})\sin\psi]\,.  
\end{align}
Therefore, the mixed DMI selects the relative phase on its own, Eq.~\eqref{eq:psi-star}, only for the regime $|q|R_{\rm mix}\gtrsim(U_0^2+V_0^2)^{1/2}$. In the opposite limit, the uniform coupling fixes the phase and the mixed DMI shifts it. For $V_0=0$, as at the collinear states of the $t_{2g}$ model below, the uniform coupling selects $\psi_0=0$ for $U_0<0$ and $\psi_0=\pi$ for $U_0>0$, and the minimum lies at:
\begin{equation}
 \psi_*=\psi_0+\frac{q\,S_{\rm mix}}{U_0}+O(q^2)\,.
 \label{eq:psi-lag}
\end{equation}
Hence the symmetric quadrature produces a lag between the two spirals that is linear in $q$ and reverses with the handedness. The antisymmetric quadrature changes the stiffness of the relative phase from $|U_0|$ to $|U_0+qC_{\rm mix}|$, which differs for $q$ and $-q$. The relative-phase stiffness then becomes non-reciprocal. Exchange, anisotropy, and higher-gradient terms can compete with both selections. The construction extends to non-collinear references, with separate tangent bases for the two fields (SM).

\begin{figure}[htbp]
 \centering
 \includegraphics[width=0.98\columnwidth]{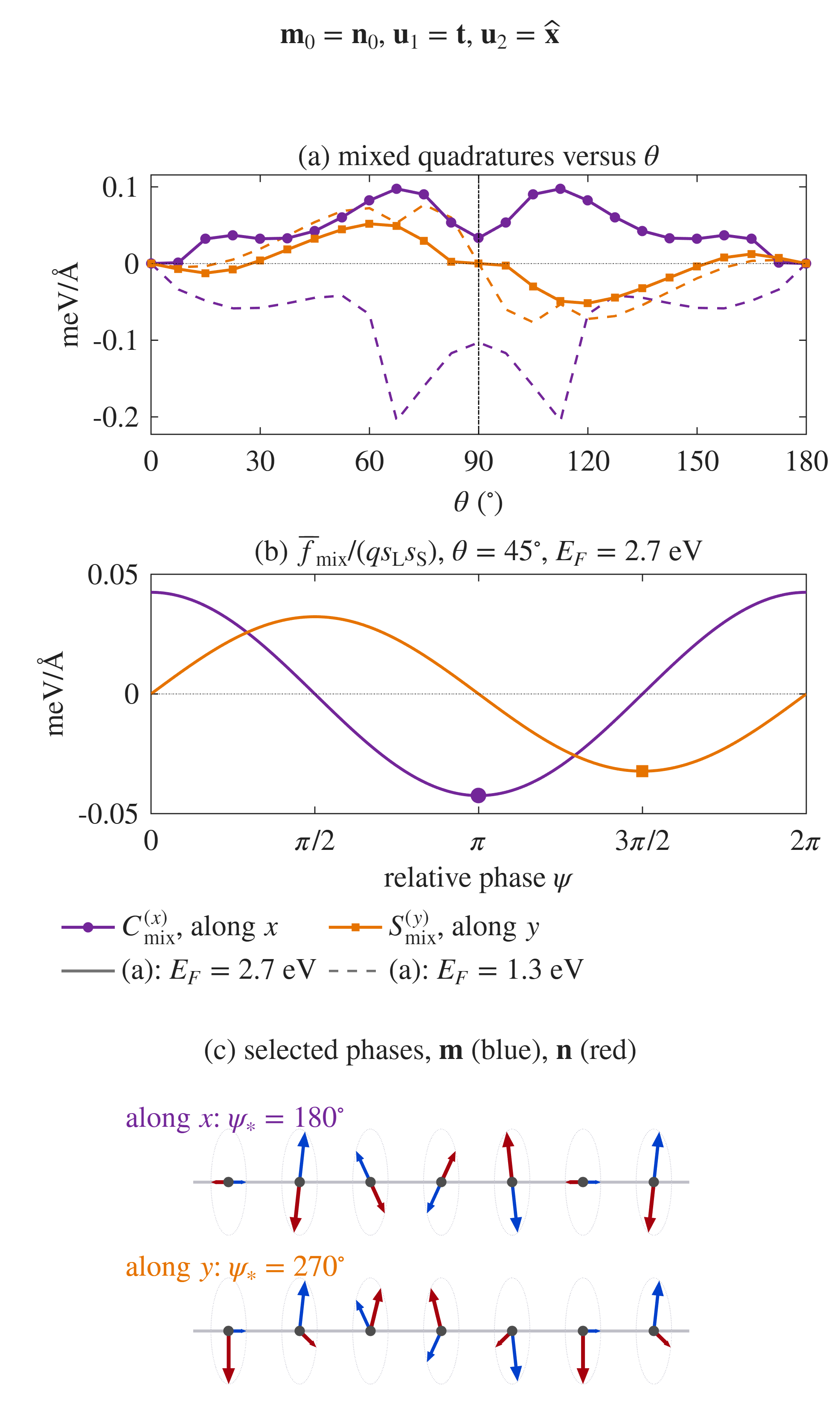}
 \caption{Mixed energy and relative phase in the $t_{2g}$ model at the collinear states $\mvec_0=\nvec_0=(0,\sin\theta,\cos\theta)$, $\mathbf u_1=\mathbf t$, $\mathbf u_2=\hat{\mathbf x}$. (a) Allowed quadratures $C^{(x)}_{\rm mix}$ (cones propagating along $x$) and $S^{(y)}_{\rm mix}$ (along $y$) versus $\theta$, at $E_F=2.7$~eV (solid) and $1.3$~eV (dashed). Both vanish at $\theta=0$, $S^{(y)}_{\rm mix}$ also at $90^\circ$. (b) Period-averaged mixed energy per $qs_{\rm L}s_{\rm S}$, Eq.~\eqref{eq:mix-average}, versus $\psi$ at $\theta=45^\circ$ and $E_F=2.7$~eV for the two propagation directions; the markers give the phase $\psi_*$ that the mixed energy alone favours for $q>0$, Eq.~\eqref{eq:psi-star}. (c) Orbital (blue) and spin (red) cones at these phases, antiphase for propagation along $x$ and a quarter period apart for propagation along $y$. One legend serves (a) and (b).}
 \label{fig:phase-selection}
\end{figure}

In the $t_{2g}$ model with both fields along a common direction in the $yz$ plane, $\mathbf u_1=\mathbf t$ and $\mathbf u_2=\hat{\mathbf x}$, the magnetic mirror $M_x\mathcal T$ makes the phase favoured by the mixed energy depend on the propagation direction (Sec.~\ref{subsec:symmetry}). For cones that propagate along $\mathbf{\hat{x}}$, it forbids the symmetric quadrature, so that $\delta_{\rm mix}=0$ or $\pi$, and the mixed energy favours the in-phase or the anti-phase configuration. For propagation along $\mathbf{\hat{y}}$, it forbids the antisymmetric quadrature, $\delta_{\rm mix}=\pm\pi/2$, and the favoured phase lies a quarter period away from both. Figure~\ref{fig:phase-selection} shows the mixed energy. 

At $\theta=45^\circ$ and $E_F=2.7$~eV, $C^{(x)}_{\rm mix}=+0.042$ and $S^{(y)}_{\rm mix}=+0.032$~meV/\AA\ (Sec.~\ref{subsec:numerics}), so that for $q>0$ the mixed energy alone would select $\psi_*=\pi$ for propagation along $\mathbf{\hat{x}}$, and $\psi_*=3\pi/2$ for propagation along $\mathbf{\hat{y}}$. Both quadratures change sign as functions of $\theta$ and $E_F$ (SM), so that this phase switches between $0$ and $\pi$, or between $\pi/2$ and $3\pi/2$, without passing through intermediate values. Intermediate phases are favoured when both quadratures are present for the same propagation direction. For cones that propagate along $\hat{\mathbf j}=(\cos\phi,\sin\phi,0)$, the gradient index enters linearly, so that $C_{\rm mix}=\cos\phi\,C^{(x)}_{\rm mix}$, $S_{\rm mix}=\sin\phi\,S^{(y)}_{\rm mix}$ and $\tan\delta_{\rm mix}=\tan\phi\,S^{(y)}_{\rm mix}/C^{(x)}_{\rm mix}$. At $\theta=45^\circ$, $E_F=2.7$~eV and $\phi=45^\circ$, $\delta_{\rm mix}\simeq37^\circ$, and for $q>0$ the mixed energy alone would select $\psi_*\simeq217^\circ$.

In the $t_{2g}$ model, however, the uniform coupling is usually larger. The mirror $M_x\mathcal T$ forbids the antisymmetric part of the uniform tangent block, $V_0=0$, because a time-even axial vector along the common field is odd under it. At $\theta=45^\circ$ and $E_F=2.7$~eV, $K_{tt}=-32.4$ and $K_{xx}=-34.6$~meV per cell, so that $U_0=-33.5$~meV, of first order in the SOC, and the in-phase configuration $\psi_0=0$ is favoured. With $R_{\rm mix}=0.053$~meV/\AA, the crossover wave vector $|U_0|/R_{\rm mix}\approx6\times10^2$~\AA$^{-1}$ lies outside the Brillouin zone. For cones propagating along $\mathbf{\hat{y}}$, Eq.~\eqref{eq:psi-lag} gives a lag $\psi_*\simeq-q\times1.0\times10^{-3}$~\AA, i.e., $10^{-4}$~rad for a period of $6$~nm. For propagation along $\mathbf{\hat{x}}$, $C^{(x)}_{\rm mix}$ changes the relative-phase stiffness by the relative amount $-qC^{(x)}_{\rm mix}/|U_0|=-1.3\times10^{-3}\,q$~\AA. The sign of $U_0$ depends on the filling: at $\theta=45^\circ$, it is positive below $E_F\approx1.25$~eV and negative above (SM, Sec.~7.4). Near this sign change, at $E_F=1.3$~eV, $U_0=-0.8$~meV, but even there the uniform term dominates the mixed energy at all wave vectors of a continuum texture. Within the model, the mixed DMI is visible as the lag and the non-reciprocity.

In general, which of the two couplings fixes the relative phase is decided by the crossover wave vector:
\begin{align*}
    q_c=\frac{(U_0^2+V_0^2)^{1/2}}{R_{\rm mix}}\,.
\end{align*}
For cones along $\mathbf{\hat{y}}$, it reduces to $|U_0/S^{(y)}_{\rm mix}|$. The lag of Eq.~\eqref{eq:psi-lag} holds for $q\ll q_c$, and the mixed DMI fixes the phase, Eq.~\eqref{eq:psi-star}, for $q\gg q_c$. 

We performed maps of $q_c$ over the filling, the inversion-breaking hybridization $\gamma=0$--$0.3$~eV and the SOC $\lambda=0.01$--$0.8$~eV (SM, Sec.~7.5), which settle the regimes. The median of $q_c$ over the band is about $6\times10^2$~\AA$^{-1}$ for the baseline parameters. It decreases as $1/\gamma$, because the mixed DMI vanishes without inversion breaking whereas $U_0$ does not, and reaches about $30$~\AA$^{-1}$ at $\gamma=0.3$~eV. It does not depend on $\lambda$ up to about $0.3$~eV, because $U_0$ and the mixed DMI are both of first order in the SOC, and it increases for stronger SOC. Over the whole range, $q_c$ exceeds the BZ zone boundary on at least $97\%$ of the band and stays above $2.5$~\AA$^{-1}$ away from the sign change of $U_0$, so that the lag regime holds for all textures satisfying $q\lesssim0.2$~\AA$^{-1}$. 

\begin{figure}[htbp]
 \centering
 \includegraphics[width=0.9\columnwidth]{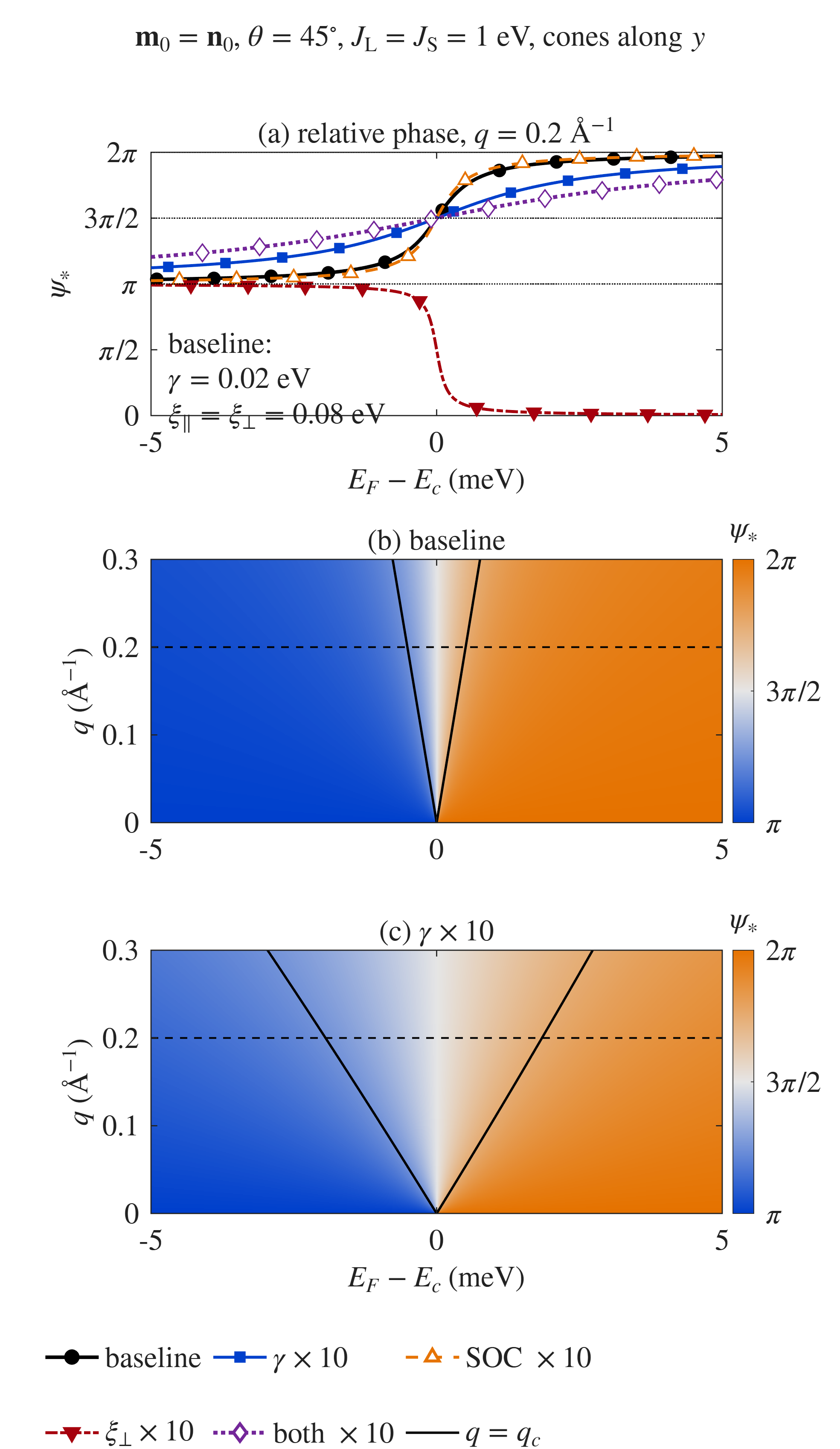}
 \caption{Relative phase of orbital and spin spirals next to the sign change $E_c$ of the uniform coupling, $t_{2g}$ model at $\mvec_0=\nvec_0=\nvec_0(45^\circ)$, cones along $\mathbf{\hat{y}}$. (a) Minimum $\psi_*=\arg(-U_0-\ii qS^{(y)}_{\rm mix})$ versus $E_F-E_c$ at $q=0.2$~\AA$^{-1}$ for the baseline parameters ($\gamma=0.02$~eV, $\xi_\parallel=\xi_\perp=0.08$~eV, $J_{\rm L}=J_{\rm S}=1$~eV) and for tenfold $\gamma$, isotropic SOC, $\xi_\perp$, and $\gamma$ and SOC together. Dotted lines: $\psi_0=\pi$ ($U_0>0$), the phase favoured by the mixed energy alone, $\psi^*_{\rm mix}=3\pi/2$ (for $qS^{(y)}_{\rm mix}>0$), and $\psi_0=2\pi$ ($U_0<0$); for $\xi_\perp\times10$, $S^{(y)}_{\rm mix}<0$ and $\psi_*$ turns through $\pi/2$ instead. (b), (c) $\psi_*$ versus $E_F-E_c$ and $q$ for the baseline parameters and for $\gamma\times10$; blue: anti-phase, $\psi_0=\pi$, selected by $U_0>0$ below $E_c$; orange: in phase, $\psi_0=2\pi\equiv0$, selected by $U_0<0$ above $E_c$; grey: $\psi^*_{\rm mix}=3\pi/2$. Solid lines: $q=q_c=|U_0/S^{(y)}_{\rm mix}|$, where the lag reaches $45^\circ$; dashed lines: $q=0.2$~\AA$^{-1}$.}
 \label{fig:phase-window}
\end{figure}

The mixed DMI fixes the phase only near this sign change, at $E_F\approx1.2$--$1.3$~eV. The exact minimum of Eq.~\eqref{eq:gen-phi-dep} is given by: 
\begin{align*}
    \psi_*=\arg[-(U_0+qC_{\rm mix})-\ii(V_0+qS_{\rm mix})]\,.
\end{align*}
It turns continuously from $\psi_0$ to the phase of Eq.~\eqref{eq:psi-star}, a quarter period away for propagation along $\mathbf{\hat{y}}$ [Fig.~\ref{fig:phase-window}(a)]. This window is about $0.5$~meV wide for the baseline parameters and about $2$~meV at $\gamma=0.2$~eV, and it widens linearly with $q$ [Fig.~\ref{fig:phase-window}(b), (c)]. 

A regime in which the mixed DMI fixes the relative phase over the band, therefore, requires a weak uniform coupling together with strong inversion breaking.

\subsection{Locked spirals}
For locked small cones, with $\psi=0$ and $s_{\rm L}=s_{\rm S}=s$, Eqs.~\eqref{eq:diagonal-average-energy} and \eqref{eq:mix-average} add to:
\begin{align*}
    s^2q\,(K^{\rm L}_j+K^{\rm S}_j+\cD^{\rm SO}_{n_0j})+O(qs^4)\,,
\end{align*}
and only the antisymmetric part of the mixed tensor contributes [Eq.~\eqref{eq:locked-density}]. The uniform terms, including Eq.~\eqref{eq:uniform-average}, add only $q$-independent constants. This sum is the cone coefficient of the locked connection $\mathcal P^{\rm L}+\mathcal P^{\rm S}$ evaluated on collinear states: inserting Eq.~\eqref{eq:curl-diagonal} gives
\begin{align*}
  \cD^{\rm SO}_{n_0j}=-\tfrac12(\nabla_{\!m}\cdot \mathbf{D}^{\rm S}_{(\cdot)j}+\nabla_{\!n}\cdot \mathbf{D}^{\rm L}_{(\cdot)j})\,,
\end{align*}
the cross derivatives that complete $K^{\rm L}_j+K^{\rm S}_j$ to $-\tfrac12\nabla_{\!S}\cdot\mathbf{D}^{\rm L+S}_{(\cdot)j}$ along the locked states. Here, $\nabla_{\!m}\cdot\mathbf D^{\rm S}_{(\cdot)j}$ is the surface divergence with respect to $\mvec$ of a vector field that is tangent to the sphere of $\nvec$; it is defined on the diagonal $\mvec=\nvec$, where the two tangent planes coincide, and likewise for $\nabla_{\!n}\cdot\mathbf D^{\rm L}_{(\cdot)j}$. The mixed tensor, therefore, enters a locked texture through the dependence of the additive coefficient on the common direction. The symmetric part, $S_{\rm mix}$, enters only the energy of unlocked textures.

For a large-angle locked texture, this has a direct consequence. A planar locked spiral $\Mvec(x_j)$ that rotates about a fixed axis $\hat{\mathbf a}$ has $\Mvec\times\partial_j\Mvec=q\,\hat{\mathbf a}$, and its first-gradient energy per period is $q\langle D^{\rm L+S}_{aj}\rangle$: the average of the local additive coefficient over the directions that the spiral visits. In the $t_{2g}$ model, a locked cycloid that propagates along $\hat{\mathbf y}$ and rotates about $\hat{\mathbf x}$ visits all collinear states of Eq.~\eqref{eq:collinear-reference}, and its energy is set by the $\theta$ average of $D^{\rm L+S}_{xy}$ (Sec.~\ref{subsec:numerics}). With an exchange stiffness $A$, the energy per length can be written as: 
\begin{align*}
    Aq^2+q\langle D^{\rm L+S}_{xy}\rangle\,,
\end{align*}
which is minimal at
\begin{align*}
    q_*=-\frac{\langle D^{\rm L+S}_{xy}\rangle}{2A}\,.
\end{align*}
$\langle D^{\rm L+S}_{xy}\rangle$ fixes the rotation sense, and for isotropic SOC, this coefficient is the current of the total angular momentum corrected by the crystal-field torque (Sec.~\ref{sec:currents}). The distinction between cone coefficients and averages could have experimental consequences. The non-reciprocity of spin waves about a uniform state, measured by Brillouin light scattering, could probe the cone coefficient at that state, i.e., the local field-space curvature, whereas domain walls and flat spirals probe averages of the local coefficient over the directions that they visit.

\medskip

\paragraph{Partially locked fluctuations.}\label{subsubsec:partially-locked fluctuations}

For a general reference pair, let us choose fixed oriented tangent frames $E_{\rm L}$ and $E_{\rm S}$ for $T_{\mvec_0}\mathbb S^2$ and $T_{\nvec_0}\mathbb S^2$, respectively, and write $\delta\mvec=E_{\rm L}\eta_{\rm L}$ and $\delta\nvec=E_{\rm S}\eta_{\rm S}$. A position-dependent partial-locking constraint is $\eta_{\rm L}=\mathsf g(\br)\eta_{\rm S}$, with $\mathsf g$ a real $2\times2$ map. In ambient notation, this can be written as $\delta\mvec=\mathsf A(\br)\delta\nvec$ with $\mathsf A=E_{\rm L}\mathsf g E_{\rm S}^{T}$. The choice $\mathsf g=\mathbb I_2$ identifies the two tangent coordinate frames isometrically. For coincident reference directions and coincident frames, it reduces to ordinary linear locking. If we insert this constraint into the quadratic chiral functionals (SM), we obtain a single diagonal chiral coefficient for the spin fluctuations: 
\begin{align*}
    K^{\rm S}_j+K^{\rm L}_j\det\mathsf g\,.
\end{align*}
The pulled-back mixed tensor contributes through 
\begin{align*}
   D^{\rm tan}_{ij,a}(E_{\rm L})_{i\alpha}(E_{\rm S})_{a\beta}\,\mathsf g_{\alpha\gamma}\,. 
\end{align*}
Its antisymmetric part adds to the effective chiral coefficient. Its symmetric part, which is invisible for a uniform identity lock, can survive as a bulk term proportional to $\partial_j\mathsf g$, and a spatially varying $\mathsf g$ also generates local terms from the diagonal orbital sector. This construction describes in general constrained fluctuations around a fixed microscopic reference. 

\section{Current--torque representations}\label{sec:currents}

\subsection{Angular-momentum currents and torques}

For the spin (resp.~orbital) DMI, it is known that the term linear in SOC is given by the equilibrium spin (resp. orbital) current~\cite{Kikuchi2016,Freimuth2017b}. The reason is that a slow rotation of the texture is locally a gauge transformation generated by the spin operator; the equilibrium current of the generator couples to this gauge field and produces a first-order energy. When the generator is not conserved, the gauge transformation leaves a remainder, the torque that the non-conserving terms of the Hamiltonian exert. We now make this statement precise for all responses.

For a $\bk$-independent Hermitian generator $Z$, the equilibrium current is:
\small
\begin{equation}
 \cJ^Z_j[h]=\kint\sum_n f_\beta(\eps_{n\bk})
 \Bigl\langle u_{n\bk}\Bigl|\tfrac12\{Z,v_j\}\Bigr|u_{n\bk}\Bigr\rangle\,,
 \label{eq:current}
\end{equation}
\normalsize
where the anticommutator makes the current operator Hermitian when $Z$ and $v_j$ do not commute. For the orbital generator $Z=\Lambda_c$, this is an orbital current, and for $Z=\sigma_c/2$, a spin current. The Berry spiralization of a commutator torque is a current:
\begin{equation}
 \cDfun_{ij}\!\left[h;\tfrac1{\ii}[Z,h]\right]=-\cJ^Z_j[h]\,.
 \label{eq:diagonal-current-identity}
\end{equation}
This identity follows by inserting 
\begin{align*}
    \tfrac1\ii[Z,h]_{nm}=\tfrac1\ii(\eps_m-\eps_n)Z_{nm}\,,
\end{align*}
into Eq.~\eqref{eq:berry-spiralization}; a remaining term is a total $k_j$ derivative and vanishes in integration over the Brillouin zone (see SM, Section 2.9).

The exchange torques are not themselves commutators with the full Hamiltonian, but differ from them by the non-conserving terms. If we split
\begin{equation}
 h=H_{\rm hop}+H^{\rm L}_{\rm exc}+H^{\rm S}_{\rm exc}+H_{\rm SO}-\mu\id\,,
 \label{eq:H-split-currents}
\end{equation}
with $H^{\rm L}_{\rm exc}=J_{\rm L}\mvec_0\cdot\ellop$ and
$H^{\rm S}_{\rm exc}=\tfrac{J_{\rm S}}2\nvec_0\cdot\sigop$,  and we use the
right-handed orbital generator $\Lambda_c=-\ell_c$ and the spin generator
$\sigma_c/2$, the generators act on the exchange terms as:
\begin{gather}
 \tfrac1\ii[\Lambda_c,H^{\rm L}_{\rm exc}]
 =J_{\rm L}\epsilon_{cab}m_{0a}\ell_b
 =J_{\rm L}(\mvec_0\times\ellop)_c=\cT^{\rm L}_c\,,\nonumber\\
 \tfrac1\ii[\tfrac{\sigma_c}2,H^{\rm S}_{\rm exc}]
 =\tfrac{J_{\rm S}}{2}\epsilon_{cab}n_{0a}\sigma_b
 =\tfrac{J_{\rm S}}2(\nvec_0\times\sigop)_c=\cT^{\rm S}_c\,,
 \label{eq:generator-exchange}
\end{gather}
with $[\Lambda_c,H^{\rm S}_{\rm exc}]=[\tfrac{\sigma_c}2,H^{\rm L}_{\rm exc}]=0$.
Expanding the commutators and solving for the torques, then, gives:
\begin{align}
 \cT^{\rm L}_c&=\tfrac1{\ii}[\Lambda_c,h]
 +\tfrac1{\ii}[H_{\rm hop},\Lambda_c]
 +\tfrac1{\ii}[H_{\rm SO},\Lambda_c]\,,\label{eq:T-L-decomp}\\
 \cT^{\rm S}_c&=\tfrac1{\ii}[\sigma_c/2,h]
 +\tfrac1{\ii}[H_{\rm hop},\sigma_c/2]
 +\tfrac1{\ii}[H_{\rm SO},\sigma_c/2]\,.\label{eq:T-S-decomp}
\end{align}
The correction terms carry the opposite sign to the commutator because
$[\Lambda_c,H]=-[H,\Lambda_c]$. The second and third terms are, therefore, the
torques exerted on the angular momentum by the hopping (crystal field) and by
the SOC. Using linearity of $\cDfun$ and Eq.~\eqref{eq:diagonal-current-identity},
\begin{multline}
 D^{\rm L}_{cj}=-\cJ^{\Lambda_c}_j
 +\cDfun_{cj}\!\left[h;\tfrac1{\ii}[H_{\rm hop},\Lambda_c]\right]\\
 +\cDfun_{cj}\!\left[h;\tfrac1{\ii}[H_{\rm SO},\Lambda_c]\right]\,,
 \label{eq:D-L-current}
\end{multline}
and analogously for $D^{\rm S}_{cj}$ with $\Lambda_c\to\sigma_c/2$. Hence, each diagonal DMI is the corresponding angular-momentum current, corrected by the hopping torque and the SOC torque.

\medskip

\paragraph{Spin DMI at first order in SOC.}
The spin DMI is then the spin current plus the SOC torque. Without an orbital exchange field, the SOC torque starts at second order in the SOC, which is the spin-current theorem of Refs.~\cite{Kikuchi2016,Freimuth2017b}. The orbital exchange changes this already at first order. For a torque axis $\hat{\mathbf c}\perp\nvec_0$, the SOC torque on the spin splits as:
\begin{equation}
 \tfrac1\ii\bigl[H_{\rm SO},\tfrac{\sigma_c}2\bigr]
 =\xi_\perp(\nvec_0\times\ellop)_c\,\sigma_n
 -\xi_\parallel\,\ell_n\,(\nvec_0\times\sigop)_c\,.
 \label{eq:spin-SOC-torque}
\end{equation}
The second term flips the spin and contributes only at second order. The first conserves the spin and is linear in the transverse SOC. For collinear fields, $\mvec_0=\nvec_0$, it equals $(\xi_\perp/J_{\rm L})\,\cT^{\rm L}_c\sigma_n$, the orbital torque counted with the sign of the electron spin. Without SOC, the Hamiltonian splits into two spinless orbital Hamiltonians:
\begin{align*}
    H_{\rm hop}+J_{\rm L}\mvec_0\cdot\ellop-\mu_s\,,
\end{align*}
 with $\mu_s=\mu-sJ_{\rm S}/2$, $s=\pm1$. We denote by: 
 \begin{align*}
  D^{{\rm L},{\rm sl}}_{cj}(\mu;B):=\cDfun_{cj}\bigl[H_{\rm hop}+B\,\mvec_0\cdot\ellop-\mu;\,B(\mvec_0\times\ellop)_c\bigr]\,,   
 \end{align*}
the orbital DMI of a spinless (sl) Hamiltonian, three bands for the $t_{2g}$ shell, with orbital field $B\mvec_0$ at chemical potential $\mu$. The Berry spiralization of $\cT^{\rm L}_c\sigma_n$ is then $\sum_ss\,D^{{\rm L},{\rm sl}}_{cj}(\mu_s;J_{\rm L})$, the difference of the orbital DMIs of the two sectors. We prove in the SM that
\begin{equation}
 D^{\rm S}_{cj}=-\cJ^{\sigma_c/2}_j
 +\frac{\xi_\perp}{J_{\rm L}}\sum_{s=\pm1}s\,D^{{\rm L},{\rm sl}}_{cj}(\mu_s;J_{\rm L})
 +\mathcal O(\xi^2)\,,
 \label{eq:spin-transfer}
\end{equation}
where $\xi=\max(|\xi_\parallel|,|\xi_\perp|)$. The sum $\sum_sD^{{\rm L},{\rm sl}}_{cj}(\mu_s;J_{\rm L})$ is the orbital DMI without SOC. The second term of Eq.~\eqref{eq:spin-transfer} transfers the spin imbalance of the orbital DMI to the spin channel. It is linear in $\xi_\perp$, independent of $\xi_\parallel$, and is not a spin current. It requires $J_{\rm L}\neq0$ and $J_{\rm S}\neq0$, and for small spin splitting, it reduces to $-(\xi_\perp J_{\rm S}/J_{\rm L})\,\partial_\mu D^{{\rm L},{\rm sl}}_{cj}(\mu;J_{\rm L})$, the energy derivative of the orbital DMI of a single spinless sector, i.e., of one half of the zero-SOC orbital DMI at $J_{\rm S}=0$. If the orbital sector without SOC is time-reversal invariant, as it is for $J_{\rm L}=0$, both sector DMIs vanish and Eq.~\eqref{eq:spin-transfer} reduces to the spin-current result. The orbital exchange breaks this invariance in the same way that makes the orbital DMI non-zero without SOC~\cite{ChenGo2024b}.

Equation~\eqref{eq:spin-transfer} concerns the coefficient at a fixed spin direction. Reversing $\nvec_0$ interchanges the two spin sectors, so the \emph{transfer term} is odd in the spin direction. 

The spin-plus-orbital response is the sum, and here a simplification can happen. The total angular momentum $\Lambda_c+\sigma_c/2$ commutes with isotropic SOC, $\lambda\,\ellop\cdot\sigop$. Writing Eq.~\eqref{eq:t2g-HSO} as $H_{\rm SO}=\xi_\perp\,\ellop\cdot\sigop+(\xi_\parallel-\xi_\perp)\ell_n\sigma_n$, the SOC torques of the two channels add up to
\begin{align}
 &\tfrac1\ii[H_{\rm SO},\Lambda_c]+\tfrac1\ii[H_{\rm SO},\tfrac{\sigma_c}2]
 \nonumber\\&=(\xi_\parallel-\xi_\perp)\,\tfrac1\ii\bigl[\ell_n\sigma_n,\Lambda_c+\tfrac{\sigma_c}2\bigr]\,.
 \label{eq:isotropic-cancellation}
\end{align}
Therefore, for isotropic SOC, $\xi_\parallel=\xi_\perp$, the additive DMI is, therefore, the current of the total angular momentum, corrected by the crystal-field torque on the orbital moment. The SOC corrections of the separate channels cancel.

For the mixed tensor, the same reasoning applied to one of the two vertices of Eq.~\eqref{eq:mixed-matsubara} gives two representations. If we contract the orbital index with a tangent vector $\mathbf e\perp\mvec_0$, gives the orbital-current form:
\begin{multline}
 e_iD_{ij,a}=(\mvec_0\times\mathbf e)_c\Bigl[
 \frac{\partial\cJ^{\Lambda_c}_j}{\partial n_a}
 +\frac{J_{\rm S}}2\cSfun_j\!\left[\tfrac1{\ii}[H_{\rm hop},\Lambda_c],\sigma_a\right]\\
 +\frac{J_{\rm S}}2\cSfun_j\!\left[\tfrac1{\ii}[H_{\rm SO},\Lambda_c],\sigma_a\right]\Bigr]\,,
 \label{eq:mixed-orbital-current}
\end{multline}
where $\cSfun_j[Y,X]$ denotes the three-vertex functional of Eq.~\eqref{eq:mixed-bloch} with $\ell_i$ and $\sigma_a$ replaced by $Y$ and $X$ (without the prefactor). The first term is the change in the orbital current when the spin field is tilted, i.e., a current derivative. Instead, if we contract the spin index with $\mathbf e'\perp\nvec_0$, we obtain the spin-current form:
\begin{multline}
 D_{ij,a}e'_a=-(\nvec_0\times\mathbf e')_c\Bigl[
 \frac{\partial\cJ^{\sigma_c/2}_j}{\partial m_i}
 +J_{\rm L}\cSfun_j\!\left[\tfrac1{\ii}[H_{\rm hop},\tfrac{\sigma_c}2],\ell_i\right]\\
 +J_{\rm L}\cSfun_j\!\left[\tfrac1{\ii}[H_{\rm SO},\tfrac{\sigma_c}2],\ell_i\right]\Bigr]\,,
 \label{eq:mixed-spin-current}
\end{multline}
whose first term is the change in the spin current when the orbital field is tilted. For the spin-independent hopping considered here, $[H_{\rm hop},\sigma_c]=0$, and the hopping torque in Eq.~\eqref{eq:mixed-spin-current} vanishes. Both are exact representations of the same cross-susceptibility moment. Their equality is a Maxwell-type identity, the equality of the mixed second derivatives of the grand potential with respect to the two fields: the response of the orbital current to a spin tilt and the response of the spin current to an orbital tilt, each completed by its torque corrections, are the same tensor. This is the current counterpart of the curl formula Eq.~\eqref{eq:curl-diagonal}.

\subsection{Numerical results}
\label{subsec:numerics}

We now evaluate the coefficients in the $t_{2g}$ model at the collinear states of Eq.~\eqref{eq:collinear-reference}. Following Ref.~\cite{ChenGo2024b}, we resolve each coefficient by band and momentum. Writing the pair kernel $\Phi_\beta$ and the divided differences of $f_\beta$ in partial fractions, every coefficient becomes a Brillouin-zone integral of $\sum_nD(n,\bk)$, where the \emph{band-projected} value $D(n,\bk)$ is a combination of $f_\beta$, its derivatives and $g_\beta$ at $\eps_{n\bk}$ with coefficients independent of $E_F$. For the diagonal coefficients, $D(n,\bk)$ is the band-projected DMI of Ref.~\cite{ChenGo2024b}, $f_\beta A^n+g_\beta B^n$. For the mixed tensor, it is the band form of the three-form, Eq.~\eqref{eq:band-three-form}. We call $D(\bk)=\sum_nD(n,\bk)$ the \emph{k-resolved} coefficient. 

Two properties guide the interpretation. First, the pair kernel vanishes when both partners of a pair are occupied, $\Phi_\beta(x,y)=0$ for $f_\beta=1$. Near an avoided crossing, the two partners carry large band projections of opposite sign, which cancel in $D(\bk)$ unless the Fermi level lies between them. Second, the current--torque identity Eq.~\eqref{eq:diagonal-current-identity} holds after integration; the $k$-resolved current differs from the $k$-resolved torques by a total derivative. Further figures and the details are given in the SM.

\begin{figure}[t]
 \centering
 \includegraphics[width=0.8\columnwidth]{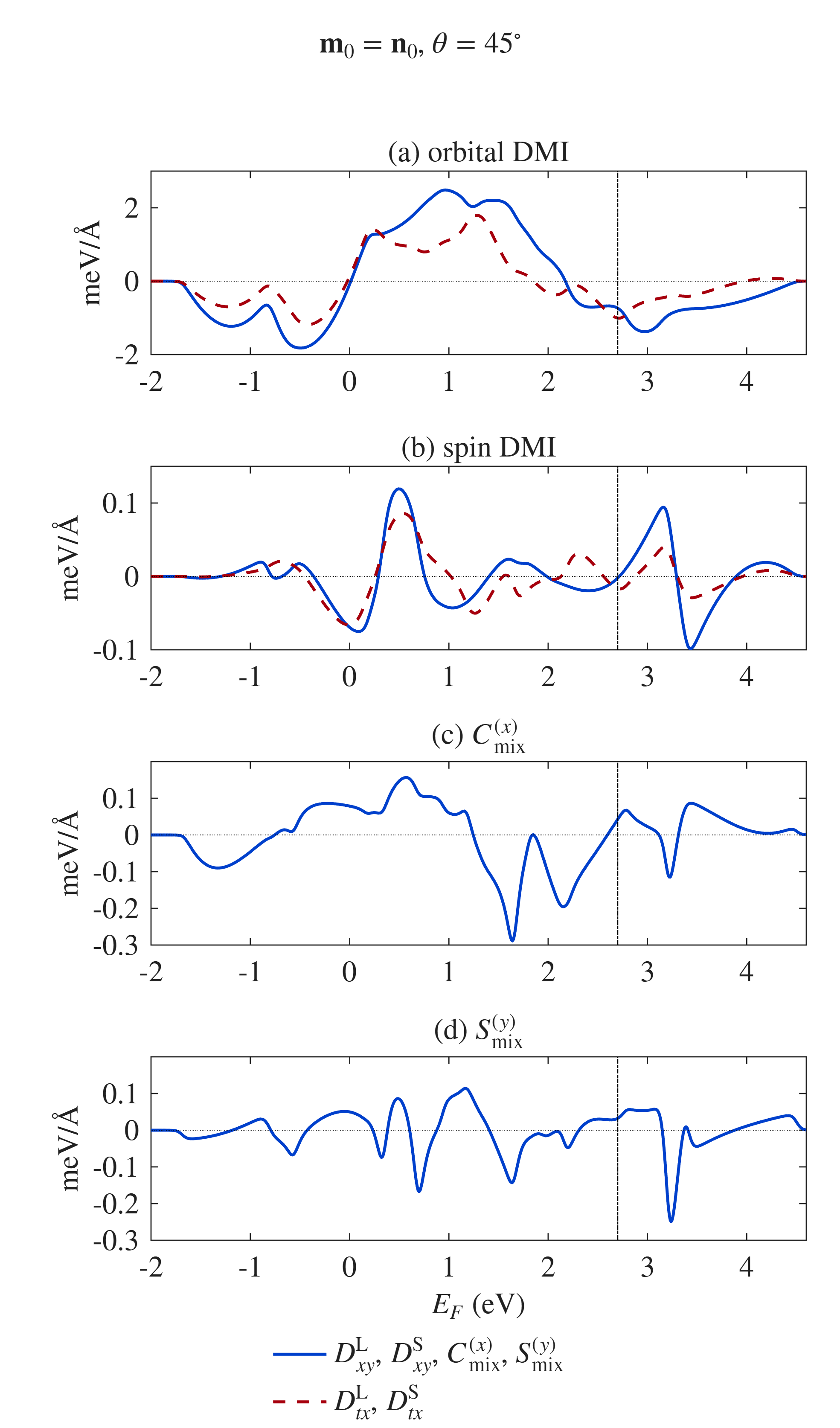}
 \caption{Coefficients of the $t_{2g}$ model versus Fermi energy at $\mvec_0=\nvec_0=\nvec_0(45^\circ)$: (a) orbital DMI $D^{\rm L}_{xy}$ (solid) and $D^{\rm L}_{tx}$ (dashed), (b) spin DMI $D^{\rm S}_{xy}$ (solid) and $D^{\rm S}_{tx}$ (dashed), (c) antisymmetric mixed quadrature $C^{(x)}_{\rm mix}$, (d) symmetric mixed quadrature $S^{(y)}_{\rm mix}$; $N_k=241$, $k_{\rm B}T=0.025$~eV. The vertical line marks $E_F=2.7$~eV.}
 \label{fig:five-scales}
\end{figure}

\medskip

\paragraph{Fermi-energy dependence.}
Figure~\ref{fig:five-scales} shows the coefficients versus $E_F$. The orbital DMI is the largest. $D^{\rm L}_{xy}$ changes sign twice, reaches $+2.49$~meV/\AA\ at $0.96$~eV and $-1.82$~meV/\AA\ at $-0.49$~eV, and is $-0.73$~meV/\AA\ at $E_F=2.7$~eV; $D^{\rm L}_{tx}$ is of similar size, $-1.00$~meV/\AA\ there. The spin DMI oscillates with an amplitude of about $0.1$~meV/\AA\ and eleven sign changes; one zero of $D^{\rm S}_{xy}$ falls at $2.72$~eV. The mixed quadratures lie in between: $C^{(x)}_{\rm mix}$ reaches $-0.29$~meV/\AA\ at $1.64$~eV and $S^{(y)}_{\rm mix}$ $-0.25$~meV/\AA\ at $3.24$~eV, and at $E_F=2.7$~eV they are $+0.042$ and $+0.032$~meV/\AA, respectively. 

Over the window, the root-mean-square values of $C^{(x)}_{\rm mix}$, $S^{(y)}_{\rm mix}$ and $D^{\rm S}_{xy}$ are $6.7\%$, $4.4\%$ and $3.2\%$ of that of $D^{\rm L}_{xy}$. For comparable orbital and spin exchange, $J_{\rm L}=J_{\rm S}$, the mixed coupling at a collinear state is thus an order of magnitude below the orbital DMI, but exceeds the spin DMI. This hierarchy belongs to the regime of strong orbital polarization, $\langle\Lambda_n\rangle\approx0.6\hbar$. In the onset regime of a small orbital moment, the mixed coupling is smaller than the spin DMI (see below). The Brillouin-zone maps (SM, Section 6) show that the orbital DMI has a substantial Fermi-sea part, whereas the spin and mixed integrands lie on narrow lines along the Fermi lines with alternating signs. The integrated absolute weight exceeds the coefficient by a factor of $3.5$ for $D^{\rm L}_{xy}$, and of $423$ for $C^{(x)}_{\rm mix}$; for $D^{\rm S}_{xy}$, the factor of $187$ is inflated by the nearby zero. All coefficients scale as $1/a$ with the lattice constant.

\begin{figure*}[t]
 \centering
 \includegraphics[width=0.8\textwidth]{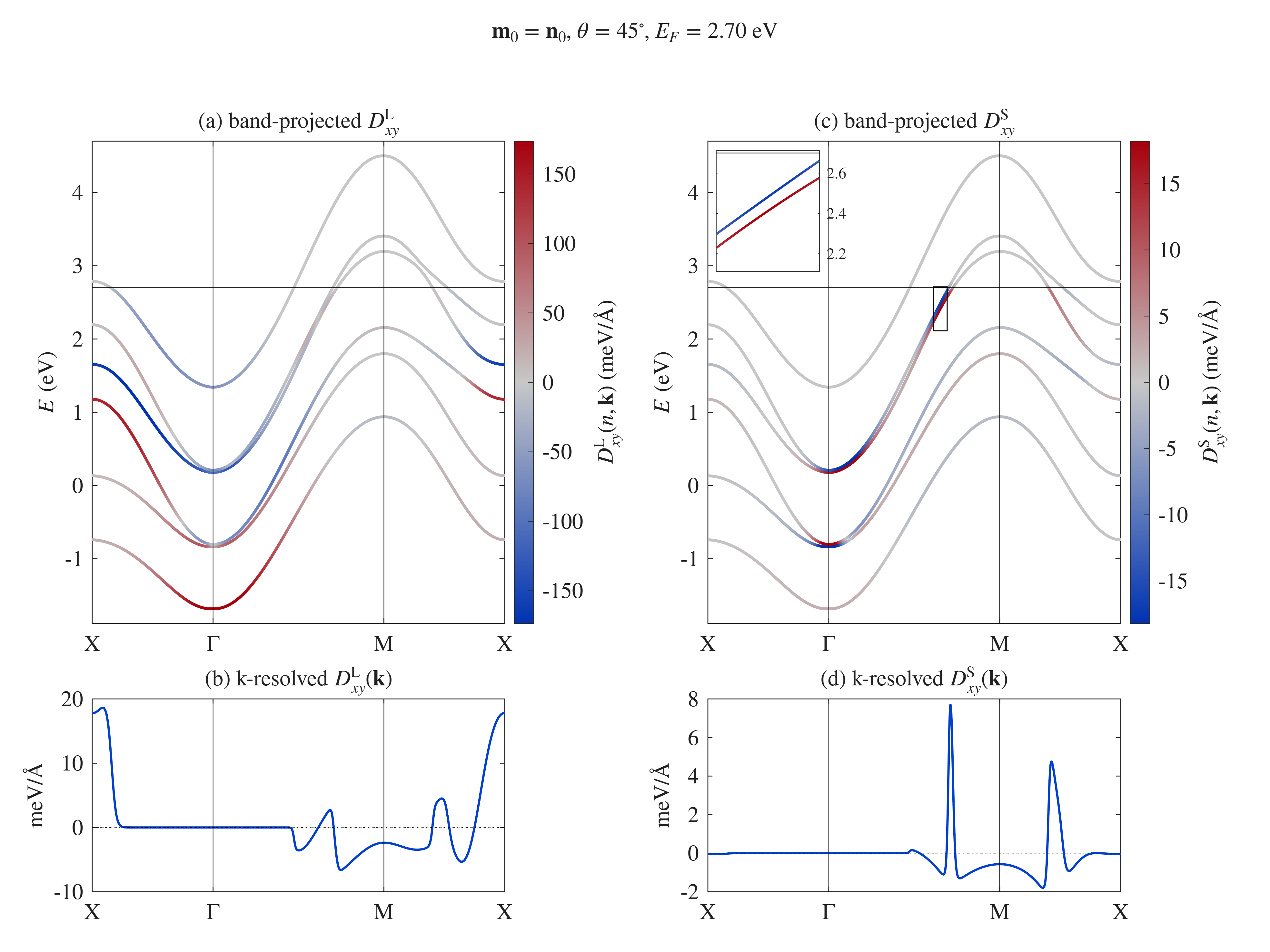}
 \caption{Band-resolved diagonal coefficients at $E_F=2.7$~eV and $\theta=45^\circ$. (a) Band-projected orbital DMI $D^{\rm L}_{xy}(n,\bk)$ along X--$\Gamma$--M--X. (b) $k$-resolved $D^{\rm L}_{xy}(\bk)$. (c), (d) The same for the spin DMI $D^{\rm S}_{xy}$; the inset magnifies the rectangle on the spin-mixed pair (4,5) along $\Gamma$--M. Colour scales are clipped at the $97\%$ quantile of the modulus.}
 \label{fig:projected-diagonal}
\end{figure*}

\begin{figure*}[t]
 \centering
 \includegraphics[width=0.8\textwidth]{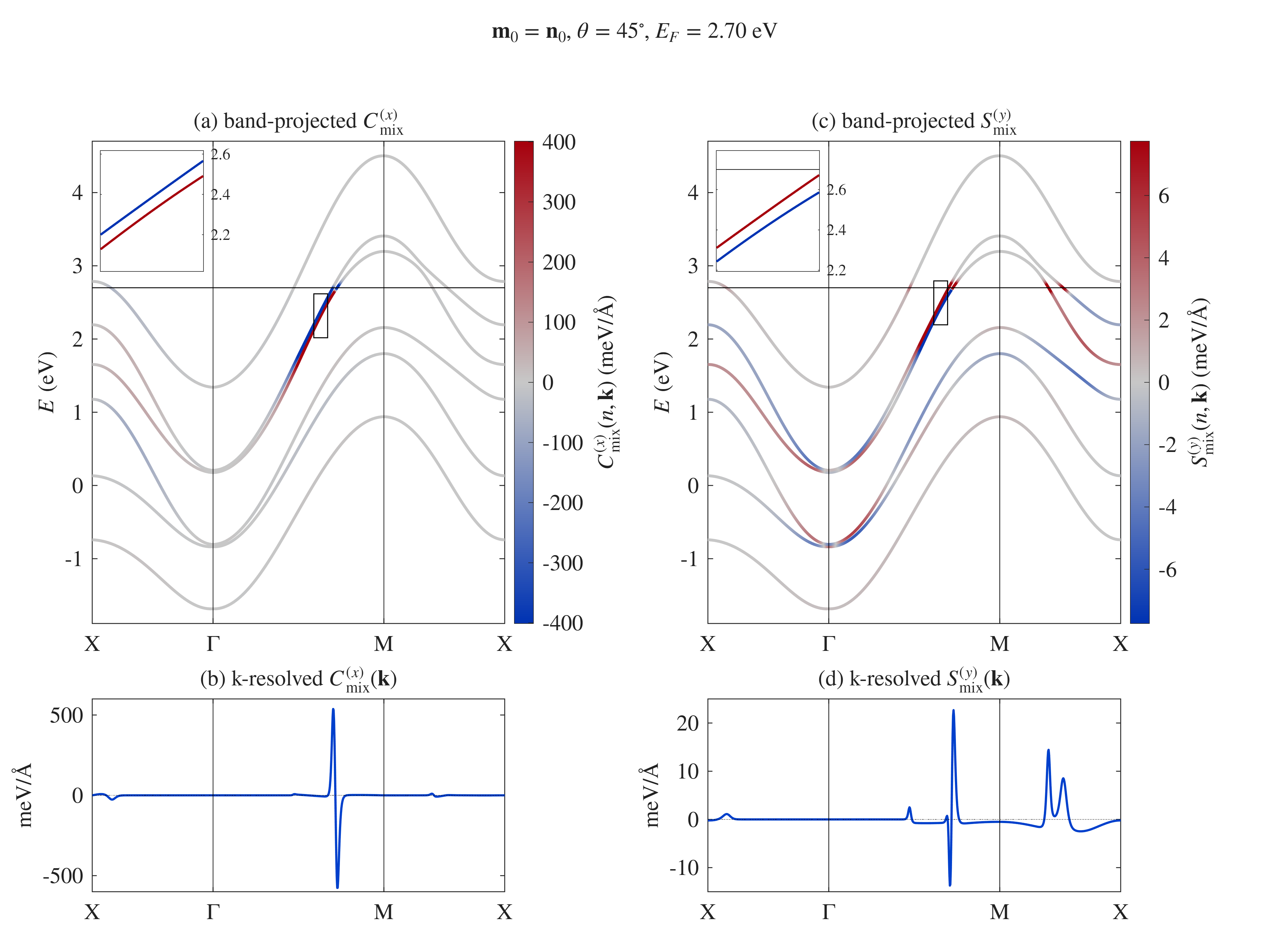}
 \caption{Band-resolved mixed quadratures of Eq.~\eqref{eq:collinear-quadratures} at $E_F=2.7$~eV and $\theta=45^\circ$, as in Fig.~\ref{fig:projected-diagonal}: (a) band projection, Eq.~\eqref{eq:band-three-form}, and (b) $k$-resolved value of $C^{(x)}_{\rm mix}$; (c), (d) the same for $S^{(y)}_{\rm mix}$. The insets magnify the rectangles on the pair (4,5) along $\Gamma$--M. Both quadratures are generated at the Fermi crossings of the spin-mixed pair (4,5) along $\Gamma$--M, where the $k$-resolved value forms a dipole of two large lobes of opposite sign that cancel almost completely; $S^{(y)}_{\rm mix}$ has further peaks at the Fermi crossings along M--X.}
 \label{fig:projected-mixed}
\end{figure*}

\medskip

\paragraph{Band-resolved anatomy.}
Figures~\ref{fig:projected-diagonal} and \ref{fig:projected-mixed} resolve the coefficients along the path. The band projection of the orbital DMI is spread over the occupied bands, with up to $2\times10^2$~meV/\AA\ near $\Gamma$. These contributions belong to pairs of occupied bands and cancel. The $k$-resolved orbital DMI instead has a plateau of $+18$~meV/\AA\ between X and the Fermi crossing of band 6 at $(2.66,0)$, where the orbitally polarized pair (5,6) straddles the Fermi level, and smaller structures at the Fermi crossings near M. This is the mechanism of Ref.~\cite{ChenGo2024b}: a pair of different orbital character, one partner occupied and one empty, mixed by $\gamma$. The spin DMI is confined to the spin-mixed pair (4,5): its band projections, $\mp18$~meV/\AA, sit on the two partners between the avoided crossing and the Fermi level, and its $k$-resolved value peaks at $+7.7$~meV/\AA\ at their Fermi crossings. The mixed quadratures are generated mainly at the same place (for $S^{(y)}_{\rm mix}$, with further peaks of $+14$ and $+8$~meV/\AA\ at the Fermi crossings along M--X): the band projections of $C^{(x)}_{\rm mix}$ reach $\pm2.5\times10^3$~meV/\AA\ on the two partners of the avoided crossing, and its $k$-resolved value is a dipole of $+538$ and $-577$~meV/\AA\ at the Fermi crossings of bands 5 and 4, $(2.20,2.20)$ and $(2.28,2.28)$, only $|\Delta\bk|\approx0.11$~\AA$^{-1}$ apart. This is thirty times the orbital $k$-resolved value, but the two lobes cancel almost completely.

The mixed coupling of the collinear state is, therefore, produced where the Fermi level cuts a pair that is hybridized orbitally by $\gamma$ and in spin by $\xi_\perp$: the three-form requires an orbital vertex, the velocity, and a spin vertex that connect three bands, and such a pair provides all three. The near cancellation of two lobes of several hundred meV/\AA\ also suggests a direction for future work: any perturbation that displaces the Fermi crossings of the two partners relative to each other unbalances the dipole. A charge current, which shifts the Fermi surface, is a possible candidate, and it may drive a very large non-equilibrium mixed response from this region of the Brillouin zone, the mixed analogue of the current-induced DMI~\cite{Freimuth2020dynDMI,Kammerbauer2023JPSJ}.

The critical region of the model is a single spin-mixed avoided crossing, which lies inside two strongly dispersive bands of opposite spin and cut by the Fermi level just above its gap. The point itself, however, appears in other contexts in magnetic solids. In a ferromagnet, majority and minority bands cross along lines, and the transverse SOC turns every crossing into an avoided crossing with spin-mixed partners. The Fermi surfaces of bcc Fe, hcp Co and fcc Ni are, accordingly, \emph{spin mosaics}: domains of almost pure majority or minority character, separated by narrow transition zones on which the transverse spin polarization is concentrated~\cite{Valet2026mosaic}. When the gap of such a crossing closes at a particular direction of the magnetization, it becomes a mixed Weyl point in the space of $(\bk,\theta)$~\cite{Hanke2017mixedWeyl,Niu2019mixed}. In the semi-hydrogenated Bi film H-Bi, for example, mixed Weyl points appear at $\theta\approx\pm43^\circ$ and $\pm137^\circ$, and slightly away from these directions the crossing is gapped again~\cite{Niu2019mixed}. In altermagnets, symmetry-driven quasi-degeneracies between bands of opposite spin form spin-flip pseudonodal surfaces. In \ce{RuO2}, the transitions across these surfaces, and the transitions between weakly split bands of similar dispersion, dominate the anomalous Hall and Nernst responses close to the Fermi energy~\cite{Zhou2024}. Bands 4 and 5 of Fig.~\ref{fig:t2g-overview} are of the same kind: they cross for $\xi_\perp=0$, the transverse SOC gaps them and mixes their spin, and $\gamma$ gives the two partners different orbital moments. Near such points the chiral couplings vary strongly. In mixed Weyl semimetals, the spiralization changes sign across the gap that opens at the Weyl point, so that both its strength and its sign can be tailored~\cite{Hanke2017mixedWeyl}, and the spin DMI can be made very small. In H-Bi, the large local contributions of the mixed Weyl points to the orbital magnetization nearly cancel, and an electric field that repopulates the states at the Fermi level can unbalance them~\cite{Niu2019mixed}, as proposed above for the dipole of $C^{(x)}_{\rm mix}$. We, therefore, expect that in real orbitally active magnets the spin and mixed DMI are generated, as in the model, on the boundaries of the spin mosaic. They are expected to have large and nearly cancelling contributions, and to depend sensitively on the filling and on the direction of the magnetization.

\begin{figure*}[htbp]
 \centering
 \includegraphics[width=0.9\textwidth]{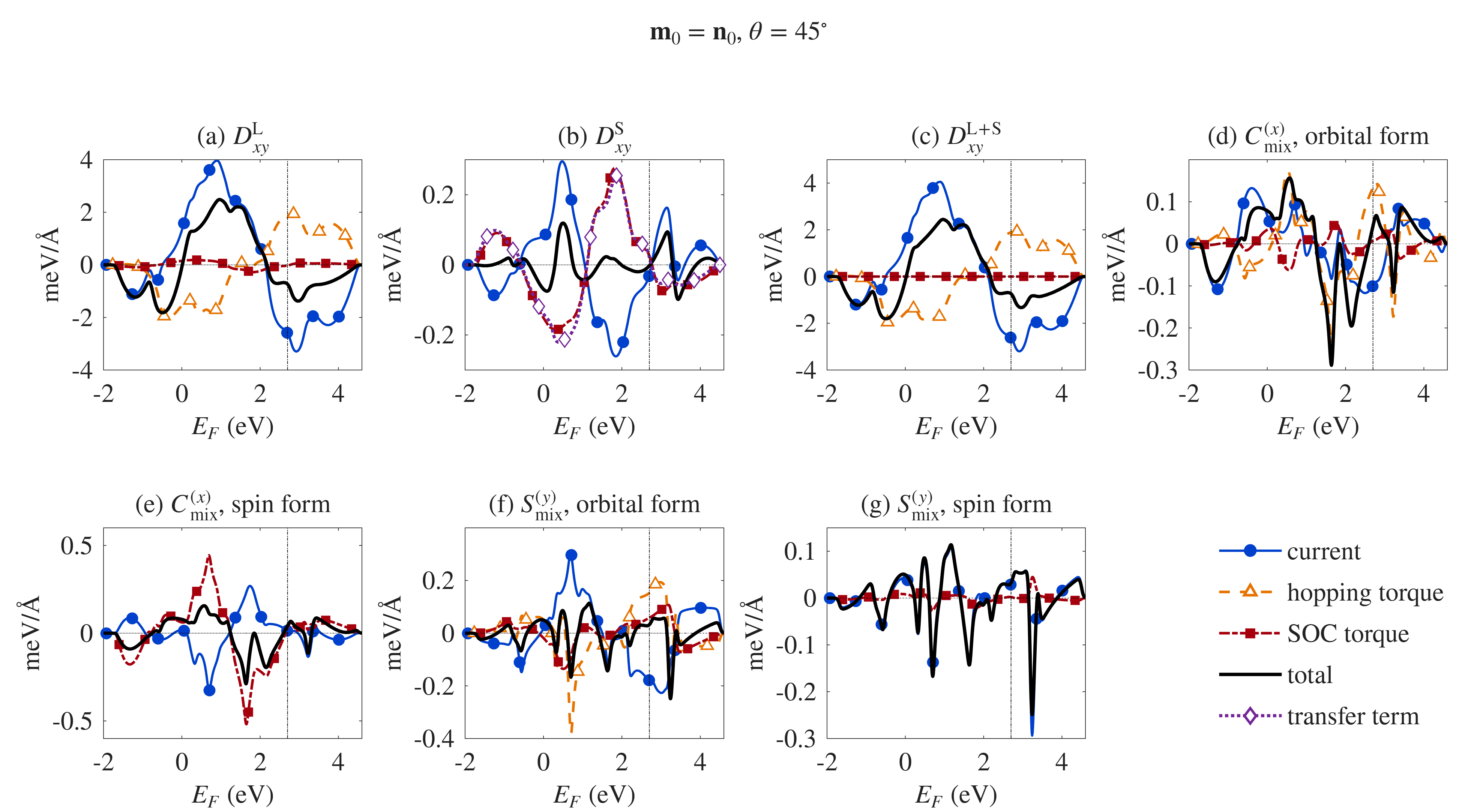}
  \caption{Current--torque decompositions versus $E_F$ at $\theta=45^\circ$. (a) $D^{\rm L}_{xy}$, Eq.~\eqref{eq:D-L-current}: current $-\cJ^{\Lambda_x}_y$, hopping torque, SOC torque and total. (b) $D^{\rm S}_{xy}$: current $-\cJ^{\sigma_x/2}_y$, SOC torque, total and the first-order transfer term of Eq.~\eqref{eq:spin-transfer} (dashed). (c) $D^{\rm L+S}_{xy}$: current of the total angular momentum, hopping torque, SOC torque (zero for isotropic SOC) and total. (d), (e) $C^{(x)}_{\rm mix}$ in the orbital-current form, Eq.~\eqref{eq:mixed-orbital-current}, and in the spin-current form, Eq.~\eqref{eq:mixed-spin-current}. (f), (g) $S^{(y)}_{\rm mix}$ in the orbital-current and in the spin-current form. The vertical line marks $E_F=2.7$~eV. One legend serves all panels; ``current'' is the current, or current derivative, of the representation used in each panel.}
 \label{fig:diagonal-terms}
\end{figure*}

\medskip

\paragraph{Current--torque decompositions.}
Figure~\ref{fig:diagonal-terms} resolves the coefficients into their current and torque terms. In the orbital channel [panel~(a)], the orbital current and the hopping torque are both larger than the orbital DMI, with maxima of $4.0$ and $2.0$~meV/\AA, respectively, and they are anticorrelated (correlation coefficient $-0.81$). At $E_F=2.7$~eV, the three terms are $-2.60$, $+1.89$, and $-0.026$~meV/\AA\ (Table~\ref{tab:current-baseline}), respectively. The crystal field does not conserve the orbital angular momentum, and its torque removes $73\%$ of the orbital current. The band resolution (SM) shows that the current is a Fermi-sea quantity, smooth along the path, e.g.\ $-160$~meV/\AA\ at $\Gamma$ in its $k$-resolved form, whereas the hopping torque is localized at the Fermi crossings. Encouragingly, the orbital current alone already captures the overall shape and sign of the orbital DMI. The two have the same sign at $92\%$ of the Fermi energies, with a correlation coefficient of $0.84$; their main maxima lie at $0.90$ and $0.97$~eV, and they change sign near the same energy, $2.15$ and $2.17$~eV. The crystal-field torque mostly reduces the magnitude, so that the orbital current is a reliable qualitative guide to the orbital DMI.

\medskip

In the spin channel [panel~(b)], the spin current and the SOC torque have opposite signs at $94\%$ of the Fermi energies and nearly cancel; at $E_F=2.7$~eV they are $-0.028$ and $+0.026$~meV/\AA. The SOC torque is the sum of the spin-conserving and spin-flip terms of Eq.~\eqref{eq:spin-SOC-torque}, $+0.034$ and $-0.008$~meV/\AA, and the transfer term (the first-order part of the spin-conserving term) is $+0.022$~meV/\AA. The SOC torque is of first order in the SOC: its spin-conserving part, Eq.~\eqref{eq:spin-SOC-torque}, gives the transfer term of Eq.~\eqref{eq:spin-transfer} (dashed), which follows the full SOC torque over the whole window. Its root-mean-square deviation, $14\%$, is of order $\xi_\parallel\xi_\perp$, and drops to $0.9\%$ at $\xi_\parallel=0$. The spin DMI at a fixed direction is, therefore, a small remainder of a spin current and of the transfer of the spin imbalance of the orbital DMI. This is somewhat surprising. Without an orbital field, the SOC-linear spin DMI is the spin current~\cite{Kikuchi2016,Freimuth2017b}, and one might have expected the spin current to remain at least a qualitative guide here. It is not: the spin DMI and the spin current have the same sign at only $60\%$ of the Fermi energies, their correlation coefficient is $0.34$, and at $E_F=2.7$~eV the spin current, $-0.028$~meV/\AA, is more than ten times the spin DMI, $-0.002$~meV/\AA.

\medskip

Panel~(c) shows the additive coefficient. Because the baseline SOC is isotropic, the SOC torques of the two channels cancel at every Fermi energy, Eq.~\eqref{eq:isotropic-cancellation}, to $10^{-13}$~meV/\AA: $D^{\rm L+S}_{xy}$ is the current of the total angular momentum corrected by the crystal-field torque, and the SOC torques of the separate channels only redistribute the angular-momentum flux between them.

\medskip

For the mixed coupling [panels~(d)--(g)], the two representations distribute the same coefficient among different terms. At $E_F=2.7$~eV, $C^{(x)}_{\rm mix}=0.042$~meV/\AA\ is the sum of a current derivative $-0.099$, a hopping torque $+0.134$, and an SOC torque $+0.007$~meV/\AA\ in the orbital-current form; and a current derivative $+0.012$ and an SOC torque $+0.030$~meV/\AA\ in the spin-current form. Over the window, the antisymmetric quadrature is carried in the spin form mainly by the SOC torque on the spin, and it follows its sharp features near $1.6$ and $2.1$~eV. On the other hand, the symmetric quadrature $S^{(y)}_{\rm mix}$ is carried in the spin form almost entirely by the current derivative $\partial\cJ^{\sigma/2}/\partial m$, with a root-mean-square value six times that of the SOC torque. The two representations agree with each other and with the three-band formula to $10^{-7}$~meV/\AA\ over the whole window, which is the numerical content of the Maxwell-type identity.

\begin{table}[t]
 \caption{Current and torque contributions at $\mvec_0=\nvec_0=\nvec_0(45^\circ)$, $E_F=2.7$~eV, $k_{\rm B}T=0.025$~eV and $N_k=241$, in meV/\AA\ ($a=1$~\AA). ``Total'' is the direct evaluation from Eq.~\eqref{eq:berry-spiralization} or Eq.~\eqref{eq:mixed-bloch}; for the mixed quadratures the current term is a current derivative. The SOC torque of $D^{\rm S}_{xy}$ consists of a spin-conserving part, $+0.034$, and a spin-flip part, $-0.008$~meV/\AA, Eq.~\eqref{eq:spin-SOC-torque}; the transfer term, Eq.~\eqref{eq:spin-transfer}, is $+0.022$~meV/\AA.}
 \label{tab:current-baseline}
 \centering
 \small
 \setlength{\tabcolsep}{3pt}
 \begin{tabular}{llrrrr}
 \toprule
 Coefficient & Form & Current & Hopping & SOC & Total\\
 \midrule
 $D^{\rm L}_{xy}$ & orbital & $-2.599$ & $+1.891$ & $-0.026$ & $-0.734$\\
 $D^{\rm S}_{xy}$ & spin & $-0.028$ & $0$ & $+0.026$ & $-0.002$\\
 $D^{\rm L+S}_{xy}$ & total & $-2.628$ & $+1.891$ & $0$ & $-0.736$\\
 \midrule
 $C^{(x)}_{\rm mix}$ & orbital & $-0.099$ & $+0.134$ & $+0.007$ & $+0.042$\\
 $C^{(x)}_{\rm mix}$ & spin & $+0.012$ & $0$ & $+0.030$ & $+0.042$\\
 $S^{(y)}_{\rm mix}$ & orbital & $-0.179$ & $+0.153$ & $+0.059$ & $+0.032$\\
 $S^{(y)}_{\rm mix}$ & spin & $+0.030$ & $0$ & $+0.002$ & $+0.032$\\
 \bottomrule
 \end{tabular}
\end{table}

\begin{figure*}[t]
 \centering
 \includegraphics[width=0.9\textwidth]{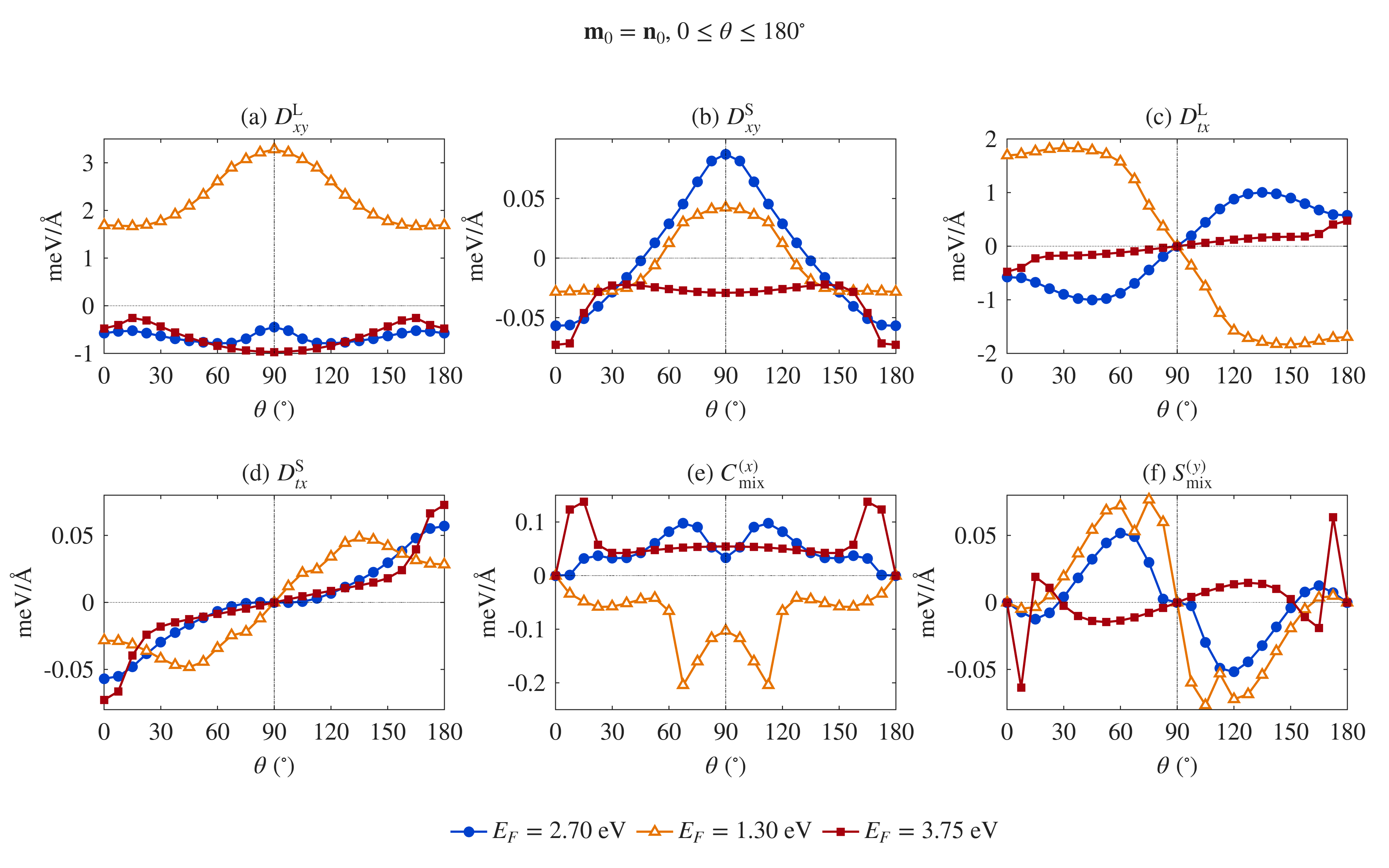}
 \caption{Coefficients versus the direction $\theta$ of the common field, Eq.~\eqref{eq:collinear-reference}, at $E_F=2.7$, $1.3$ and $3.75$~eV, $N_k=121$: (a) $D^{\rm L}_{xy}$, (b) $D^{\rm S}_{xy}$, (c) $D^{\rm L}_{tx}$, (d) $D^{\rm S}_{tx}$, (e) $C^{(x)}_{\rm mix}$, (f) $S^{(y)}_{\rm mix}$. $\theta=0$ is $\hat{\mathbf z}$ and $\theta=90^\circ$ (dash-dotted) is $\hat{\mathbf y}$.}
 \label{fig:theta-family}
\end{figure*}

\medskip

\paragraph{Direction of the common field.}
Figure~\ref{fig:theta-family} turns the common field from $\hat{\mathbf z}$ through $\hat{\mathbf y}$ to $-\hat{\mathbf z}$. All symmetry zeros of Sec.~\ref{subsec:symmetry} hold at every Fermi energy. At $\theta=0$ and $180^\circ$ both mixed quadratures vanish, $D^X_{tx}=D^X_{xy}$ at $\theta=0$, where $\mathbf t=-\hat{\mathbf y}$; and $D^X_{tx}=-D^X_{xy}$ at $\theta=180^\circ$, where $\mathbf t=+\hat{\mathbf y}$. At $\theta=90^\circ$, $D^{\rm L}_{tx}$, $D^{\rm S}_{tx}$, and $S^{(y)}_{\rm mix}$ vanish. The mirror $M_y$ relates $\theta$ and $180^\circ-\theta$: $D^X_{xy}$ and $C^{(x)}_{\rm mix}$ are symmetric and $D^X_{tx}$ and $S^{(y)}_{\rm mix}$ antisymmetric about $90^\circ$. The zero of $C^{(x)}_{\rm mix}$ at $\theta=0$ is a Brillouin-zone cancellation: its $k$-resolved value along $\Gamma$--M is then up to $10^3$~meV/\AA, but cancels against its image on the other diagonal (SM). On tilting, $C^{(x)}_{\rm mix}$ grows non-monotonically, at $E_F=2.7$~eV to $0.097$~meV/\AA\ at $67.5^\circ$ with a local minimum at $90^\circ$, and its largest modulus over the scan, $0.71$~meV/\AA, occurs at $\theta=90^\circ$ and $E_F=0.79$~eV. The orbital DMI is strongly anisotropic: at $E_F=1.3$~eV it grows from $1.69$ to $3.28$~meV/\AA\ between $\theta=0$ and $90^\circ$. Because the orbital field turns with the spin, this reflects the dependence of the orbital Rashba hybridization on the direction of the orbital field, as found for the orbital DMI in Ref.~\cite{ChenGo2024b}. The spin DMI changes sign on tilting, at $46^\circ$ and $134^\circ$ for $E_F=2.7$~eV.

The scan also gives the energy of a locked cycloid that propagates along $\hat{\mathbf{y}}$, and rotates about $\hat{\mathbf x}$:
\begin{align*}
    \mvec=\nvec=R_{\hat{\mathbf x}}(qy)\hat{\mathbf z}\,.
\end{align*}
This representation turns the common field through every state of the scan. The locked rotation has the torque vertex $\cT^{\rm L}_x+\cT^{\rm S}_x$, so its first-gradient energy per period is $q\langle D^{\rm L+S}_{xy}\rangle$, the average over $\theta$ of the local additive coefficient (Sec.~\ref{sec:spirals}). At $E_F=2.7$~eV, $\langle D^{\rm L+S}_{xy}\rangle=-0.643$~meV/\AA, composed of a total angular-momentum current of $-2.224$, a crystal-field torque of $+1.581$~meV/\AA\, and an SOC torque of zero. The spin channel alone does not obey the spin-current theorem for this texture: $\langle D^{\rm S}_{xy}\rangle=+0.004$~meV/\AA\ is the sum of an averaged spin current, $-0.017$, and of an averaged SOC torque, $+0.022$~meV/\AA, most of which is the transfer term. 

\begin{figure*}[t]
 \centering
 \includegraphics[width=0.9\textwidth]{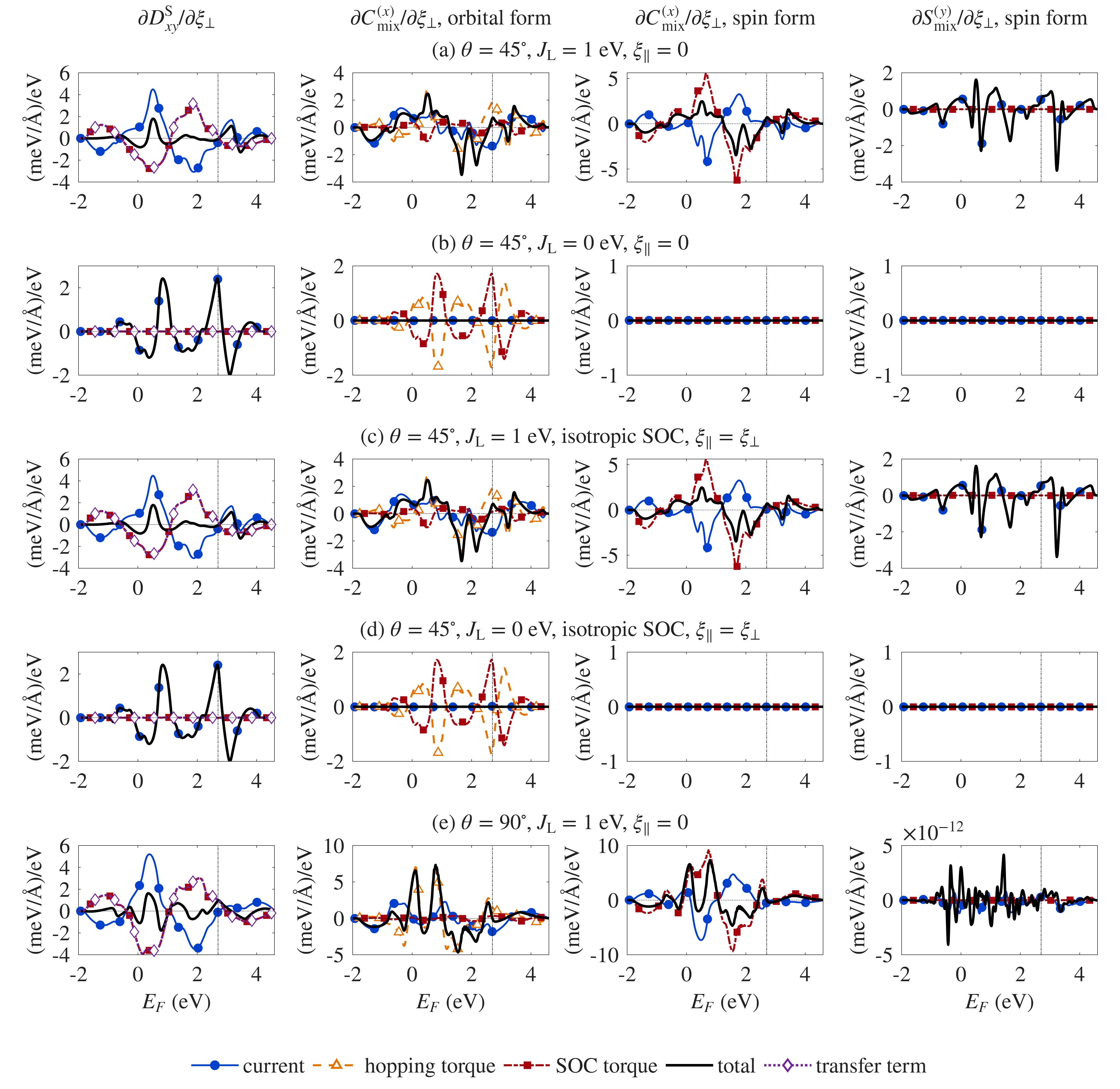}
 \caption{Derivatives at $\xi_\perp\to0$ versus $E_F$. Rows: $\theta=45^\circ$ with $J_{\rm L}=1$~eV, $\xi_\parallel=0$; $J_{\rm L}=0$, $\xi_\parallel=0$; $J_{\rm L}=1$~eV, isotropic SOC; $J_{\rm L}=0$, isotropic SOC; $\theta=90^\circ$ with $J_{\rm L}=1$~eV, $\xi_\parallel=0$. First column: $D^{\rm S}_{xy}$, its spin current, its SOC torque and the transfer term (dashed). Second and third columns: $C^{(x)}_{\rm mix}$ in the orbital- and spin-current forms. Fourth column: $S^{(y)}_{\rm mix}$ in the spin-current form. $N_k=121$.}
 \label{fig:xiperp-slopes}
\end{figure*}

\medskip

\paragraph{Orbital exchange and the spin-current theorem.}
Figure~\ref{fig:xiperp-slopes} isolates the first-order spin DMI by differentiating with respect to $\xi_\perp$ at zero SOC. 

With orbital exchange and $\xi_\parallel=0$ (first row), the derivative of the SOC torque coincides with that of the transfer term at every Fermi energy, to $6\times10^{-6}$~(meV/\AA)/eV against a maximum of $3.2$~(meV/\AA)/eV, which confirms Eq.~\eqref{eq:spin-transfer}. At $E_F=2.7$~eV, the slope of the spin DMI, $-0.05$~(meV/\AA)/eV, is the sum of a spin current of $-0.32$ and a transfer term of $+0.27$~(meV/\AA)/eV. Without orbital exchange (second row), the transfer term vanishes and the SOC torque starts at third order in $\xi_\perp$; the spin DMI is the spin current, with slope $2.35$~(meV/\AA)/eV at $E_F=2.7$~eV, as stated by the spin-current theorem~\cite{Kikuchi2016,Freimuth2017b}. With isotropic SOC and $J_{\rm L}=0$ (fourth row), the SOC torque is of second order, $\propto\xi_\parallel\xi_\perp$. Therefore, the orbital exchange adds to the first-order spin DMI a term that is not a spin current, and that is as large as the spin current itself. In the orbital channel at $J_{\rm L}=0$, the orbital DMI vanishes, but its current term does not: an equilibrium orbital current of $-0.92$~meV/\AA\ exists already at zero SOC and is cancelled exactly by the crystal-field torque. It is the orbital analogue of the equilibrium spin current of a Rashba system, carried by the orbital Rashba texture without a chiral energy. The mixed quadratures vanish at $J_{\rm L}=0$; with orbital exchange they are linear in $\xi_\perp$, $\partial_{\xi_\perp}C^{(x)}_{\rm mix}=0.68$~(meV/\AA)/eV at $E_F=2.7$~eV and up to $3.5$~(meV/\AA)/eV elsewhere, and in the spin form, the slope of $C^{(x)}_{\rm mix}$ is an SOC torque to $87\%$.

\medskip

\paragraph{Parameter families and parities.}
The SM shows how the coefficients change with the transverse SOC $\xi_\perp$, with $\gamma$, with $\xi_\parallel$, and with $J_{\rm L}$. The parities of Table~\ref{tab:parity} hold at every Fermi energy. All coefficients vanish at $\gamma=0$, and are odd in $\gamma$. Within $|\gamma|\le0.02$~eV, they are linear in $\gamma$ to $0.1\%$, and the positions of all features are independent of $\gamma$, which only sets the strength of the orbital hybridization. In the $\xi_\perp$ family, the orbital DMI is even and nearly unchanged, whereas the spin DMI and both mixed quadratures are odd and vanish at $\xi_\perp=0$. The band structure is nearly the same at $\xi_\perp=0$ and $0.08$~eV, while the band projections of the spin DMI vanish on every band at $\xi_\perp=0$ (SM). The transverse SOC acts through the spin mixing of the eigenstates, which is concentrated where it opens the $67$~meV gap of the pair (4,5), the band energies elsewhere barely change. The longitudinal SOC has no parity. At a collinear state, it acts in the two spin sectors as the orbital fields $J_{\rm L}\pm\xi_\parallel$ and changes the orbital DMI at $E_F=2.7$~eV from $-1.32$ to $-0.65$~meV/\AA\ between $\xi_\parallel=-0.08$ and $0.12$~eV, and the mixed quadratures by about $10\%$. The orbital DMI grows rapidly with the orbital exchange $J_{\mathrm{L}}$, its maximum modulus from $0.38$ to $2.49$~meV/\AA\ between $J_{\rm L}=0.3$ and $1$~eV, as in Ref.~\cite{ChenGo2024b}, and so do the mixed quadratures (SM). 

\medskip

\paragraph{Dependence on the orbital moment.}
Since $J_{\rm L}$ is not measurable directly  but the orbital moment is, and it can be tuned, e.g., chemically via alloying, without necessarily changing the size of the spin moment~\cite{Yildiz2008, lee2026orbital}. The SM follows all coefficients as functions of $\langle\Lambda_n\rangle$ for $J_{\rm L}\in[0,3]$~eV, at fixed electron number and at fixed $E_F$. At fixed $N$, the moment rises from its SOC-induced value $0.055\hbar$ with slope $0.92\hbar$/eV. It saturates near $0.85\hbar$, close to the number of $t_{2g}$ holes, while the coefficients keep changing with the exchange splitting. In the onset regime, every coefficient changes linearly with the excess moment, with slopes of first order in SOC [$0.099$, $-0.107$, and $0.059$~(meV/\AA)$/\hbar$ for $D^{\rm L}_{xy}$, $D^{\rm S}_{xy}$, and $C^{(x)}_{\rm mix}$]. Repeating the scan at fixed $N=3.162$ and $4.329$ shows that the saturation value is generally $\min(N,6-N,2)$, and that the onset slopes keep their order in SOC, but change size and sign with the Fermi surface. At $N=4.329$, the locked combination has the largest slope, $0.59$~(meV/\AA)$/\hbar$. At the baseline filling, in contrast, the large slopes of $D^{\rm L}_{xy}$ and $D^{\rm S}_{xy}$ nearly cancel, and the locked combination $D^{\rm L+S}_{xy}$ has a slope of only $-0.008$~(meV/\AA)$/\hbar$. A dependence of the DMI on the orbital moment is, therefore, expected, but its size and sign are properties of the Fermi surface. In real materials, the orbital moment also changes through the crystal field, hybridization and SOC without any orbital exchange~\cite{Nembach2020}, and alloying changes the filling and the inversion-breaking hopping as well. Signatures of the mixed coupling are the non-reciprocity of the coupled orbital--spin mode (Sec.~\ref{sec:spirals}) and element-resolved imaging of a lag between orbital and spin textures.

\medskip

\paragraph{Physical picture.}
The numerical results support a consistent picture. The inversion-breaking hopping $\gamma$ hybridizes the orbitals and produces the orbital Rashba texture on which all chiral responses are built; it sets their overall scale linearly. The orbital DMI is the largest response because the orbital exchange acts directly on this texture; it requires no SOC, depends strongly on the direction of the orbital field, and in the current language, it is a large Fermi-sea orbital current, greatly removed by the crystal-field torque. The spin DMI is a remainder of a spin current and of a first-order SOC torque of opposite sign. This torque is the transfer of the spin imbalance of the orbital DMI, and it requires the orbital exchange. For a locked texture and isotropic SOC, the additive DMI and the energy of a locked cycloid are given by the current of the total angular momentum and the crystal-field torque. The mixed coupling of a collinear state is switched on by the transverse SOC and by tilting the common field away from the fourfold axis, and it is generated where the Fermi level cuts a pair that is hybridized orbitally by $\gamma$ and in spin by $\xi_\perp$. For $J_{\rm L}=J_{\rm S}$, it exceeds the spin DMI. In the spin representation, its antisymmetric part is carried by the SOC torque on the spin, and its symmetric part by the response of the spin current to an orbital tilt.

We relate our results to \emph{spin--orbit conversion}: the transfer of angular momentum between the orbital and the spin degrees of freedom through SOC. In orbitronics, the term usually refers to transport: an orbital current or orbital accumulation is converted into a spin current or spin torque by the SOC of the material~\cite{GoLee2020b,Go2021b}, and the conversion is pictured as a local, atomic process. In Cu/CoO/Co trilayers, for example, the orbital torque transmitted through the antiferromagnetic insulator grows with its orbital moment, from MnO through NiO to CoO, and its transport below the N\'eel temperature has been attributed to spin--orbit excitons of the Co$^{2+}$ ions~\cite{Ding2025CoO,Schmitt2026}. The mixed DMI is the chiral, equilibrium counterpart: it measures how a gradient of the orbital texture is converted into a torque on the spin texture. In the spin representation, the current--torque decomposition shows that this conversion runs through two distinct channels. The antisymmetric part is a local SOC torque, as in the usual picture. The symmetric part, in contrast, is carried by the response of the spin current to the orbital tilt, a non-local, band-structure effect that is absent from an atomic picture of the conversion. Note, that even an atom-centred orbital moment is not formed locally: to first order in the SOC, the orbital moment inside an atomic sphere is a sum of contributions from the SOC of all sites, carried by the inter-site Green's functions~\cite{Solovyev1995}. In our model, $\ellop$ is atom-centred, and the non-locality of the symmetric channel comes from the band structure, through the response of the spin current. Moreover, Sec.~\ref{sec:spin-by-orbital} shows that the spin-conserving part of SOC converts orbital chirality into spin chirality without a spin current.

\section{Spin DMI by orbital DMI without orbital field}
\label{sec:spin-by-orbital}

A reduction of the Hamiltonian shows how SOC alone produces orbital chirality, and why a coupling between two independent fields is natural. Let us assume that the hopping $H_{\rm kin}$ is spin independent, and the SOC isotropic, $H_{\rm SO}=\lambda\,\ellop\cdot\sigop$. Relative to the spin direction, we decompose:
\begin{align*}
\ellop\cdot\sigop=\ell_n\sigma_n+\ellop_\perp\cdot\sigop_\perp\,,
\end{align*}
 with $\ell_n=\nvec\cdot\ellop$ and $\sigma_n=\nvec\cdot\sigop$. The spin-conserving adiabatic truncation discards the transverse, spin-flip term, and lets the axis of the remaining term follow the spin:
\begin{equation}
 H_\parallel=H_{\rm kin}+J_{\rm L}\mvec\cdot\ellop+\frac{J_{\rm S}}2\sigma_n+\lambda\,\ell_n\sigma_n\,.
 \label{eq:Hparallel}
\end{equation}
Here, the SOC axis co-rotates with $\nvec$. $H_\parallel$ commutes with $\sigma_n$, and in the spin sector $s\in\{\pm1\}$, it reads:
\begin{equation}
 H_\parallel^{(s)}=H_{\rm kin}+\mathbf B_s\cdot\ellop+s\frac{J_{\rm S}}2,
 \quad \mathbf B_s=J_{\rm L}\mvec+s\lambda\nvec\,.
 \label{eq:Heffsector}
\end{equation}
Therefore, the spin-conserving SOC acts as an orbital exchange field $s\lambda\nvec$ attached to the spin, and the two sectors have their chemical potential shifted $\mu_s=\mu-sJ_{\rm S}/2$. Each sector is a spinless orbital problem with two orbital sources. The truncation is exact for $H_\parallel$, but it is not a block diagonalization of the full Hamiltonian, whose spin-flip SOC mixes the sectors.

\subsection{Spin and orbital DMI.}
When $\nvec$ rotates, the axis of the retained SOC rotates with it, and the spin torque acquires the derivative of the SOC-induced orbital field:
\begin{equation}
 \cT^{{\rm S},\parallel}_c=\frac{J_{\rm S}}2(\nvec\times\sigop)_c+\lambda\,\ell_n(\nvec\times\sigop)_c+\lambda\,\sigma_n(\nvec\times\ellop)_c\,.
 \label{eq:TS-parallel}
\end{equation}
For $\hat{\mathbf c}\perp\nvec_0$, the first two terms anticommute with $\sigma_n$, whereas $H_\parallel$ and $v_j$ commute with it. Every band pair in Eq.~\eqref{eq:berry-spiralization} lies in one sector, and these terms drop out. Hence, we obtain:
\begin{gather}
 D^{\rm S}_{\parallel,cj}=\lambda\sum_{s=\pm1}s\,\cDfun_{cj}\bigl[H^{(s)}_\parallel;(\nvec\times\ellop)_c\bigr]\,,\nonumber\\
 D^{\rm L}_{\parallel,cj}=\sum_{s=\pm1}\cDfun_{cj}\bigl[H^{(s)}_\parallel;J_{\rm L}(\mvec\times\ellop)_c\bigr]\,.
 \label{eq:par-diagonal}
\end{gather}
The spin chirality of $H_\parallel$ is an orbital Berry spiralization: a rotating spin drags the orbital field $s\lambda\nvec$ of each sector. At collinear references, the two vertices are proportional within each sector, and
\begin{gather}
 D^{\rm L}_{\parallel,cj}=\sum_s\frac{J_{\rm L}}{J_{\rm L}+s\lambda}\,D^{{\rm L},{\rm sl}}_{cj}(\mu_s;J_{\rm L}+s\lambda)\,,\nonumber\\
 D^{\rm S}_{\parallel,cj}=\sum_s\frac{s\lambda}{J_{\rm L}+s\lambda}\,D^{{\rm L},{\rm sl}}_{cj}(\mu_s;J_{\rm L}+s\lambda)\,,
 \label{eq:par-shares}
\end{gather}
where $D^{{\rm L},{\rm sl}}_{cj}(\mu_s;J_{\rm L}+s\lambda)$ is the orbital DMI of the spinless sector $s$, $H^{(s)}_\parallel=H_{\rm hop}+(J_{\rm L}+s\lambda)\nvec\cdot\ellop-\mu_s$, for a rotation of its total orbital field $(J_{\rm L}+s\lambda)\nvec$. The chirality of each sector is shared between the two textures in proportion to their contributions to its orbital field. Without an orbital field,
\begin{equation}
 D^{\rm S}_{\parallel,cj}\big|_{J_{\rm L}=0}=\sum_{s=\pm1}D^{{\rm L},{\rm sl}}_{cj}(\mu_s;s\lambda) \,.
 \label{eq:spin-by-orbital}
\end{equation}
In this case, the spin DMI is the orbital DMI of the two spin sectors, with orbital fields $\pm\lambda$ and chemical potentials $\mu\mp J_{\rm S}/2$. It is of second order in $\lambda$, because the orbital sector without fields is time-reversal invariant. 

\subsection{Mixed DMI.}
The tangent spin vertex of $H_\parallel$ is given by:
\begin{align*}
 \frac{\partial H_\parallel}{\partial n_a}=\frac{J_{\rm S}}2\sigma_a+\lambda(\ell_a\sigma_n+\ell_n\sigma_a)\,. 
\end{align*}
It contains the spin-conserving orbital piece $\lambda\ell_a\sigma_n$. A loop in Eq.~\eqref{eq:mixed-bloch} with a single spin-flip vertex vanishes, and
\begin{equation}
 D^\parallel_{ij,a}=J_{\rm L}\lambda\sum_{s=\pm1}s\,\cSfun_j\bigl[\ell_i,\ell_a;H^{(s)}_\parallel\bigr]\,,
 \label{eq:par-mixed}
\end{equation}
where $\cSfun_j[Y,X;h]$ denotes the three-vertex functional of Eq.~\eqref{eq:mixed-bloch} with $\ell_i$ and $\sigma_a$ replaced by $Y$ and $X$, without the prefactor. Therefore, in $H_\parallel$ the mixed DMI is the cross term between the two orbital sources $J_{\rm L}\mvec$ and $s\lambda\nvec$ of the same sector, i.e., the orbital DMI of $\mathbf B_s$ when its two parts rotate independently. Because $\cSfun_j$ is antisymmetric in its two field vertices (SM), $D^\parallel_{ij,a}=-D^\parallel_{aj,i}\,$.

\subsection{Comparison with the full Hamiltonian.}
The full Hamiltonian can be written as:
\begin{align*}
    h=H_\parallel+\lambda W\,,
\end{align*}
with $W=\ellop_\perp\cdot\sigop_\perp$; and its SOC does not depend on the spin magnetization direction $\nvec$. The spin-current decomposition of Sec.~\ref{sec:currents} [Eqs.~\eqref{eq:T-S-decomp} and \eqref{eq:spin-SOC-torque}] gives, for $\hat{\mathbf c}\perp\nvec$: 
\begin{multline}
 D^{\rm S}_{cj}=-\cJ^{\sigma_c/2}_j+\lambda\cDfun_{cj}\bigl[h;\sigma_n(\nvec\times\ellop)_c\bigr]\\
 -\lambda\cDfun_{cj}\bigl[h;\ell_n(\nvec\times\sigop)_c\bigr]\,,
 \label{eq:DS-full-split}
\end{multline}
the transverse spin current $\cJ^{\sigma_c/2}_j$ [Eq.~\eqref{eq:current}] and the spin-conserving and spin-flip SOC torques. The conjugation by $\sigma_n$ is a momentum-independent unitary transformation that leaves $H_\parallel$, $v_j$, and every spin-conserving vertex invariant; and reverses $W$ and every spin-flip vertex. Each response is, therefore, an even or an odd function of the amplitude of $W$. We prove in the SM that
\begin{gather}
 D^{\rm S}=-\cJ^{\sigma/2}+D^{\rm S}_\parallel+\mathcal O(\lambda^2)\,,\quad D^{\rm L}=D^{\rm L}_\parallel+\mathcal O(\lambda^2)\,,\nonumber\\
 D_{ij,a}e'_a=-(\nvec\times\mathbf e')_c\,\frac{\partial\cJ^{\sigma_c/2}_j}{\partial m_i}+D^\parallel_{ij,a}e'_a+\mathcal O(\lambda^2)\,,
 \label{eq:full-vs-par}
\end{gather}
for tangent $\mathbf e'\perp\nvec$. The spin-conserving torque in Eq.~\eqref{eq:DS-full-split} equals $D^{\rm S}_\parallel$ up to $\mathcal O(\lambda^3)$, and the spin-flip torque is of order $\lambda^2$. The truncation, thus, removes the spin-flip channel. That channel contains the transverse spin current, which carries the SOC-linear spin DMI at $J_{\rm L}=0$~\cite{Kikuchi2016,Freimuth2017b}, and the response of that current to an orbital tilt, which carries the symmetric mixed coupling. The truncation keeps the orbital channel, in which the spin acts on the orbital moment through the field $s\lambda\nvec$.

\subsection{Numerical test.}

\begin{figure}[t]
 \centering
 \includegraphics[width=0.9\columnwidth]{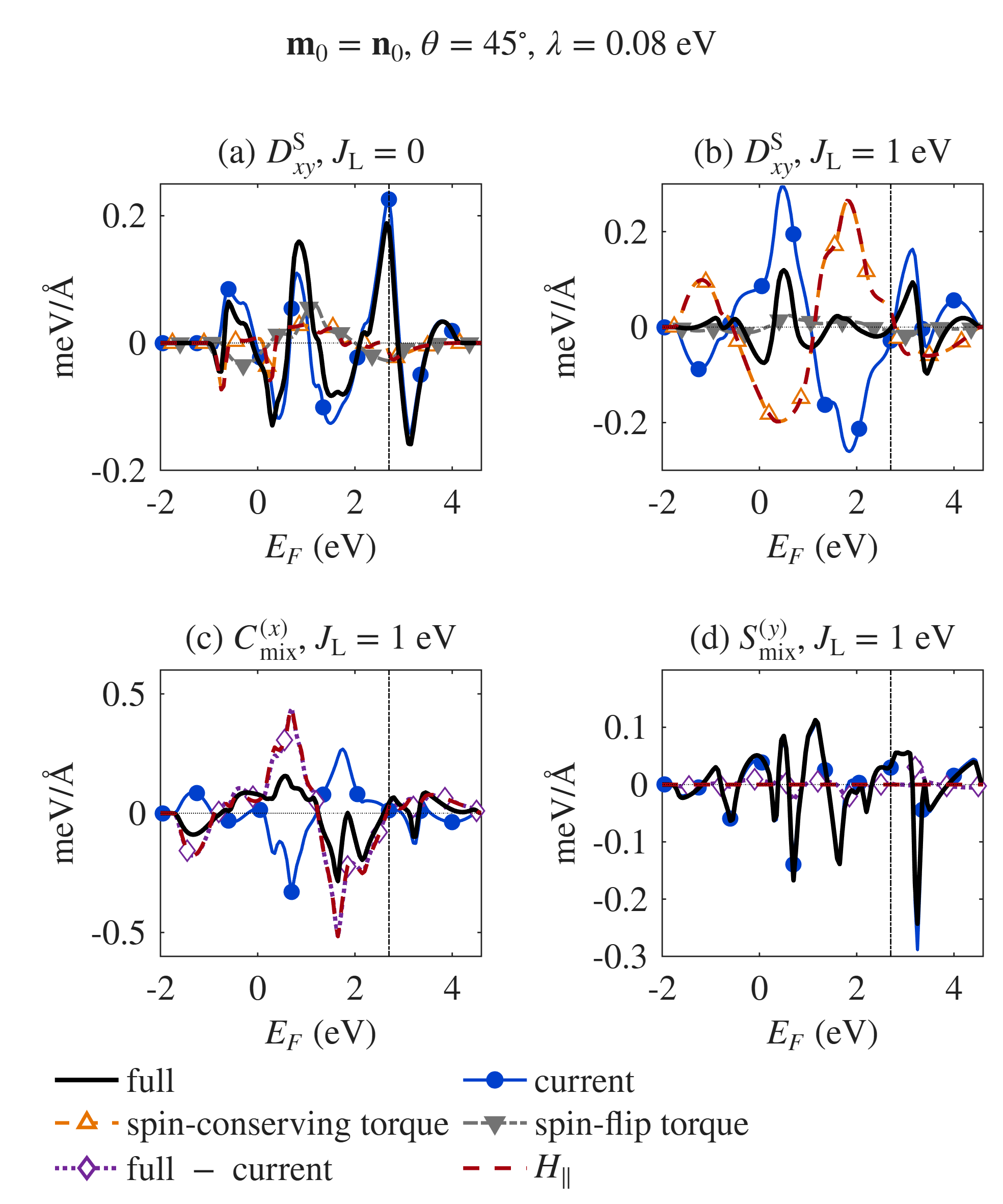}
 \caption{Full Hamiltonian versus spin-conserving truncation in the $t_{2g}$ model at $\mvec=\nvec=\nvec_0(45^\circ)$ with isotropic $\lambda=0.08$~eV. (a) $J_{\rm L}=0$ and (b) $J_{\rm L}=1$~eV: spin DMI $D^{\rm S}_{xy}$, spin current, spin-conserving and spin-flip SOC torques [Eq.~\eqref{eq:DS-full-split}], and $D^{\rm S}_{\parallel,xy}$ of $H_\parallel$ (dashed). (c) Antisymmetric mixed quadrature $C^{(x)}_{\rm mix}$, its spin-current-derivative part, their difference, and $C^{(x)}_{\rm mix}$ of $H_\parallel$. (d) Symmetric quadrature $S^{(y)}_{\rm mix}$, its current-derivative part, their difference, of order $\lambda^2$, and $S^{(y)}_{\rm mix}\equiv0$ of $H_\parallel$. One legend serves all panels; ``current'' is the spin current in (a), (b) and its derivative with respect to the orbital tilt in (c), (d). The vertical line marks $E_F=2.7$~eV; $N_k=121$.}
 \label{fig:t2g-Hparallel}
\end{figure}

Figure~\ref{fig:t2g-Hparallel} tests the previous statements in the $t_{2g}$ model of Sec.~\ref{sec:t2g} at the collinear state $\theta=45^\circ$, with isotropic SOC, $\lambda=0.08$~eV, and $N_k=121$.  

Without orbital field, $J_{\mathrm{L}}=0$, [panel~(a)], the spin DMI is dominated by the spin current. At $E_F=2.7$~eV, $D^{\rm S}_{xy}=0.182$~meV/\AA\ is the sum of the current, $0.226$, the spin-conserving torque, $-0.016$, and the spin-flip torque, $-0.028$~meV/\AA. The truncated Hamiltonian gives $D^{\rm S}_\parallel=-0.015$~meV/\AA, quadratic in $\lambda$, and follows the spin-conserving torque over the whole band. With $J_{\rm L}=1$~eV [panel~(b)], the spin current, $-0.028$~meV/\AA, and the spin-conserving torque, $0.034$~meV/\AA, nearly cancel, and with the spin-flip torque, $-0.008$~meV/\AA, they add to $D^{\rm S}_{xy}=-0.002$~meV/\AA. The truncation reproduces the second, $D^{\rm S}_\parallel=0.033$~meV/\AA, and its slope at small $\lambda$, $0.27$~(meV/\AA)/eV, is the transfer coefficient of Eq.~\eqref{eq:spin-transfer}. The orbital DMI of the two Hamiltonians differs by $1\%$. For the mixed coupling [panels~(c),(d)], $C^{(x)}_{\rm mix}=0.042$~meV/\AA\ splits into a current derivative, $0.012$, the contribution of $H_\parallel$, $0.027$, and a remainder of $0.004$~meV/\AA. The symmetric quadrature, which vanishes for $H_\parallel$, is the current derivative, $S^{(y)}_{\rm mix}=0.032\simeq0.030$~meV/\AA.

\medskip

The mixed DMI, therefore, has two origins. One is orbital-by-orbital: the cross term between two sources that act on the orbital degrees of freedom of the same electron. For atomic SOC alone, where both sources are orbital fields, it has only an antisymmetric part. The other is the response of the transverse spin current to an orbital tilt, which also produces a symmetric part. The complete analysis, including the proofs of Eqs.~\eqref{eq:par-diagonal}--\eqref{eq:full-vs-par} for a general spin-orbit field, is given in the SM.

\section{Discussion and conclusions}
\label{sec:conclusions}

We have developed a theory of chiral exchange in orbitally active systems in which the orbital and spin directions are independent fields of one electronic grand potential. Besides the orbital and spin DMI and their sum, this theory contains a new coupling, the mixed spin-by-orbital DMI $D_{ij,a}$, which multiplies $\delta m_i\partial_j\delta n_a$ in the quadratic response about a fixed reference pair, and its antisymmetric locked projection $\cD^{\rm SO}$.

The main new results concern the mixed coupling. In the quadratic expansion about a fixed reference pair, it is the cross-source term generated by the first-gradient connection functional. Microscopically, we derived a closed three-band formula, Eq.~\eqref{eq:mixed-bloch}, in which the orbital vertex, the velocity and the spin vertex form a closed loop through three bands. Geometrically, it extends the phase-space Berry-phase picture of the DMI~\cite{Freimuth2013}: the diagonal DMI is a field--momentum component of a Berry two-form, whereas the mixed DMI is a component of a three-form on the extended parameter space $(\mvec,\nvec,\bk)$, the exterior derivative of the grand-potential two-form, with one leg in each field space and one in momentum. The Bianchi identity brings in the Berry curvature of the plane of the two order parameters, and this object does not have a single-texture analogue. Physically, the mixed energy depends on the relative phase of independent spirals of spin and orbital order, which the diagonal energies cannot do. The mixed DMI produces a chirality-dependent lag between the two textures and a non-reciprocal relative-phase stiffness. Its antisymmetric part adds to the chiral coefficient of a locked cone about a collinear state, and for large-angle locked textures it is contained in the dependence of the additive DMI on the common direction. In a current language, it is the response of the orbital current to a spin tilt, or equivalently, of the spin current to an orbital tilt, with the additional contributions of the hopping and SOC torques.

We made these analytical statements explicit in an orbitally active $t_{2g}$ model. Its symmetries fix which mixed coefficients are not zero, and how all coefficients depend on the inversion-breaking hopping and on the SOC longitudinal and transverse to the spin direction. At every reference, the spin DMI and the mixed coupling that enter the energy are odd in the transverse SOC and vanish without it, while the longitudinal SOC acts only at a higher order or as a spin-dependent orbital field. Numerically, we evaluated all coefficients at a collinear reference whose common direction turns from the normal of the plane into the plane. The orbital DMI dominates and depends strongly on the field direction. The mixed coupling vanishes for the field along the normal. On the other hand, for $J_{\rm L}=J_{\rm S}$, its root-mean-square value over the band is an order of magnitude smaller than that of the orbital DMI, and exceeds the spin DMI. However, for a small orbital moment it is substantially smaller than the spin DMI. All responses are linear in the inversion-breaking hopping. 

The spin and mixed responses are generated where the Fermi level cuts a pair of bands that are hybridized orbitally by this hopping, and in spin by the transverse SOC, while pairs below the Fermi level carry large, but mutually cancelling band projections. In the model, this pair is a single spin-mixed avoided crossing hidden inside strongly dispersive bands. Such crossings among the bands of opposite spin are generic in magnetic solids,  however, as the spin-flip spin-orbit lives off a flip in spin character of the states accompanied by a  change in the orbital character as well, and they appear e.g. as the seams of the spin mosaics of ferromagnetic Fermi surfaces~\cite{Valet2026mosaic}, as gapped mixed Weyl points~\cite{Niu2019mixed}, as the spin-flip pseudonodal surfaces of altermagnets~\cite{Zhou2024}. They are known to drive the anomalous Hall effect in ferromagnets and altermagnets~\cite{Mokrousov_2013,Zhou2024}, and the spin DMI is known to vary strongly and to change sign near them~\cite{Hanke2017mixedWeyl}. We expect them to be the hot spots of mixed DMI in realistic orbitally active magnets. The mixed coupling is switched on by the transverse SOC and the tilt, and it changes by about $10\%$ with the longitudinal SOC. In the spin representation, its antisymmetric part is carried by the SOC torque on the spin, and its symmetric part by the response of the spin current to an orbital tilt. For isotropic SOC, the SOC torques of the orbital and spin channels cancel in the additive DMI at every Fermi energy and field direction. In that case, the additive DMI is the current of total angular momentum corrected by the crystal-field torque.

The current--torque analysis also refines the relation between the spin DMI and the spin current. Considering an orbital exchange field, at first order in SOC, the spin DMI contains a term that is not a spin current: the difference of the orbital DMIs of the two spin sectors, Eq.~\eqref{eq:spin-transfer}. We confirmed numerically that this term reproduces the first-order SOC torque at every Fermi energy, and that it vanishes without orbital exchange, where the spin-current theorem is recovered. At a fixed orbital field, the term is odd in the spin direction.

Several directions follow. First, the second and higher spatial moments of the cross susceptibility in Eq.~\eqref{eq:moment-expansion} define mixed couplings with two or more gradients, such as a \emph{mixed} exchange stiffness. Second, the theory can be extended beyond the cell average used in Eq.~\eqref{eq:cross-hessian}. In general, the kernel depends not only on the separation $\boldsymbol\rho=\br-\br'$ but also, periodically, on the centre of the pair $\mathbf X=(\br+\br')/2$, so that it can be expanded as $\Phi^{\rm LS}_{ia}(\br,\br')=\sum_{\mathbf G}e^{\ii\mathbf G\cdot\mathbf X}\,\Phi^{\rm LS}_{ia,\mathbf G}(\boldsymbol\rho)$ over reciprocal-lattice vectors $\mathbf G$. The cell average is the term $\mathbf G=0$. For perturbations $\delta\mvec\propto e^{\ii\bq_1\cdot\br}$ and $\delta\nvec\propto e^{\ii\bq_2\cdot\br'}$, the integral over $\mathbf X$ leaves only the components with $\bq_1+\bq_2+\mathbf G=0$. For long-wavelength textures, $\bq_1$ and $\bq_2$ are small, and only $\mathbf G=0$ satisfies this condition, so the cell average is exact in this limit. The components with $\mathbf G\neq0$ describe how the coupling varies within the unit cell. They could matter for textures modulated on the scale of the lattice constant, such as short-period spirals and atomic-scale skyrmions. 

Third, the mixed coupling should be relevant wherever orbital and spin order parameters can be manipulated separately. For example, in orbital-torque and orbital-pumping experiments~\cite{Go2025OrbitalPumping}, where it could produce a chirality-dependent lag between orbital and spin textures. The Green's-function form of the pair couplings, Eq.~\eqref{eq:pair-green}, makes the mixed couplings accessible to first-principles codes that evaluate the formula of Lichtenstein \emph{et al.}, provided that the orbital part of the potential is rotated separately from the spin part. It should also matter for the coupled dynamics of the two angular momenta: an unquenched orbital moment coupled to the spin has been proposed as the microscopic origin of spin inertia and of the high-frequency nutation mode~\cite{Moussa2026inertia}, and a relativistic theory of the coupled orbital and spin dynamics has been developed~\cite{Santra2026coupled}. In the adiabatic theory of local-moment dynamics~\cite{NiuKleinman1998,Niu1999adiabatic}, the Berry curvature of the ground state in the space of moment directions supplies the gyroscopic term of the equations of motion. With two independent fields, the cross curvature $\Omega_{m_bn_a}$, which enters the mixed DMI through the Bianchi identity (Sec.~\ref{sec:phasespace}), adds a gyroscopic coupling between the orbital and the spin precession. The mixed DMI adds a chiral, gradient coupling to this dynamics, which could make the nutation non-reciprocal in a chiral magnet. 

Fourth, the construction is not limited to dipoles. The many-body Hamiltonians of orbitally active ions contain exchange interactions between higher spin--orbital multipoles~\cite{KugelKhomskii1982,Santini2009RMP,Pourovskii2026,Pourovskii2025NRM}, and first-principles approaches already naturally resolve multipolar DM interactions generated by inversion-symmetry breaking~\cite{Pourovskii2025NRM}. The moment expansion of the cross susceptibilities defines mixed chiral couplings between different multipoles, and the pair decomposition of Sec.~\ref{subsec:cross} expresses them as mixed coupling constants between atoms, of which the objects $\mathbf L_i\times\mathbf S_j-\mathbf L_j\times\mathbf S_i$ and $\mathbf L_i\cdot\mathbf S_j-\mathbf L_j\cdot\mathbf S_i$ are the simplest examples. The extension of our approach to higher-order multipolar couplings presents an exciting challenge for the future.

Fifth, our findings on the current--torque structure of the orbital and mixed DMI allow us to take the philosophy of chiral exchange in orbitally active materials into the non-equilibrium domain. Equations~\eqref{eq:D-L-current}, \eqref{eq:mixed-orbital-current} and~\eqref{eq:mixed-spin-current} express every chiral coefficient through two kinds of objects: currents of angular momentum, or their response to a tilt of the other field, and the torques exerted by the crystal field and the SOC. Both have direct non-equilibrium counterparts. An applied electric field drives orbital currents and accumulations through the orbital Hall and orbital Rashba--Edelstein effects~\cite{Go2017ORE,Go2021b}, and the torque operators that correct the currents here are the ones that convert these orbital currents into orbital and spin--orbit torques~\cite{GoLee2020b}. In the spin channel, replacing the equilibrium spin current by the driven one gives the current-induced DMI~\cite{Kikuchi2016,Freimuth2020dynDMI,Kammerbauer2023JPSJ}. Our decomposition suggests two further objects: a current-induced orbital DMI, carried by the driven orbital current and corrected by the driven crystal-field and SOC torques, and a current-induced mixed DMI, whose symmetric part is the response of the driven spin current to an orbital tilt. 

Two features of our results suggest that these non-equilibrium couplings could be significant. In the $t_{2g}$ model, the equilibrium spin current and SOC torque almost cancel over the window, and the mixed coupling is the remainder of two larger, opposite contributions. A current that shifts the Fermi surface, or for instance drives orbital currents much larger than spin currents, can unbalance this cancellation, and hence, act on the orbital and the spin chirality separately. Moreover, out of equilibrium the orbital-current and spin-current forms of the mixed coupling, Eqs.~\eqref{eq:mixed-orbital-current} and~\eqref{eq:mixed-spin-current}, could no longer agree. Their difference would be in that case a non-equilibrium, non-reciprocal chiral coupling between the orbital and the spin texture. 

Finally, we outline experimental strategies to detect the orbital and mixed DMI. First, because the onset slopes are of first order in SOC, a possible test could be a series of samples in which the orbital moment is varied at constant spin moment and filling, for instance by alloying. Ambient temperature can be also used for this purpose, as in rare-earth compounds the large orbital moment can exhibit a much faster decay with temperature than the spin.

 On the other hand, laser pulses can drive electronic transitions that not only induce large orbital moments without impacting the spin, but can also drive misalignment among the two~\cite{Zhou2026CrCl3}. The orbital and spin moments can be measured element-resolved by x-ray magnetic circular dichroism, and the DMI by Brillouin light scattering~\cite{Moon2013,Nembach2020} or from the chirality of domain walls and skyrmions~\cite{Kim2018}. Third, the most specific signatures of the mixed coupling that we have identified are the non-reciprocity of the coupled orbital-spin precession mode and a chirality-dependent lag between the orbital and spin moments. This could be observable in element- and time-resolved magnetic imaging of chiral textures, similar to the spin-polarized imaging of the rotational sense of surface spirals~\cite{Bode2007chiral}.  One direct consequence of the non-reciprocity and spin-orbital lag would be modifications in domain wall and skyrmion velocities and dynamics of reorientation transitions, that can be easily assessed experimentally.  An open area  for exploring the impact of chiral orbital exchange interactions remains magnonics. Here, while the angular momentum of magnons and magnon-mediated orbital electronic angular momentum have been addressed before~\cite{Zhang2020,Mook2020,zhang2019orbitalnernsteffectmagnons,Fishman2022}, the emergence of chiral spin-orbit interactions in effective Heisenberg-like description of excitations could be directly measurable by neutron scattering, THz emission and thermal and ``spin'' magnonic transport~\cite{Kläui2026,Fischer2026}. Especially in the latter aspect we expect that in orbitally active materials the physics of angular momentum transport and exchange among different subsystems, mediated by chiral orbital interactions, will impact our understanding of angular momentum transport $-$ one of the pillars in technological applications of magnonics. 


\begin{acknowledgments}
We are grateful to Stefan Bl\"ugel, Dongwook Go, Frank Freimuth, Leonid Pourovskii and Marjana Le\v{z}ai\'c for illuminating discussions on the subject.
We gratefully acknowledge the Deutsche Forschungsgemeinschaft, DFG (TRR 173/3-268565370 Spin+X, project A11; TRR 288/2-422213477 Elasto-Q-Mat, project B06), and the Horizon Europe Framework Programme, grant number 101129641 (OBELIX). This project has received funding from the European Union's Horizon Europe research and innovation programme under the Marie Sk\l{}odowska-Curie grant agreement No.~101226840 (ORBIS). Funded by the European Union. Views and opinions expressed are however those of the author(s) only and do not necessarily reflect those of the European Union or the granting authorities. Neither the European Union nor the granting authorities can be held responsible for them. We also acknowledge the J\"ulich Supercomputing Centre for providing computational resources under project jiff40.

\end{acknowledgments}

\bibliographystyle{apsrev4-2}
\bibliography{dmi_paper}
\end{document}